\IfFormatAtLeastTF{2023-06-01}{\let\LYCkernelLabel\label}{}
\documentclass[twocolumn,twocolappendix,numberedappendix]{openjournal}

\usepackage{xcolor}
\usepackage[utf8]{inputenc}
\usepackage[english]{babel}
\usepackage{booktabs}
\usepackage{ragged2e}

\ifdefined\LYCkernelLabel
  \let\label\LYCkernelLabel
\fi
\usepackage{hyperref}
\hypersetup{
    unicode,
    colorlinks=true,
    linkcolor=linkcolor,
    citecolor=linkcolor,
    filecolor=linkcolor,
    urlcolor=linkcolor,
}
\definecolor{linkcolor}{rgb}{0.0,0.3,0.5}
\DeclareGraphicsExtensions{.bmp,.png,.jpg,.pdf}
\usepackage{enumitem}

\usepackage[T1]{fontenc}

\DeclareRobustCommand{\VAN}[3]{#2}
\let\VANthebibliography\thebibliography
\def\thebibliography{\DeclareRobustCommand{\VAN}[3]{##3}\VANthebibliography}

\usepackage{graphicx}	
\usepackage{adjustbox}  
\usepackage{amsmath}	
\usepackage{amssymb}	
\usepackage{wasysym}    
\usepackage{xspace}
\usepackage{microtype}
\usepackage{etoolbox}
\makeatletter
\NewDocumentCommand\LYC@bibliography@href{o m m}{%
  \ifstrempty{#3}{}{%
    \IfNoValueTF{#1}
      {\LYC@original@href{#2}{#3}}
      {\LYC@original@href[#1]{#2}{#3}}%
  }%
}
\AtBeginEnvironment{thebibliography}{%
  \let\LYC@original@href\href
  \let\href\LYC@bibliography@href
}
\newif\ifLYClegacyMicrotype
\@ifpackagelater{microtype}{2025/07/08}{}{\LYClegacyMicrotypetrue}
\IfFormatAtLeastTF{2025-06-01}{}{\LYClegacyMicrotypefalse}
\ifLYClegacyMicrotype
  \def\LYC@patch@showhyphens#1[#2]#3{%
    \expandafter\patchcmd\csname#1\endcsname
      {\color@begingroup}{\color@begingroup\pdfadjustspacing\z@}
      {}{\PackageError{lyc-layout}{Cannot patch showhyphens}{}}%
  }
  \def\LYC@keep@showhyphens[#1]#2{}
  \patchcmd{\MT@setup@expansion}
    {\MT@exp@cs\CheckCommand}{\LYC@patch@showhyphens}
    {}{\PackageError{lyc-layout}{Microtype compatibility patch failed}{}}
  \patchcmd{\MT@setup@expansion}
    {\DeclareRobustCommand\showhyphens}{\LYC@keep@showhyphens}
    {}{\PackageError{lyc-layout}{Microtype compatibility patch failed}{}}
\fi
\def\LYC@check@pagehead\@elt#1#2\@nil{%
  \@if@notdblfloat{#1}{}{\check@deferlist@stuck\do@startpage}%
}
\def\LYC@check@pagefloats{%
  \@ifx@empty\@deferlist{}{%
    \expandafter\LYC@check@pagehead\@deferlist\@nil
  }%
}
\@ifclassloaded{revtex4-1}{%
  \patchcmd{\do@startpage}
    {\check@deferlist@stuck\do@startpage}
    {\LYC@check@pagefloats}
    {}{\PackageError{lyc-layout}{Float scheduler patch failed}{}}%
}{}
\makeatother
\makeatletter 
  \patchcmd{\NAT@citex}
    {\@citea\NAT@hyper@{%
      \NAT@nmfmt{\NAT@nm}%
      \hyper@natlinkbreak{\NAT@aysep\NAT@spacechar}{\@citeb\@extra@b@citeb}%
      \NAT@date}}
    {\@citea\NAT@nmfmt{\NAT@nm}%
    \NAT@aysep\NAT@spacechar\NAT@hyper@{\NAT@date}}{}{}

  \patchcmd{\NAT@citex}
    {\@citea\NAT@hyper@{%
      \NAT@nmfmt{\NAT@nm}%
      \hyper@natlinkbreak{\NAT@spacechar\NAT@@open\if*#1*\else#1\NAT@spacechar\fi}%
        {\@citeb\@extra@b@citeb}%
      \NAT@date}}
    {\@citea\NAT@nmfmt{\NAT@nm}%
    \NAT@spacechar\NAT@@open\if*#1*\else#1\NAT@spacechar\fi\NAT@hyper@{\NAT@date}}
    {}{}
\makeatother

\newcommand\Msun{\text{M}_{\astrosun}}

\newcommand\HI{{\text{H}\,\textsc{i}}\xspace} 
\newcommand\HII{{\text{H}\,\textsc{ii}}\xspace} 
\newcommand\HeI{{\text{He}\,\textsc{i}}\xspace} 
\newcommand\HeII{{\text{He}\,\textsc{ii}}\xspace} 
\newcommand\thesanzoom{\mbox{\textsc{thesan-zoom}}\xspace}
\newcommand\thesan{\mbox{\textsc{thesan}}\xspace}
\newcommand\lumina{\mbox{\textsc{lumina}}\xspace}
\newcommand\thesanone{\mbox{\textsc{thesan-1}}\xspace}

\newcommand\arepo{\mbox{\textsc{arepo}}\xspace}
\newcommand\areport{\mbox{\textsc{arepo-rt}}\xspace}
\newcommand\colt{\mbox{\textsc{colt}}\xspace}

\newcommand\orcid[1]{\href{https://orcid.org/#1}{\adjustbox{trim={-.15\width 0 -.15\width 0\height},clip}{\includegraphics[height=9pt]{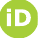}}}}
\newcommand{\appropto}{\mathrel{\vcenter{
  \offinterlineskip\halign{\hfil$##$\cr
    \propto\cr\noalign{\kern2pt}\sim\cr\noalign{\kern-2pt}}}}}

\makeatletter
\def\ApjSectionpenalty{\@M}
\renewcommand{\frontmatter@title@below}{\vspace*{-0.5\baselineskip}}
\makeatother
\AtBeginDocument{\clubpenalty=10000\widowpenalty=10000}
\hypersetup{pdftitle={The LUMINA Project: The Diversity of LyC Escape among the Sources of Reionization},pdfauthor={Yuan Bian, Aaron Smith, Oliver Zier, Mark Vogelsberger, Xuejian Shen, Rahul Kannan, Lars Hernquist, and Ali Sadain}}
\journalinfo{} 
\begin{document}
\title{The LUMINA Project: The Diversity of L\lowercase{y}C Escape among the Sources of Reionization}

\author{Yuan~Bian\orcid{0000-0002-0210-946X}$^{1\,\star}$}
\email[$^\star$ E-mail: ]{yuan.bian@utdallas.edu}
\author{Aaron~Smith\orcid{0000-0002-2838-9033}$^{1}$}
\author{Oliver~Zier\orcid{0000-0003-1811-8915}$^{2}$}
\author{Mark~Vogelsberger\orcid{0000-0001-8593-7692}$^{3,4}$}
\author{Xuejian~Shen\orcid{0000-0002-6196-823X}$^{2,3}$}
\author{Rahul~Kannan\orcid{0000-0001-6092-2187}$^{5}$}
\author{Lars~Hernquist\orcid{0000-0001-6950-1629}$^{2}$}
\author{Ali~Sadain\orcid{0009-0009-5786-7469}$^{1}$}

\affiliation{$^{1}$Department of Physics, The University of Texas at Dallas, Richardson, TX 75080, USA}
\affiliation{$^{2}$Center for Astrophysics $|$ Harvard \& Smithsonian, 60 Garden Street, Cambridge, MA 02138, USA}
\affiliation{$^{3}$Department of Physics, Kavli Institute for Astrophysics and Space Research, \mbox{Massachusetts Institute of Technology, Cambridge, MA 02139, USA}}
\affiliation{$^{4}$Fachbereich Physik, Philipps Universit\"at Marburg, D-35032 Marburg, Germany}
\affiliation{$^{5}$Department of Physics and Astronomy, York University, 4700 Keele Street, Toronto, ON M3J 1P3, Canada}

\begin{abstract}
In the $500\,$cMpc \lumina simulation, the dominant sources of escaping stellar Lyman-continuum (LyC) photons shift from low-mass to massive halos during reionization, yet this transition is much less apparent in ultraviolet (UV) light. Tracing photons to $R_{200}$ without dust, we find that halos of $10^9$--$10^{10}\,\Msun$ supply $65\%$ of the escaping photons at $z=11.93$. By $z=4.75$, halos above $10^{11}\,\Msun$ produce $66\%$ of the stellar ionizing photons and supply $74\%$ of those that escape. The growing ionizing output of stars drives a $23$-fold increase in escaped emissivity despite a declining photon-weighted mean escape fraction. If we distribute the $z=4.75$ photon supply among halo masses in the proportions measured at $z=11.93$, while retaining the later escape fraction in each mass bin, $31\%$ fewer photons escape. Smaller subvolumes can recover the mean escape fraction of massive halos yet underestimate the halo-to-halo scatter. Among $10^{10.5}$--$10^{11.5}\,\Msun$ halos at the later epoch, those with higher black-hole Eddington ratios have lower neutral hydrogen columns along stellar sightlines and higher stellar escape fractions. Weighted by escaping photons, the median halo mass in the full catalog rises roughly $200$-fold between these epochs, while the corresponding median UV luminosity rises $50$-fold intrinsically but only fourfold under an empirical attenuation law. Adding dust to the LyC calculation for the same sources and gas preferentially suppresses escape from massive halos and lowers the global escaped emissivity by $17\%$ at $z=4.75$. A LyC luminosity cut favors clear sightlines through massive halos yet can lower the sample's mean escape fraction. Even when we use sky-averaged escape fractions, hosts that pass the luminosity cut along more sightlines carry greater weight.
\end{abstract}


\maketitle


\section{Introduction}
\label{sec:intro}

During the epoch of reionization (EoR), radiation from the first luminous sources transformed the predominantly neutral intergalactic medium (IGM) into an ionized plasma \citep[for reviews, see][]{BarkanaLoeb2001, Wise2019}. The cosmic microwave background (CMB) constrains the integrated Thomson optical depth to $\tau_\text{CMB}=0.0544\pm0.0073$ \citep{Planck2020}. Quasar Ly$\alpha$ forest measurements favor reionization continuing below $z=6$ \citep{Bosman2022}, consistent with the long dark gaps seen at these redshifts \citep{Zhu2021DarkGaps}. At higher redshift, the visibility of Ly$\alpha$ emission from galaxies provides a complementary probe \citep{Pentericci2014, Kageura2025}, since neutral hydrogen in the intervening IGM scatters Ly$\alpha$ photons out of the line of sight \citep{Santos2004, Mason2018, Smith2022}. Before the midpoint of reionization, this favors the visibility of Ly$\alpha$ emitters in larger ionized bubbles \citep{NeyerLAE2026}. Connecting this history to its sources requires determining which galaxies produced the ionizing photons and how much of their radiation escaped.

We perform Monte Carlo radiative transfer calculations through the $500\,$cMpc \lumina radiation-hydrodynamic (RHD) simulation \citep{Oliver2026} to examine how changing production and transmission determine the escaped photon budget, and whether observable samples identify its main contributors. Smaller cosmological volumes contain few massive halos \citep{Iliev2014}. In \lumina we can measure both the range of escape fractions among these rare hosts and their share of the escaping photons. For star-forming galaxies, we write the usual relation between escaping Lyman-continuum (LyC) emissivity and UV luminosity density \citep{Robertson2013UDF, Munoz2024} as $\dot n_{\rm esc}=\rho_{\rm UV}^{\rm int}\langle f_{\rm esc}\xi_{\rm ion}\rangle_{L_{\rm UV}^{\rm int}}$. Here $\rho_{\rm UV}^{\rm int}$ is the intrinsic UV luminosity density, $\xi_{\rm ion}=\dot N_{\rm int}/L_{\rm UV}^{\rm int}$ uses the specific luminosity at $1500\,\text{\AA}$, and the mean is weighted by intrinsic UV luminosity. We measure angle-averaged $f_{\rm esc}$ to $R_{200}$, excluding absorption beyond that radius. Galaxies that produce many ionizing photons can contribute substantially to reionization even when only a small fraction escapes.

JWST UV luminosity functions now extend to $z\gtrsim10$ \citep{Harikane2023, Whitler2025UVLF, Weibel2026UVLF}. High ionizing efficiencies inferred for faint lensed galaxies \citep{Atek2024}, combined with escape prescriptions calibrated at low redshift \citep{Chisholm2022}, can imply reionization earlier than CMB and Ly$\alpha$ forest constraints allow \citep{Munoz2024}. In a stellar-mass-complete sample from the JWST Advanced Deep Extragalactic Survey (JADES), the inferred efficiency evolves more slowly, and the resulting photon budget can match these constraints for suitable escape fractions \citep{Simmonds2024}. Extrapolating either measurement to the full galaxy population depends on how well the sample represents the galaxies that supplied most of the photons.

Production and escape prescriptions can favor numerous faint galaxies \citep{Wise2014Faint, Finkelstein2019} or fewer luminous systems \citep{Sharma2016Bright, Naidu2020}. How bright those galaxies appear in the UV depends on their recent star formation and on dust attenuation. Dust suppresses the bright end of the modeled UV luminosity function \citep{Yung2019UVLF, Vogelsberger2020dust, Kannan2022b}, so a shift to more massive hosts can be harder to recognize in UV light. Direct LyC measurements at $z\simeq0.3$ \citep{Izotov2016, Flury2022} and $z\simeq3$ \citep{Vanzella2016Ion2, Steidel2018, Pahl2021} test escape diagnostics \citep{Flury2022Diagnostics}. Intergalactic \HI\ absorption increases with redshift \citep{Inoue2014IGM}, precluding comparable measurements during reionization. Even where the LyC is observable, a clear sightline can transmit a larger fraction of the ionizing radiation than escapes from the galaxy on average \citep{CenKimm2015, Paardekooper2015}.

Star formation and feedback link production to transmission through the interstellar medium (ISM). Young stars can remain embedded in optically thick gas while feedback and photoionization alter their escape paths \citep{Trebitsch2017}. In FIRE-2, earlier populations open paths that younger stars can keep ionized, while dust reduces transmission in massive systems \citep{Ma2020}. Binary evolution extends emission to later ages \citep{Ma2016Binaries, rosdahl2018sphinx}, changing how bright stars remain when paths become transparent. MEGATRON resolves these gas conditions at parsec scales \citep{Katz2025}, while \thesanzoom follows a multiphase ISM in cosmological zooms \citep{Kannan2025}. In these zooms, galaxies with high escape fractions are often past the peak of a burst, when the star-formation rate (SFR) averaged over $10\,$Myr is low relative to its $100\,$Myr average. UV magnitude is a better predictor of how many ionizing photons escape \citep{Summerfield2026}.

Cosmological RHD simulations place these sources in an evolving intergalactic radiation field \citep{Gnedin2014design, aurora2017, Kannan2022a, lewis2022short}. Higher-mass halos make a growing contribution to the escaping radiation in CoDa II \citep{Lewis2020CoDaBudget}. In \thesanone, the dominant contributors shift from galaxies of low stellar mass at $z\gtrsim7$ to more massive galaxies at later times \citep{Yeh2023}. TNG50 post-processing finds a wide range of escape fractions even among low-mass galaxies \citep{Kostyuk2023}, and in SPHINX a small fraction of galaxies supplies much of the escaping radiation at any given time \citep{sphinx2022}. Galaxies also cluster in regions where they alter the ionization state of the surrounding IGM \citep{Garaldi2022}, consistent with the enhanced Ly$\alpha$ transmission observed around [O\,\textsc{iii}] emitters at $z\simeq5.9$ \citep{Kashino2023EIGER}. These regions can supply more photons simply because they contain more sources.

We follow the stellar LyC budget in \lumina from $z=15$ to $4.75$. To quantify the effect of the shift toward massive halos, we vary the share of photons produced in each halo-mass bin while holding its escape fraction fixed. We then examine how escape at fixed mass varies with black-hole accretion, dust, and environment, and which contributors a UV or LyC luminosity cut would select.

The paper is organized as follows. Section~\ref{sec:methods} defines the sample and transfer calculation. Sections~\ref{sec:results} and~\ref{sec:regulation} examine the contributors and their transmission, and Section~\ref{sec:upclose} examines how escape varies with photon energy and viewing angle. In Section~\ref{sec:reionization_budget}, we compare the reionization histories inferred from the escaping radiation with the history measured in \lumina. Discussion and conclusions follow in Sections~\ref{sec:discussion} and~\ref{sec:conclusions}.

\section{Methods}
\label{sec:methods}

\subsection{The \textup{\lumina} simulation}
\label{subsec:lumina}

The \lumina simulation follows the coupled evolution of galaxies, black holes, and the IGM through hydrogen and helium reionization down to $z=3$ \citep{Oliver2026}. It evolves a comoving cube of side length $L_\text{box}=500\,$cMpc with $2\times6000^3$ resolution elements, at target gas and dark-matter particle masses of $3.6\times10^6$ and $1.9\times10^7\,\Msun$. The minimum gas and fixed dark-matter Plummer-equivalent softening lengths are $0.44$ and $1.77\,$ckpc, respectively. The cosmology follows the Planck 2018 TT,TE,EE+lowE+lensing+BAO constraints \citep{Planck2020}, with $\Omega_m=0.3096$, $\Omega_b=0.04897$, $H_0=67.66\,\mathrm{km\,s^{-1}\,Mpc^{-1}}$, $\sigma_8=0.8102$, and $n_s=0.9665$, and assumes massless neutrinos. For comparison, \thesanone evolves a $95.5\,$cMpc box with $2\times2100^3$ elements and a target gas mass of $5.8\times10^5\,\Msun$ \citep{Kannan2022a}.

\lumina uses the \areport extension \citep{Kannan2019, zier2024adapting} of the moving-mesh code \arepo \citep{springel2010pur, weinberger2020arepo}, with gas dynamics on a moving Voronoi mesh and TreePM gravity. Its galaxy-formation prescriptions follow IllustrisTNG \citep{Weinberger2017, Pillepich2018Model}. Above $n_{\rm H}=0.106\,\mathrm{cm}^{-3}$, cold gas forms stars stochastically and follows an effective equation of state (EoS) based on the two-phase ISM model of \citet{SpringelHernquist2003ISM}. Stellar evolution enriches the gas, while hydrodynamically decoupled winds supply stellar feedback. Black holes are seeded above a FoF mass of approximately $5\times10^{10}\,h^{-1}\,\Msun$, grow through Bondi--Hoyle accretion capped at the Eddington rate and through mergers, and inject thermal or kinetic feedback according to their accretion state. The implementation and its differences from IllustrisTNG are described by \citet{Oliver2026}.

On the same mesh, a GPU-accelerated moment solver transports radiation with an M1 closure \citep{Levermore1984, Dubroca1999}. Six energy bins cover $13.6\,$eV--$2\,$keV during hydrogen reionization. Photoionization, photoheating, and cooling are coupled to the non-equilibrium H/He ion abundances, which set the opacities inherited by our post-processing. The reduced light speed is $\tilde c=0.2\,c$, motivated by tests in smaller \thesan volumes \citep{Kannan2022a}. Its implications for the inherited gas state and late ionization fronts are discussed in Section~\ref{sec:caveats}. The dominant stellar sources use the Binary Population and Spectral Synthesis (BPASS) models \citep{BPASS2017, Stanway2018} with a Chabrier initial mass function \citep{Chabrier2003}.

Gas above the star formation density threshold is transparent to H/He photoabsorption in the radiation transport calculation \citep{Bulichi2025}. When heated above the effective EoS, this gas undergoes equilibrium cooling. Unresolved ISM absorption is represented by the constant transmission $f_\text{esc}^\text{ISM}=0.18$, applied to stellar ionizing radiation before it enters the resolved gas. This factor is independent of host properties, photon energy, and direction, and was calibrated in $100\,$cMpc test boxes to the end of hydrogen reionization \citep{Oliver2026}. All total escape fractions and reionization reconstructions in this work inherit that normalization.

Accreting black holes emit a composite active galactic nucleus (AGN) spectrum based on \citet{Shen2020}, with hard photons contributing to helium reionization \citep{mcquinn2009he, Shen2026}. X-ray binaries and hot interstellar gas supply additional high-energy radiation \citep{2014Pacucci, Madau2017} that can heat the IGM ahead of ionization fronts \citep{Pritchard2007, 2018Eide, ma2018, 2020Eide}. Below $z=4.75$, \lumina replaces transport below $54.4\,$eV by a uniform background and retains an AGN-only $54.4\,$eV--$2\,$keV transport bin. Self-shielding corrections to the background are introduced below $z=3.35$ \citep{Oliver2026}. Our analysis is restricted to $z\geq4.75$.

The initial conditions were generated at $z_\text{init}=49$ using separate transfer functions for baryons and dark matter, including their relative streaming velocities. Radiation and massless neutrinos also contribute to the expansion history \citep{Oliver2026}.

\subsection{Halo selection and sample}
\label{sec:halo_selection}

We construct the \lumina radiative-transfer sample from the Friends-of-Friends group catalogs \citep[FoF;][]{Davis1985}, selecting groups with at least one stellar source within $R_{200}$ and at least four gas cells within $2R_{200}$ (Section~\ref{sec:colt}). The escape-fraction catalogs contain $\sim30.2$ million halos at $z=4.75$ and $\sim27.3$ million at $z=5.50$. The $500\,$cMpc volume is approximately $144$ times that of \thesanone, providing $1{,}160$ cataloged halos with $M_{\rm halo}\geq10^{12}\,\Msun$ at $z=5.50$ and $4{,}448$ at $z=4.75$. At the resolution of \lumina, we can therefore measure both the contribution of these rare hosts to reionization and the variation in escape fraction from one halo to the next.

\begin{figure}
    \centering
    \includegraphics[width=\columnwidth]{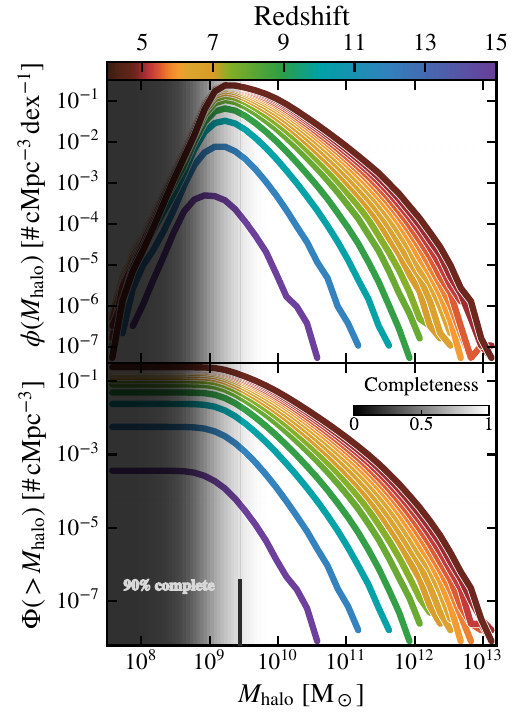}
    \caption{Number density of the selected halos. Top: differential number density $\phi(M_{\rm halo})$ per dex in halo mass, with color denoting redshift. Bottom: cumulative number density $\Phi(>M_{\rm halo})$ above each mass threshold. Gray shading shows the median cumulative selection completeness across snapshots, measured relative to all FoF groups. The lower-panel marker gives its $90\%$ threshold, $M_{\rm halo}\simeq10^{9.44}\,\Msun$.}
    \label{fig:mstar_halo_number_density}
\end{figure}

Throughout this paper, $M_{\rm halo}\equiv M_{200}$ denotes the mass enclosed within $R_{200}$, where the mean interior density is $200$ times the critical density. We define the cumulative selection completeness as the fraction of all FoF groups above a given halo mass that satisfy the initial particle-count criteria. The median completeness curve across the analyzed outputs reaches $90\%$ at $M_{\rm halo}\simeq10^{9.44}\,\Msun$ (Figure~\ref{fig:mstar_halo_number_density}). Quantitative interpretation of halo mass is restricted to $M_{\rm halo}\geq10^9\,\Msun$. A halo at this limit contains only $\sim50$ dark-matter particles (Appendix~\ref{app:mass_floor}).

We include stellar emission from groups below our halo-mass limit in the global photon budget (Appendix~\ref{app:low_mass_budget}). The FoF algorithm can link particles even in groups whose mean enclosed density falls short of $200\rho_{\rm crit}(z)$ at every resolved radius. Groups with $M_{200}=R_{200}=0$ have no spherical escape surface for \colt. We include their full BPASS photon rate in the intrinsic budget and assign their stars an escape fraction of $f_{\rm esc}^{\rm ISM}=0.18$ in both LyC calculations (Appendix~\ref{app:outside_sources}). At each snapshot we run both calculations for every halo that meets the transfer criteria. An independent BPASS census confirms that the transported stars and FoF-associated stars outside $R_{200}$ together account for more than $99.9993\%$ of the intrinsic ionizing luminosity of all FoF-associated stars at every analyzed epoch.

\begin{figure*}
    \centering
    \includegraphics[width=\textwidth]{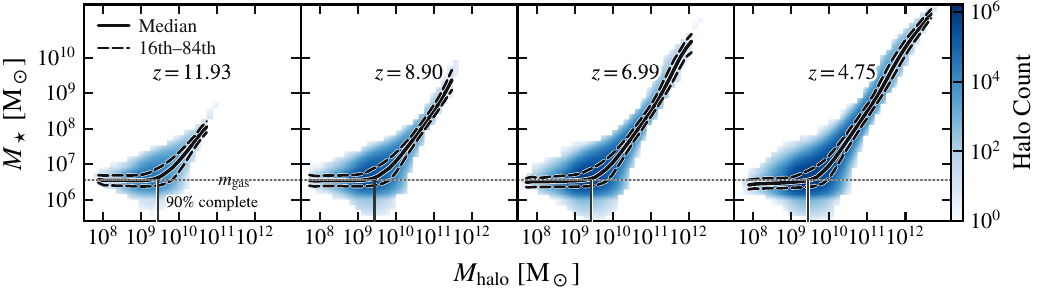}
    \caption{Stellar mass $M_\star(<R_{200})$ versus halo mass $M_{\rm halo}$ at $z=11.93$, $8.90$, $6.99$, and $4.75$ (left to right). Colors show counts per bin; curves mark medians and $16^\text{th}$--$84^\text{th}$ percentiles. The target gas-cell mass $m_{\rm gas}$, $3.6\times10^6\,\Msun$, marks an approximate single-star-particle scale, not a strict mass floor. Vertical markers show the median $90\%$ selection-completeness threshold, $10^{9.44}\,\Msun$, from Figure~\ref{fig:mstar_halo_number_density}.}
    \label{fig:mstar_mhalo_relation}
\end{figure*}

Figure~\ref{fig:mstar_halo_number_density} shows that low-mass halos remain numerically dominant while the abundance of massive systems grows rapidly. Figure~\ref{fig:mstar_mhalo_relation} connects this population to the stellar-mass coordinates used below. At $z=4.75$, halos of $10^{11}\,\Msun$ have a median stellar mass of approximately $10^{8.5}\,\Msun$. The width of the $16^\text{th}$--$84^\text{th}$ percentile range in stellar mass is about $0.6$\,dex near $10^{10}\,\Msun$ and $0.3$\,dex near $10^9\,\Msun$. The low-mass flattening occurs near the target particle mass, where discrete sampling limits interpretation of the stellar-mass distribution.

\subsection{Post-processing radiative transfer}
\label{sec:colt}

We post-process \lumina halos with the Cosmic Ly$\alpha$ Transfer code \citep[\colt;][]{Smith2015colt, Smith2019colt, Smith2022colt, McClymont2025colt}. It propagates Monte Carlo radiative-transfer (MCRT) packets through the three-dimensional gas distribution, including H/He photoabsorption and dust absorption and scattering. In passive mode, we hold the neutral hydrogen fraction $x_\HI$, the neutral and singly ionized helium fractions $x_\HeI$ and $x_\HeII$, and the temperature $T$ fixed at their snapshot values. The gas thus retains the effects of non-stellar radiation. EoS cells retain $x_\HI=0$ and $x_\mathrm{HII}=1$, with dust treated by the separate survival rule below. We measure escape when packets cross the spherical surface at $R_{200}$. For the sightline and matched-halo analyses, we label cells with $\mathrm{SFR}>0$ as EoS and those with $\mathrm{SFR}\leq0$ as non-EoS. The non-EoS sample can thus include gas heated above the effective EoS even at densities where \lumina treats the gas as transparent to H/He photoabsorption. Hydrogen in this hot gas is usually collisionally ionized.

For each halo we extract the gas cells and stellar particles that belong to its FoF group and lie within $2R_{200}$ of the group center. The gas between $R_{200}$ and $2R_{200}$ provides a buffer for the transport mesh around the escape surface. The sample requires at least one stellar source inside $R_{200}$ and four gas cells inside $2R_{200}$.

We assign intrinsic BPASS v2.2 spectra by stellar age and metallicity \citep{BPASS2017, Stanway2018}. Ages are the elapsed cosmic time between formation and the snapshot, calculated with the snapshot's expansion history, including radiation. Particles with non-positive formation times are winds and are excluded as sources. The BPASS age floor is applied only during spectral interpolation. The transported budget contains stellar emission, without nebular emission or diffuse ionizing recombination radiation.

For each halo, we launch $N_\gamma=\min(1000N_{\star,\rm input},10^7)$ photon packets, where $N_{\star,\rm input}$ is the number of stellar particles in the extracted \colt input. This sets the total number of packets, not a fixed allocation to each star. Each packet's emitting star is drawn with probability $p_j\propto\dot N_j^{0.75}$, and the packet carries a fraction $\dot N_j/(N_\gamma p_j\sum_k\dot N_k)$ of the total intrinsic photon rate of the emitting stars. This weighting samples faint stars more often relative to their luminosity while preserving their contribution to the photon budget. Photon frequencies are drawn directly from the selected star's BPASS photon spectrum.

Our fiducial calculation is dust-free, as in \lumina. For each halo we repeat the transfer with dust, keeping the stellar sources, gas state, and ISM factor fixed. We assign dust opacity from the gas metal content using the Milky Way grain model of \citet{WeingartnerDraine2001}. The dust-to-metal ratio (DTM) follows the relation calibrated by \citet{Vogelsberger2020dust} to match resolution-corrected TNG100 UV luminosity functions to observations,
\begin{equation}
\label{eq:dtm}
  \text{DTM}(z) = 0.9\left(\frac{z}{2}\right)^{-1.92}.
\end{equation}
The original calibration used the \citet{DraineLi2007} grain model in star-forming gas or gas with $T<8000\,$K, whereas our transfer uses the grain table above and retains dust in both neutral and ionized gas at $T\leq10^6\,$K, including effective-EoS cells. We remove dust only above this temperature. Effective-EoS cells are therefore transparent to H/He absorption but can still absorb LyC photons through dust. We adopt the redshift-dependent DTM without recalibrating it for these choices and extrapolate it beyond the original $2\leq z\leq10$ calibration range.

\colt traces photon packets emitted isotropically from stars inside $R_{200}$ through the Voronoi mesh to that spherical escape surface. The fraction of the emitted photon weight that crosses the sphere measures transmission through the resolved gas and, where included, dust. Multiplying by $f_{\rm esc}^{\rm ISM}=0.18$ gives the angle-averaged escape fraction, $f_{\rm esc}\leq0.18$.

\begin{figure*}
    \centering
    \includegraphics[width=\textwidth]{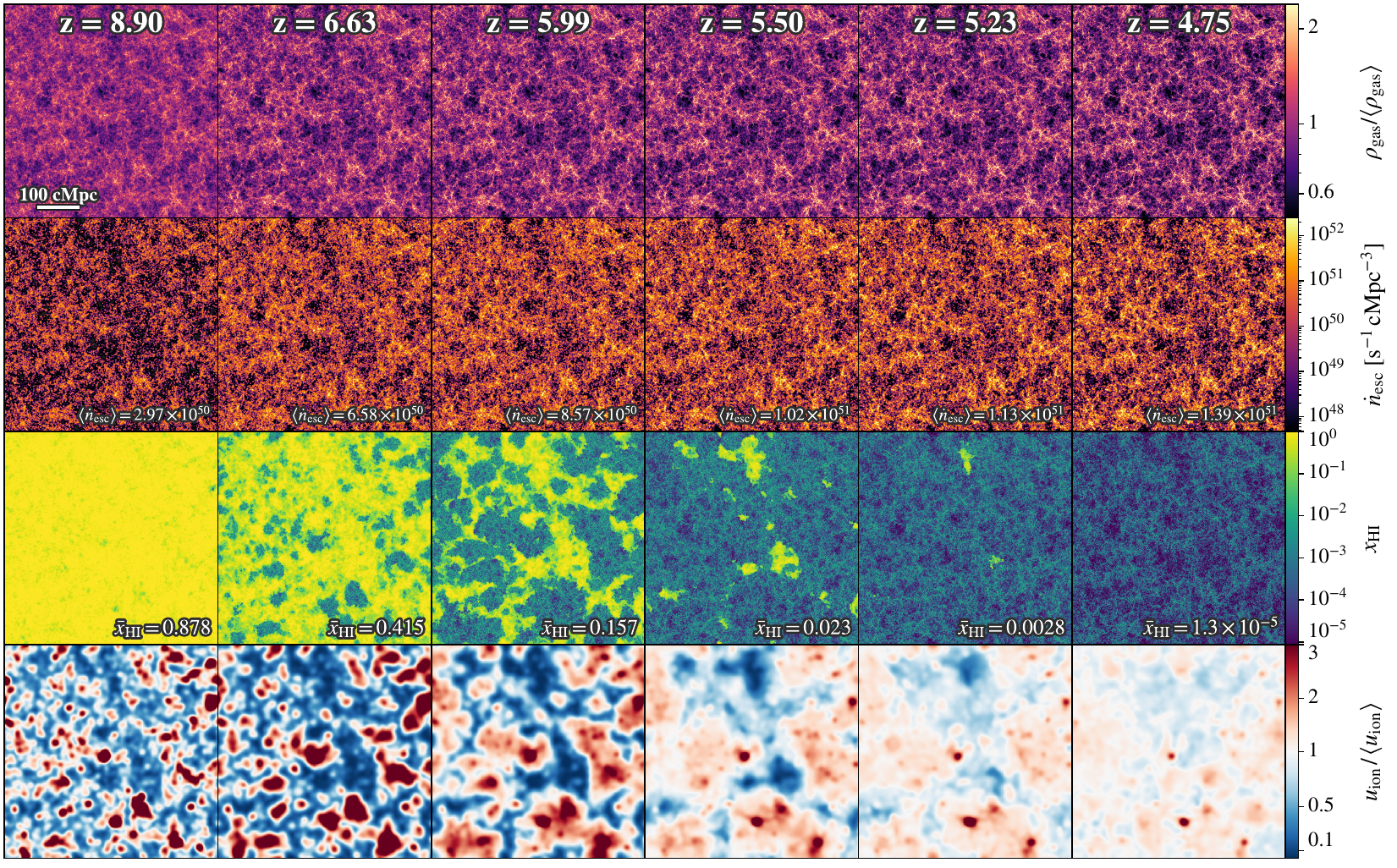}
    \caption{Large-scale structure and LyC escape in a $500\times500\,$cMpc field projected through $20\,$cMpc at six redshifts. Rows show: depth-averaged gas density relative to the full-box mean $\rho_{\rm gas}/\langle\rho_{\rm gas}\rangle$; dust-free escaped emissivity $\dot n_{\rm esc}$ per comoving volume, including ISM and outer-source corrections; mass-weighted neutral hydrogen fraction $x_{\rm HI}$; and depth-averaged on-the-fly $13.6$--$100\,$eV radiation energy density $u_{\rm ion}/\langle u_{\rm ion}\rangle$, Gaussian-smoothed at $\sigma=5\,$cMpc and normalized to its full-box mean. Annotations give full-box emissivity means and volume-weighted neutral fractions. In the bottom row, blue/white/red denote below/equal to/above the mean; the stretch is separately linear on each side of unity and clipped at the displayed limits. Each row shares a color scale across redshifts. The sources remain clustered along filaments as neutral regions shrink to islands and the ionizing radiation field becomes more uniform.}
    \label{fig:showcase}
\end{figure*}

FoF-associated stars outside $R_{200}$ contribute directly to the global budget but are not transported through the halo calculation. Such stars occur in $3.6\%$ of RT halos at $z=15$ and $11.4\%$ at $z=4.75$. Including groups with no internal stars, they supply $8.9$--$15.2\%$ of intrinsic emission across the analyzed outputs. We assign them unit outer-source transmission and retain $f_{\rm esc}^{\rm ISM}=0.18$. This is an assumed escape contribution, rather than a transfer measurement. Setting their transmission to zero instead lowers the global escape fraction by $1.6$--$2.7$ percentage points (Appendix~\ref{app:outside_sources}). For each halo we define
\begin{align}
\dot{N}_{{\rm int},i}^{\rm tot}
  &= \dot{N}_{{\rm int},i}^{\rm in}
  + \dot{N}_{{\rm out},i} \, , \\
\dot{N}_{{\rm esc},i}^{\rm tot}
  &= \dot{N}_{{\rm int},i}^{\rm in} f_{{\rm esc},i}
    + f_{\rm esc}^{\rm ISM}\dot{N}_{{\rm out},i} \, ,
\end{align}
where ``in'' denotes stars inside $R_{200}$ and $\dot{N}_{{\rm out},i}$ denotes the intrinsic photon rate from stars outside $R_{200}$. Halos with no stars inside $R_{200}$ but with outside sources are included through the same expression with $\dot{N}_{{\rm int},i}^{\rm in}=0$. Mass-binned global quantities assign these corrected photon rates to the host FoF halo mass or stellar mass.

For each snapshot, we define the volume-averaged intrinsic and escaped ionizing emissivities as
\begin{equation}
    \label{eq:emissivity}
    \dot{n}_{\rm int}(z) = \frac{1}{V}\sum_i \dot{N}_{{\rm int},i}^{\rm tot} \, ,
    \qquad
    \dot{n}_{\rm esc}(z) = \frac{1}{V}\sum_i \dot{N}_{{\rm esc},i}^{\rm tot} \, ,
\end{equation}
where the sum runs over all halos in the catalog and $V$ is the simulation volume. The global photon-rate-weighted escape fraction is their ratio, $\bar{f}_{\rm esc}(z) = \dot{n}_{\rm esc}/\dot{n}_{\rm int}$. These budgets include only FoF-associated stellar sources. Stars not assigned to any FoF group ($0.25\%$ by number at $z=4.75$) are excluded.

\subsection{Definitions and photon-budget conventions}
\label{sec:definitions}

The absorption channels $f_{\rm HI}$, $f_{\rm HeI}$, and $f_{\rm HeII}$ give the fractions of photons entering the resolved gas that are absorbed by \HI, \HeI, and \HeII, and $f_{\rm abs}$ is the dust-absorbed fraction. For a given transfer run, these absorption fractions and $f_{\rm esc}/f_{\rm esc}^{\rm ISM}$ sum to unity within Monte Carlo sampling error. The total escape fraction $f_{\rm esc}$ and its sightline and angle-averaged variants $f_{\rm esc}^{\rm LOS}$ and $f_{\rm esc}^{4\pi}$ include the ISM factor. Photon-rate-weighted means over the internal sources are
\begin{equation}
\label{eq:weighted_fx}
f_X(z)=
\frac{\sum_i \dot{N}_{{\rm int},i} f_{X,i}}
     {\sum_i \dot{N}_{{\rm int},i}} \, ,
\end{equation}
with $X\in\{{\rm esc},\ {\rm abs},\ {\rm HI},\ {\rm HeI},\ {\rm HeII}\}$ and $\dot N_{{\rm int},i}\equiv\dot N_{{\rm int},i}^{\rm in}$. Global emissivities and $\bar f_{\rm esc}$ instead use the outside-source-corrected rates in Equation~(\ref{eq:emissivity}).

We further decompose the transmission into three ionization bands set by the principal photoionization edges, \HI (13.6--24.6\,eV), \HeI (24.6--54.4\,eV), and \HeII ($>54.4$\,eV), weighting each band by its own photon rate. Massive halos ($M_\star(<R_{200})\geq10^{9.5}\,\Msun$) additionally carry frequency-resolved spectra, HEALPix escape maps \citep{Gorski2005} with $N_{\rm side}=10$ ($1200$ equal-area pixels over the full sky), and escape profiles about an adopted angular-momentum axis. Maps accumulate the weights of escaped packets in their final propagation directions rather than using a peel-off estimator. If $w_a$ is the escaped weight of packet $a$ normalized by the total intrinsic stellar photon rate, the directional and angle-averaged total escape fractions are
\begin{align}
 f_{\rm esc}^{\rm LOS}(p)&=f_{\rm esc}^{\rm ISM}N_{\rm pix}\sum_{a\in p}w_a\,,\\
 f_{\rm esc}^{4\pi}&=\frac{1}{N_{\rm pix}}\sum_p f_{\rm esc}^{\rm LOS}(p)\,.
 \label{eq:directional_escape}
\end{align}
Angular profiles are measured about a stable central angular-momentum axis combining stars and star-forming gas; the stellar axis is used when fewer than ten star-forming cells are available. Appendix~\ref{app:mu_shapes} gives the aperture selection and profile classification.

Global emissivities use rates corrected for sources outside $R_{200}$, whereas absorption, spectra, and maps use internal sources. Unless otherwise specified, we weight halos equally when reporting medians and $16^\text{th}$--$84^\text{th}$ percentiles. For the photon budget, we weight halos by their intrinsic or escaped photon rates (Appendix~\ref{app:estimators}).

\section{The global ionizing photon budget}
\label{sec:results}

\subsection{Evolution of emissivities and escape fractions}
\label{sec:global_budget}

Figure~\ref{fig:showcase} compares the gas structure, escaped emissivity, neutral fraction, and ionizing radiation field from $z=8.90$ to $4.75$. The gas retains a recognizable network of filaments and knots, while the escaped emissivity brightens along this structure. Extended neutral regions at early times give way to isolated neutral islands by $z=5.50$, with few remaining at $z=5.23$. A three-dimensional analysis of \lumina finds that the surviving islands tend to be elongated \citep{NeyerLumina2026}. Over the same interval, the smoothed radiation field shows weaker contrasts relative to the full-box mean, although local enhancements persist. Ionizing sources remain concentrated along the gas structure, while the shrinking neutral regions and declining radiation-field contrast trace the spread of ionization beyond those sources.

\begin{figure}
    \includegraphics[width=\columnwidth]{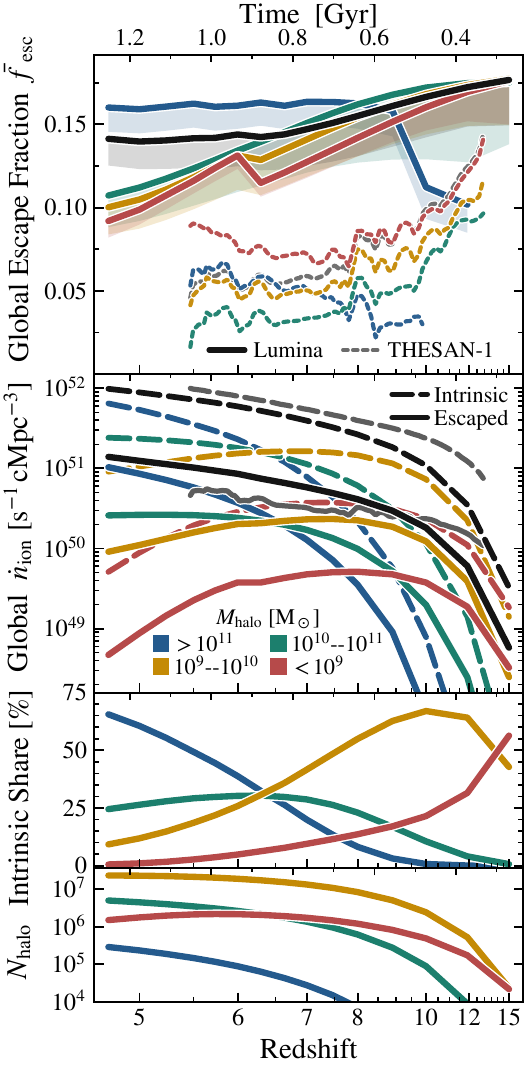}
    \caption{Dust-free global LyC budget by halo mass, compared with \thesanone \citep{Yeh2023}. Top: photon-rate-weighted total escape fraction $\bar f_{\rm esc}$ for \lumina (solid) and \thesanone (dotted), with ISM escape fractions $f_{\rm esc}^{\rm ISM}$ of $0.18$ and $0.37$. Colors denote mass bins; black and gray give global values. Shading brackets zero and unit outer-source transmission at fixed intrinsic rates. Second: intrinsic emissivity $\dot n_{\rm int}$ (dashed) and escaped emissivity $\dot n_{\rm esc}$ (solid); gray gives \thesanone global values. Third: mass-bin shares of global intrinsic production. Bottom: \lumina halo counts $N_{\rm halo}$. The two lowest \thesanone bins are photon-rate-weighted into one below $10^9\,\Msun$. Horizontal spacing is linear in cosmic time. Rising photon production outweighs the decline in mean escape.}
    \label{fig:global_lyc_budget}
\end{figure}

Figure~\ref{fig:global_lyc_budget} follows photon-rate-weighted escape fractions (top), intrinsic and escaped emissivities (second), intrinsic-production shares (third), and halo counts (bottom) in four positive-mass bins bounded by $10^9$, $10^{10}$, and $10^{11}\,\Msun$. All photon rates include outer sources, and the global sums also retain objects with non-positive or invalid halo-mass estimates. Between $z=11.93$ and $z=4.75$, the global escape fraction falls from $0.172$ to $0.141$, while intrinsic emissivity rises from $3.51\times10^{50}$ to $9.86\times10^{51}\,{\rm s^{-1}\,cMpc^{-3}}$. Escaped emissivity nevertheless grows from $6.05\times10^{49}$ to $1.39\times10^{51}\,{\rm s^{-1}\,cMpc^{-3}}$, a factor of $23$.

As massive halos become more abundant, they supply a larger share of both intrinsic and escaped emission. At $z=11.93$, halos of $10^9$--$10^{10}\,\Msun$ supply $64.6\%$ of the escaping photons. By $z=4.75$, halos above $10^{11}\,\Msun$ supply $74.3\%$. In stellar mass, the dominant contribution shifts from $10^6$--$10^7\,\Msun$ systems supplying $78.4\%$ to systems above $10^9\,\Msun$ supplying $66.5\%$. Massive hosts already supply most of the late intrinsic production; their additional advantage in escape is measured with EoS gas transparent to H/He absorption. The global escape fraction therefore evolves through both changing transmission within the source population and changing photon-production shares among its mass bins. Redshift-dependent escape fractions in ultraviolet-background models \citep{HaardtMadau2012, FaucherGiguere2020} encode these two effects in a single quantity.

Because global escape is weighted by photon production, we can ask how many photons would escape if the same total supply came from a different mix of hosts. For example, we hold total production and each mass bin's escape fraction fixed at $z=4.75$ and adopt the production shares measured at $z=11.93$. More photons then come from less transparent, lower-mass halos. The global escape fraction falls from $0.141$ to $0.098$, so $31\%$ fewer photons escape. Earlier production shares lower escape in every such comparison. The reduction is largest for the $z=15.02$ shares, when groups with one or two stellar particles supplied most photons. Applying later shares to earlier transmission can instead raise or lower escape. Appendix~\ref{app:fixed_composition} gives both directions of the comparison and tests their sensitivity to the choice of reference.

The \thesanone curves also show rising intrinsic emissivity toward lower redshift, accompanied by a steeper decline in global escape \citep{Yeh2023}. From $z\simeq12$ to $z\simeq6$, the escape fraction decreases by about $60\%$ in \thesanone, compared with $17\%$ in \lumina. The absolute values depend on the unresolved-ISM calibration and effective-EoS opacity adopted in each simulation, whereas the fractional decline removes the constant ISM prefactor. Declining escape consequently offsets more of the increasing photon supply in \thesanone, while the escaped emissivity follows the intrinsic growth more closely in \lumina.

\begin{figure}
    \centering
    \includegraphics[width=\columnwidth]{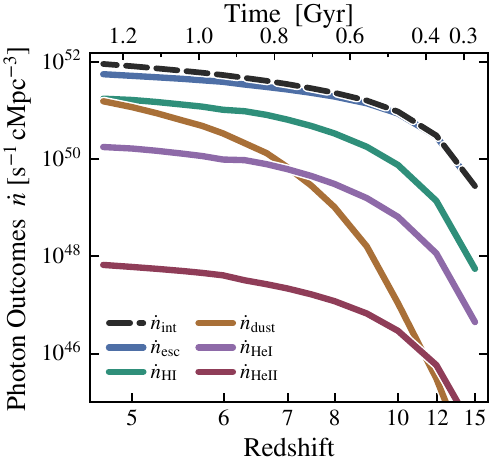}
    \caption{Resolved LyC photon-budget partition in the calculation with dust, using only stars inside $R_{200}$. Curves show the escaped photon rate $\dot n_{\rm esc}$ and the absorption rates $\dot n_{\rm HI}$, $\dot n_{\rm dust}$, $\dot n_{\rm HeI}$, and $\dot n_{\rm HeII}$ for \HI, dust, \HeI, and \HeII, respectively, all per unit simulation volume. They sum to the intrinsic emissivity $\dot n_{\rm int}$ (dashed). Neither the unresolved-ISM factor nor the outside-star correction is applied. Horizontal spacing is linear in cosmic time. By $z=4.75$, dust absorbs nearly as many of these photons as neutral hydrogen.}
    \label{fig:global_absorption_channels}
\end{figure}

Figure~\ref{fig:global_absorption_channels} follows the LyC photons from stars inside $R_{200}$ that enter the resolved gas. The plotted rates omit the unresolved ISM factor. Neutral hydrogen is the largest absorber, accounting for approximately $2\%$ of these photons at $z=15$ and $19.3\%$ at $z=4.75$. Dust absorption reaches $17.1\%$ at the latter epoch, while \HeI\ accounts for about $2\%$ and \HeII\ for less than $10^{-4}$. The growing dust share combines stronger attenuation in massive systems with their increasing contribution to intrinsic production.

\subsection{The growing contribution of massive halos}
\label{sec:mass_budget}

\begin{figure}
    \centering
    \includegraphics[width=\columnwidth]{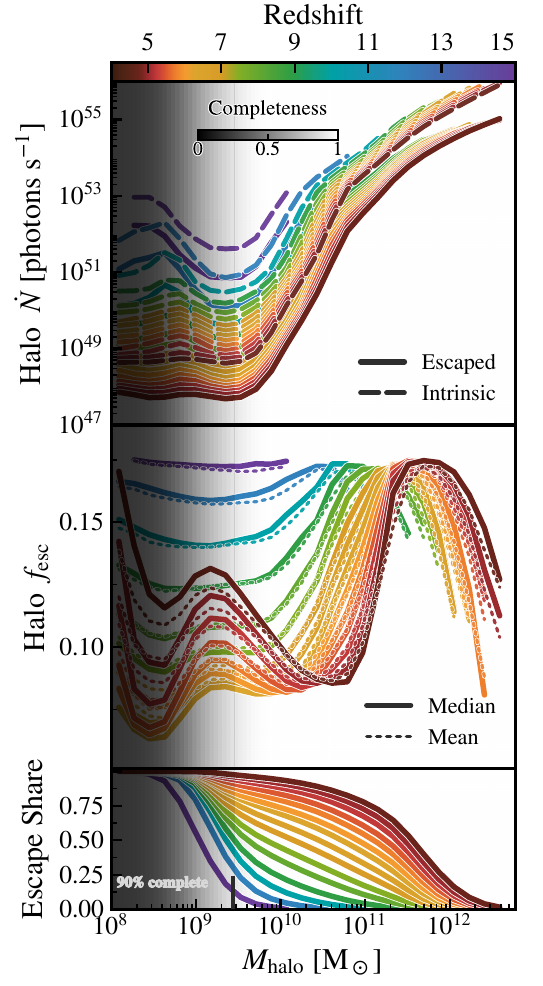}
    \caption{Halo-mass dependence of production, escape, and photon-budget contribution. Top: median intrinsic and escaped halo photon rates $\dot N_{\rm int}$ and $\dot N_{\rm esc}$. Middle: median (solid) and mean (dotted) total escape fraction $f_{\rm esc}$. Bottom: cumulative escaped-budget share above each halo-mass threshold $M_{\rm halo}$. Colors give redshift. Gray shading and the inset color bar show selection completeness; the stub marks the median curve's $90\%$ level, as in Figure~\ref{fig:mstar_halo_number_density}.}
    \label{fig:property_escape_sweep}
\end{figure}

Figure~\ref{fig:property_escape_sweep} connects the ionizing output and escape fraction of halos to their cumulative contribution. Photon production per halo rises strongly with mass, but transmission is non-monotonic, so the cumulative contribution depends on both quantities and on halo abundance. In the fiducial calculation, halos with a measured $0<M_{200}<10^9\,\Msun$ supply $56.2\%$ of escaped photons at $z=15.02$ but less than $1\%$ at $z=4.75$. We account separately for groups without a measured $M_{200}$ in Appendix~\ref{app:low_mass_budget}. By $z=4.75$, halos above $10^{11}\,\Msun$ supply $65.6\%$ of the intrinsic budget and $74.3\%$ of the escaped budget. Their dominance is already present in production; transmission adds $8.7$ percentage points to their share.

\begin{figure}
    \includegraphics[width=\columnwidth]{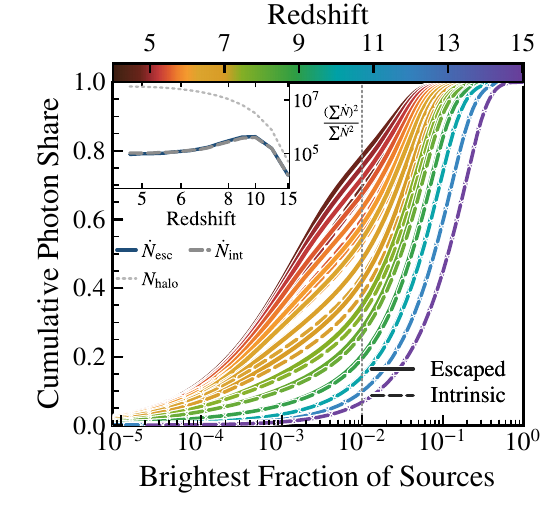}
    \caption{At later times, a smaller fraction of the cataloged sources accounts for most of the intrinsic and escaped emission. Curves give the cumulative shares of the escaped photon rate $\dot N_{\rm esc}$ (solid) and intrinsic photon rate $\dot N_{\rm int}$ (dashed) supplied by the brightest fraction of sources. Color denotes redshift, and the vertical guide marks the brightest $1\%$. The inset compares the effective contributor count, $(\sum\dot N)^2/\sum\dot N^2$, with the total count (dotted). RT halos and groups represented only by outer sources are counted once per FoF group, using the global outside-source prescription.}
    \label{fig:budget_concentration}
\end{figure}

As more massive halos take over, a progressively smaller fraction of all sources supplies a given share of the escaping photons (Figure~\ref{fig:budget_concentration}). At each epoch, ranking the sources by intrinsic or escaped photon rate yields similar cumulative shares. Most of the concentration in escaped emission is therefore already present in stellar production. The inset gives the effective number of contributors, which equals the number of cataloged sources only if they all contribute equally. This count peaks near $z=10$ and then falls while the catalog continues to grow, so the late budget is carried by fewer effective contributors in both relative and absolute terms. The $20\,$cMpc \textsc{sphinx} volume shows a similarly uneven distribution of escaping emissivity \citep{sphinx2022}.

\begin{figure}
    \centering
    \includegraphics[width=\columnwidth]{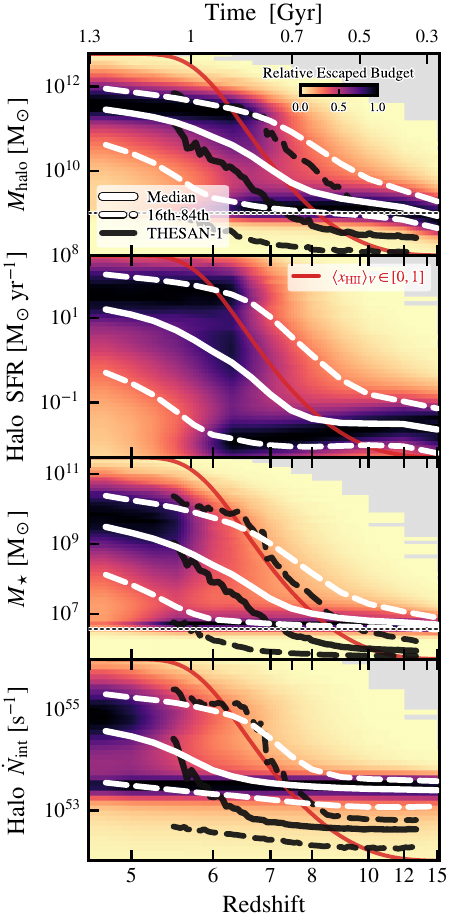}
    \caption{Dust-free escaped emission per dex in halo mass $M_{\rm halo}$, star formation rate (SFR), stellar mass $M_\star$, and intrinsic halo photon rate $\dot N_{\rm int}$, normalized separately at each redshift. White curves mark escaped-photon-weighted medians and $16^\text{th}$--$84^\text{th}$ percentiles; black gives \thesanone results \citep{Yeh2023}, except for SFR. Red shows the volume-weighted ionized hydrogen fraction $\langle x_\HII\rangle_V(z)$ on a linear $[0,1]$ scale across each panel. Dotted reference lines mark the $10^9\,\Msun$ halo-mass interpretation limit and $3.6\times10^6\,\Msun$ target particle mass, not selection or convergence bounds. Horizontal spacing is linear in cosmic time.}
    \label{fig:photon_weighted_percentiles}
\end{figure}

Figure~\ref{fig:photon_weighted_percentiles} follows the properties of the halos that carry this changing budget. Their masses evolve much more than their instantaneous ionizing output. From $z=11.93$, the first output with an escaped-budget median halo mass above $10^9\,\Msun$, to $z=4.75$, the median halo and stellar masses rise by $2.31$ and $2.73$\,dex, while the median intrinsic photon rate rises by only $1.16$\,dex. The median halo mass reaches $10^{10.62}\,\Msun$ at $z=6.29$, when the volume is approximately $72\%$ ionized, and first exceeds $10^{11}\,\Msun$ at $z=5.73$. The handover therefore continues through the final ionization stage, but accumulated mass does not translate proportionally into current ionizing output because stellar ionizing emission depends strongly on age \citep{BPASS2017, Stanway2018}. These percentiles describe the succession of contributing populations rather than the growth of individual galaxies.

The widening percentile bands show that the shift toward more massive hosts also spans a broader range of stellar masses and ionizing photon rates. The narrow early distributions partly reflect stellar sampling, with most escaped photons supplied by systems containing only one or two stellar particles. In Appendix~\ref{app:resolution_sensitivity}, we repeat the comparison with stricter stellar-particle and gas-cell cuts. The shift toward higher halo masses remains in every selection, although its amplitude is smaller when sparsely sampled stellar populations are excluded.

\subsection{Distribution functions of production and escape}
\label{sec:distribution_functions}

\begin{figure}
    \centering
    \includegraphics[width=\columnwidth]{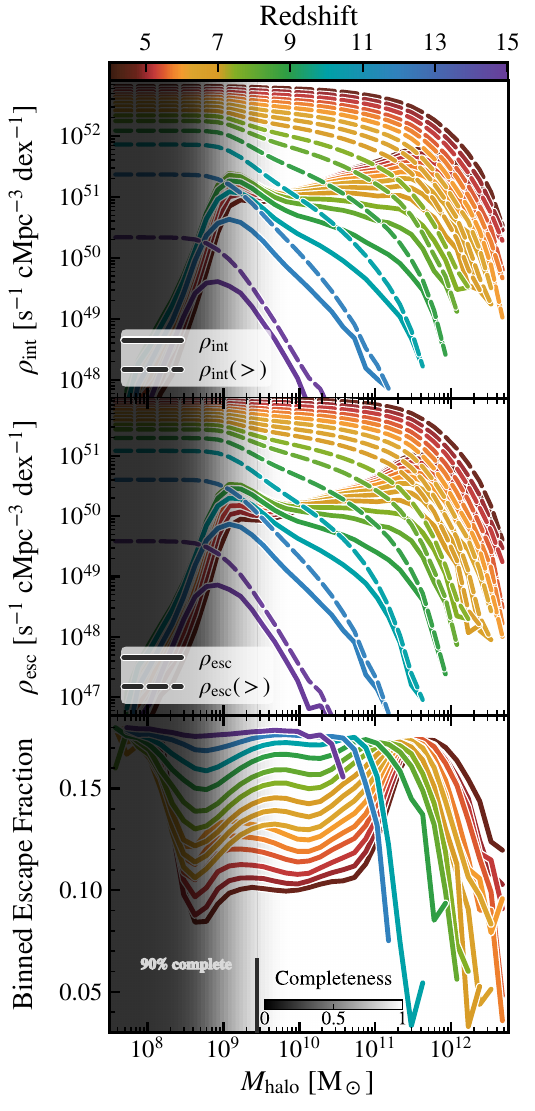}
    \caption{Ionizing production and escape versus halo mass. Top and middle: intrinsic and escaped emissivities per dex, $\rho_{\rm int}$ and $\rho_{\rm esc}$ (solid), $\rho_i=\dot n_i/\Delta\log_{10}M_{\rm halo}$, for bin contributions $\dot n_i$ to Equation~(\ref{eq:emissivity}) and width $0.15$\,dex. Dashed curves show $\sum_{j\geq i}\rho_j$, retaining the per-dex normalization of \citet{Yeh2023}; multiplying by the bin width gives cumulative emissivity. Bottom: photon-rate-weighted total escape, $\rho_{\rm esc}/\rho_{\rm int}$. Both budgets include outer sources. Colors give redshift; gray shading and the marker show selection completeness and its median $90\%$ threshold. At $z=6.29$, the higher peak is at low mass for intrinsic emissivity and at high mass for escaped emissivity.}
    \label{fig:photon_rate_density}
\end{figure}

Figure~\ref{fig:photon_rate_density} shows how much ionizing radiation stars produce (top) and how much escapes (middle) per decade in halo mass. From $z=11.93$ to $6.99$, both distributions peak near $10^{9.1}\,\Msun$. This early peak lies below the median $90\%$ completeness mass and close to the particle-sampling limits discussed above. As massive halos become more abundant, a second peak grows at high mass while the original peak remains near $10^9\,\Msun$.

In each mass bin, the ratio of escaped to intrinsic emissivity (lower panel) gives the mean escape fraction weighted by each halo's intrinsic photon rate. At early times, this fraction varies little with halo mass, so the two distributions have similar shapes. As reionization proceeds, escape declines more rapidly in low-mass halos. At $z=6.29$, the intrinsic emissivity is still slightly higher at the low-mass peak. However, about $12\%$ of the photons escape there, compared with $17\%$ at the high-mass peak. This difference is enough to reverse the order of the peaks in escaped emissivity. By $z=4.75$, massive halos dominate both production and escape, with a broad maximum in escaped emissivity near $10^{11.6}\,\Msun$.

This weighting also matters for interpreting the low-escape population. In Appendix~\ref{app:estimators}, we compare photon- and number-weighted escape-fraction distributions across the full RT halo sample. They differ most at intermediate epochs, when low-escape halos make up a substantial share of the source count but a smaller share of production. Equal weighting of halos would give these faint sources more influence than they have on the escaping budget.

\subsection{Relating LyC escape and observed UV magnitude}
\label{sec:muv}

\begin{figure}
    \centering
    \includegraphics[width=\columnwidth]{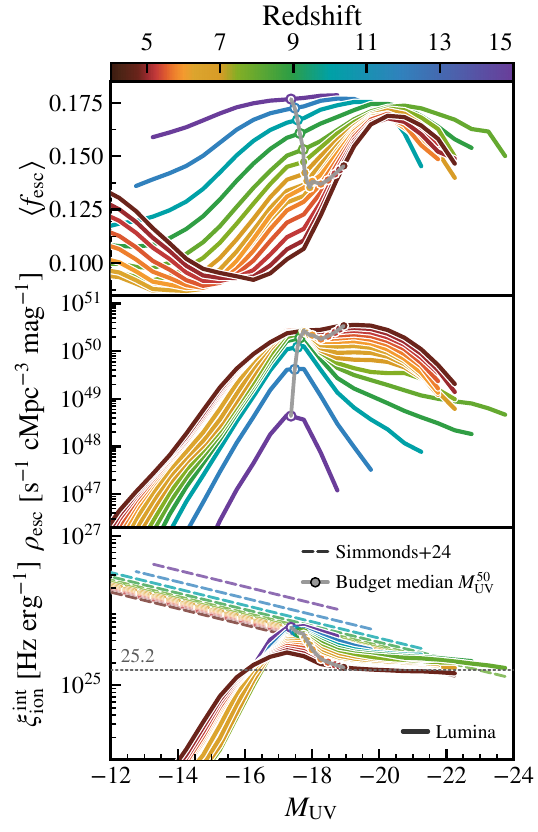}
    \caption{LyC escape and production versus attenuated FoF-group UV magnitude, colored by redshift. Both dust-free photon rates include outer sources. The ISM factor applies only to the escaped rate. Top: arithmetic mean escape fraction $\langle f_{\rm esc}\rangle$. Middle: escaped emissivity per magnitude, $\rho_{\rm esc}=\mathrm{d}\dot n_{\rm esc}/\mathrm{d}M_{\rm UV}$. Bottom: intrinsic ionizing photon production efficiency $\xi_{\rm ion}^{\rm int}=\sum\dot N_{\rm int}/\sum L_{\nu,1500}^{\rm int}$. Dashed curves show the emission-line-selected JADES fit \citep{Simmonds2024ELG}, extrapolated above $z=8.9$; the dotted line marks $\log_{10}\xi_{\rm ion}^{\rm int}=25.2$, a reference efficiency used in reionization-budget comparisons \citep{Robertson2015}, rather than a selection threshold. Escaped-budget medians $M_{\rm UV}^{50}$ are open circles where one- or two-star-particle groups supply over half the plotted budget, filled otherwise. At late times, emissivity and mean escape fraction peak at different UV magnitudes.}
    \label{fig:muv_xiion}
\end{figure}

UV luminosity functions and estimates of the ionizing photon production efficiency are commonly used to infer the ionizing emissivity of galaxies \citep{Robertson2015, Atek2024, Simmonds2024}. Figure~\ref{fig:muv_xiion} shows how the mean escape fraction, escaped emissivity, and intrinsic production efficiency depend on attenuated UV magnitude in \lumina. The mean in the top panel gives each group equal weight, while the emissivity in the middle panel measures how many escaping photons the groups in each magnitude bin supply together.

We obtain each FoF-group magnitude by summing the BPASS $1500\,\text{\AA}$ luminosities of all associated stellar particles after applying the empirical Small Magellanic Cloud (SMC) attenuation prescription of \citet{Gnedin2014design}, calibrated for CROC. This includes light from the central galaxy and any satellites. We use this prescription to assign UV magnitudes to the fiducial dust-free LyC budget, retaining its ISM and outer-source corrections. It changes a source's magnitude and selection without changing its escaped photon rate. We measure the effect of dust on LyC escape separately by adding dust opacity to the same gas and repeating the ionizing transfer.

The top and middle panels show that the highest mean escape fraction and the largest escaped contribution occur at different UV magnitudes. At $z\lesssim7$, mean escape is highest near $M_{\rm UV}=-20.25$, whereas the emissivity peaks at fainter magnitudes. Sources around $M_{\rm UV}=-18$ to $-16$ become less transparent toward lower redshift but remain important collectively through their abundance and photon production. In SPHINX, UV magnitude alone is likewise a poor escape predictor because it does not trace the neutral-gas conditions \citep{Choustikov2024Diagnostics}.

The middle panel also shows that the contributing sources brighten much less than their host masses increase. Between $z=11.93$ and $4.75$, the escaped-budget median halo mass rises by $2.31$\,dex, while the median attenuated magnitude moves from $-17.48$ to $-18.94$, only $0.59$\,dex in luminosity. Groups of similar UV brightness can thus supply most of the escaping photons at epochs when their typical halo masses differ substantially.

The bottom panel measures how many ionizing photons are produced per unit intrinsic UV luminosity, using $\xi_{\rm ion}^{\rm int}\equiv\sum\dot N_{\rm int}/\sum L_{\nu,1500}^{\rm int}$. This ratio weights individual efficiencies by intrinsic UV luminosity, although the sources are grouped by attenuated magnitude. For the same groups in the $M_{\rm UV}=-20.25$ bin at $z=4.75$, using attenuated UV luminosities in the denominator would raise the inferred efficiency by $1.17$\,dex, even though the stars produce the same number of ionizing photons. The choice of UV attenuation law also affects H$\alpha$-based measurements of $\xi_{\rm ion}$ at $z\simeq4$--$5$ \citep{Bouwens2016Xiion}.

The comparison curves use $\log_{10}(\xi_{\rm ion}/{\rm Hz\,erg^{-1}})=0.05z+0.11M_{\rm UV}+27.33$, the fit to Prospector-inferred efficiencies in the emission-line-selected JADES sample at $3.9\leq z\leq8.9$ \citep{Simmonds2024ELG}. Curves beyond this range are extrapolations. That study's H$\alpha$ estimates correct both H$\alpha$ and UV for attenuation and assume $f_{\rm esc}=0$. Our intrinsic UV denominator follows the attenuation-corrected convention, but our magnitude bins combine FoF-group light whereas JADES measures cataloged galaxies. The milder trends found in the separate mass-complete JADES sample \citep{Simmonds2024} further show why an emission-line-selected relation should not be assigned to every source contributing to the budget.

\begin{figure}
    \centering
    \includegraphics[width=\columnwidth]{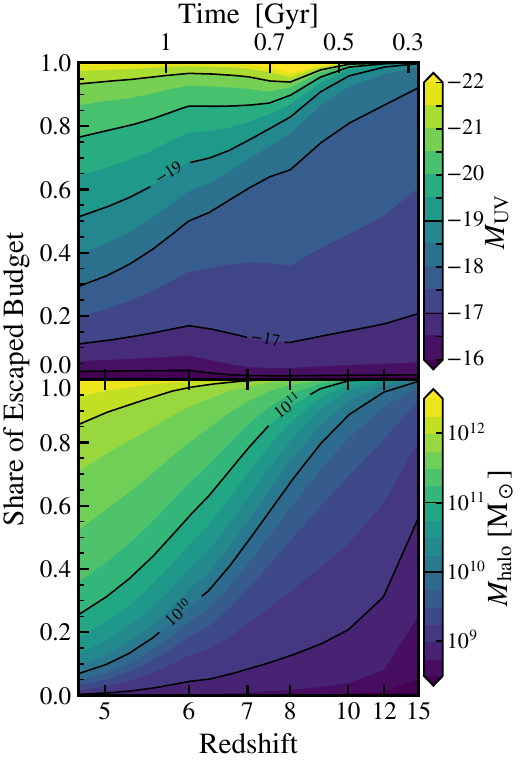}
    \caption{Cumulative share of the escaping LyC photons as a function of dust-attenuated FoF-group UV magnitude $M_{\rm UV}$ (top) and halo mass $M_{\rm halo}$ (bottom). At a given redshift, the share above each contour comes from brighter groups (top) or more massive halos (bottom). Color bins span $0.5$\,mag and $0.25$\,dex. Contours mark $M_{\rm UV}=-21$ to $-16$ and $10^9$--$10^{12}\,\Msun$, with selected levels labeled. Both panels use dust-free rates with ISM and outer-source corrections. Horizontal spacing is linear in cosmic time. From $z=11.93$ to $4.75$, the UV magnitude dividing the budget in half brightens by only $1.5$\,mag, while the corresponding halo mass grows by a factor of about $200$.}
    \label{fig:muv_truncation}
\end{figure}

\begin{figure*}
    \centering
    \includegraphics[width=\textwidth]{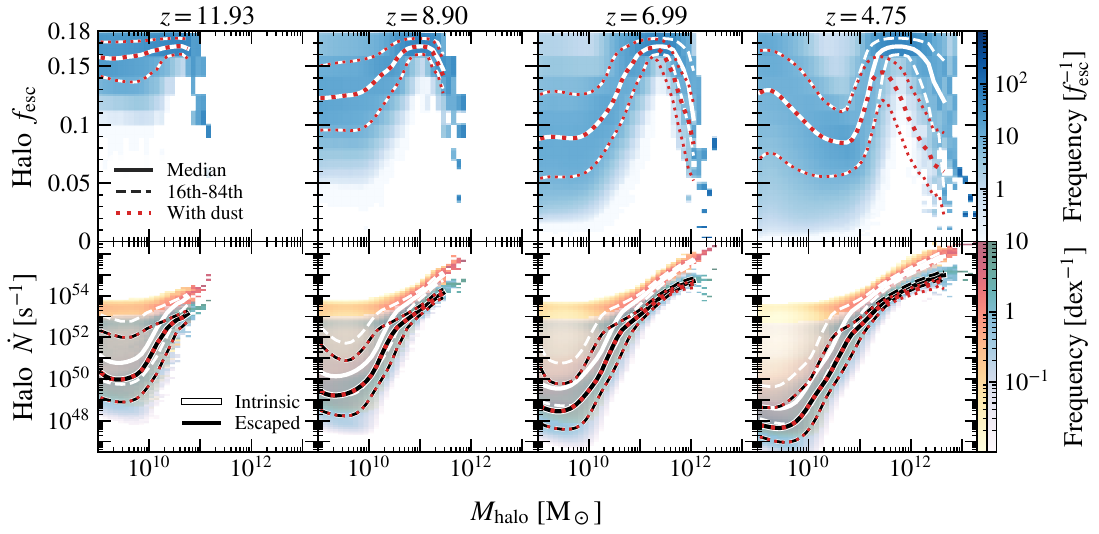}
    \caption{Conditional distributions of total escape fraction (top) and halo photon rates (bottom) at $z=11.93$, $8.90$, $6.99$, and $4.75$. Colors give frequency density within each bin of halo mass $M_{\rm halo}$, per unit $f_{\rm esc}$ above and per dex below; warm and cool lower-panel scales show intrinsic and escaped rates $\dot N_{\rm int}$ and $\dot N_{\rm esc}$. White curves trace escape fractions and intrinsic rates; black traces escaped rates. Solid and dashed curves give dust-free medians and $16^\text{th}$--$84^\text{th}$ percentiles; red dotted curves show the matched calculation with dust.}
    \label{fig:mhalo_ndot_density}
\end{figure*}

Figure~\ref{fig:muv_truncation} compares the escaped-budget shares supplied by sources above UV-brightness and halo-mass thresholds. The upper panel measures what a luminosity selection retains, while the lower panel follows the host masses of that same budget. Combined FoF-group light can exceed a brightness threshold even when each constituent galaxy falls below it, so these retained shares describe group selection rather than survey completeness for individual galaxies. Groups with $-21<M_{\rm UV}<-17$ supply $79$--$84\%$ of escaped emissivity at each output, despite the redistribution in halo mass. A brighter cut selects a more strongly evolving fraction: $M_{\rm UV}<-18$ excludes about $60\%$ of the budget at $z\simeq7$ but only $29\%$ at $z=4.75$. A fixed magnitude threshold therefore selects neither a fixed host-mass population nor a fixed share of ionizing output.

We examine how stellar sampling and UV attenuation affect these luminosity comparisons in Appendices~\ref{app:resolution_sensitivity} and~\ref{app:uv_attenuation}, respectively. Requiring at least ten stellar particles reduces the median luminosity shift by removing sparsely sampled early sources. For the attenuation test, we assign intrinsic and attenuated magnitudes to the same sources while holding their escaped photon rates fixed. Between $z=11.93$ and $4.75$, the median brightens by $1.70$\,dex in intrinsic luminosity but only $0.59$\,dex after attenuation. The adopted attenuation therefore accounts for much of the smaller apparent shift and moves sources below brightness thresholds without changing their escaped output. The small contribution from the faintest groups in our catalog leaves open how many photons came from ultra-faint galaxies below the simulation's resolution.

Star-formation variability can also change membership in a luminosity-selected sample \citep{MirochaFurlanetto2023}, as FIRE galaxies near a UV flux limit move into and out of detectability \citep{Sun2023Selection}. A UV-selected census thus depends on attenuation, star-formation phase, and the grouping of sources as well as on their ionizing output.

\section{The transmission of ionizing photons}
\label{sec:regulation}

\subsection{Non-monotonic mass dependence and black-hole accretion}
\label{sec:fesc_mass}

Figure~\ref{fig:mhalo_ndot_density} connects the growing contribution of massive halos to their transmission by comparing escape fractions in the upper panels with intrinsic and escaped photon rates below. Each mass bin describes the distribution of individual halos, rather than its summed photon contribution. Toward lower redshift, the lower-mass population becomes less transparent while a higher-transmission branch develops near $10^{11}$--$10^{11.5}\,\Msun$. At $z=6.99$, the dust-free median is nearly flat at $0.084$--$0.088$ across $10^9$--$10^{10}\,\Msun$ and rises above this range. By $z=4.75$, a broad minimum of approximately $0.081$ appears near $10^{10.5}$--$10^{10.8}\,\Msun$. Escape declines again at the highest masses, with dust strengthening that decline even as intrinsic photon rates continue to rise.

The broad escape distributions at fixed mass leave room for differences in star-formation history and gas structure. Higher-resolution simulations connect time-variable escape to young stars and feedback-cleared channels \citep{Kimm2014, Trebitsch2017}. Across six local compact starbursts of different ages, the strongest escape occurs in the youngest systems, before fast galactic winds appear \citep{Carr2026Winds}. These comparisons motivate examining the gas state alongside the source activity.

\begin{figure*}
    \centering
    \includegraphics[width=\textwidth]{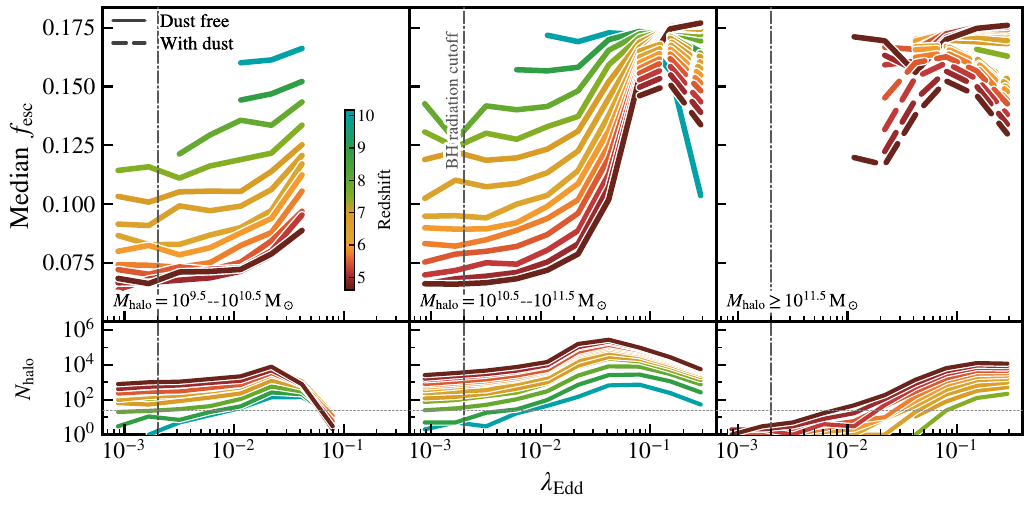}
    \caption{Median total stellar LyC escape fraction $f_{\rm esc}$ versus the Eddington ratio $\lambda_{\rm Edd}$ of the most massive black hole in each FoF group ($\epsilon_r=0.2$). Colors indicate redshift. Solid and dashed curves give the medians without and with dust for the same halos. We omit dashed segments where the medians differ by $0.0015$ or less. The lower panels give halo counts per bin starting at $\lambda_{\rm Edd}=10^{-3.2}$; the dotted line marks the minimum of $25$ halos required for a median. In \lumina, black holes emit ionizing photons above $\lambda_{\rm Edd}=0.002$ (dash-dotted line). In $10^{10.5}$--$10^{11.5}\,\Msun$ halos, the low-pressure correction to the Bondi rate mainly affects black holes with $\lambda_{\rm Edd}\lesssim0.02$. The rise in stellar escape is clearest in these halos at higher Eddington ratios.}
    \label{fig:bh_activity_split}
\end{figure*}

Figure~\ref{fig:bh_activity_split} compares stellar escape across black-hole accretion states within three halo-mass intervals. For each halo hosting an accreting black hole, we use the Eddington ratio $\lambda_{\rm Edd}=\dot M_{\rm BH}/\dot M_{\rm Edd}$ of the most massive black hole in the FoF group and retain only finite, positive values. The lower strips show the sample size supporting each median, with sparse accreting populations in the lowest-mass interval and few slow accretors in the highest-mass interval. The rise in stellar escape is clearest for halos of $10^{10.5}$--$10^{11.5}\,\Msun$. From $z=8.90$ to $4.75$, the midpoint of the fitted rise in median dust-free escape lies at $\lambda_{\rm Edd}=0.031$--$0.052$ (Appendix~\ref{app:agn_radiation}). At high accretion, dust-free medians approach the ISM-imposed maximum of $0.18$. When we add dust to the same sources and gas, the rise persists in this mass range, although fewer stellar photons escape around rapid accretors, particularly in massive halos at late times. The association alone cannot tell us whether black-hole activity caused the higher stellar escape.

The mass and accretion scales in this comparison have different origins. Black-hole occupation increases above the FoF seeding threshold of approximately $5\times10^{10}\,h^{-1}\,\Msun$ \citep{Weinberger2017, Pillepich2018Model}. This threshold applies to total FoF mass, while the figure bins halos by $M_{200}$. The cutoff for ionizing emission from black holes, $\lambda_{\rm Edd}=0.002$, lies well below the midpoint of the rise in stellar escape. The correction to the Bondi rate at low gas pressure \citep{Vogelsberger2013, Oliver2026} mainly affects black holes with $\lambda_{\rm Edd}\lesssim0.02$, although it can extend into the range where stellar escape rises. We therefore restrict the following sightline comparison to halos with $\dot M_{\rm BH}/\dot M_{\rm Bondi}>0.95$.

\begin{figure}
    \centering
    \includegraphics[width=\columnwidth]{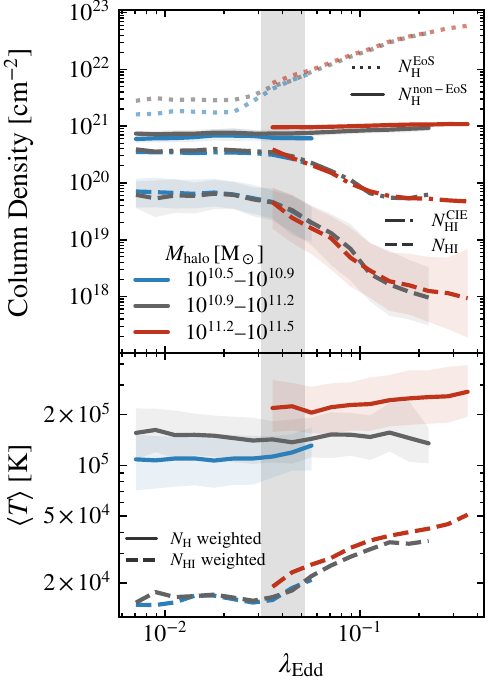}
    \caption{Gas columns and temperatures along sightlines from internal stars to $R_{200}$ at $z=4.75$. Stellar sources are sampled by intrinsic photon rate in $17{,}726$ halos whose most massive FoF black hole has $\dot M_{\rm BH}/\dot M_{\rm Bondi}>0.95$ (Appendix~\ref{app:agn_natural_experiment_diagnostic}). Top: non-EoS hydrogen $N_{\rm H}^{\rm non\text{-}EoS}$ (solid), neutral hydrogen $N_{\rm HI}$ (dashed), EoS hydrogen $N_{\rm H}^{\rm EoS}$ (dotted), and the neutral column in collisional ionization equilibrium $N_{\rm HI}^{\rm CIE}$ (dash-dotted). Bottom: mean non-EoS temperature $\langle T\rangle$ along the same rays, weighted by total (solid) or neutral (dashed) hydrogen column. Curves give halo medians in bins of Eddington ratio $\lambda_{\rm Edd}$ containing at least $40$ objects; colored bands, where shown, span the $16^\text{th}$--$84^\text{th}$ percentiles. The vertical gray band spans the Eddington ratios at which the rise in stellar escape is half complete (Figure~\ref{fig:bh_activity_split}). Neutral columns fall with increasing accretion while non-EoS hydrogen columns change little.}
    \label{fig:los_columns}
\end{figure}

At $z=4.75$, Figure~\ref{fig:los_columns} tests whether stellar photons encounter less gas around rapid accretors or whether less of that gas is neutral. Between the lowest and highest populated accretion bins at $10^{10.9}$--$10^{11.2}\,\Msun$, the median neutral hydrogen column falls by $1.81$\,dex even as the total non-EoS hydrogen column rises by $0.10$\,dex. The neighboring mass ranges show the same contrast. Most of the increase in total column comes from EoS gas, whose column rises by $0.73$--$1.19$\,dex but contributes no H/He absorption in this calculation.

The lower panel distinguishes the temperature of the full non-EoS column from that of the gas supplying the neutral absorption. Weighting the same paths by $N_{\rm HI}$ gives lower median temperatures than weighting by total non-EoS hydrogen in all three mass ranges. In the middle range, the neutral-column-weighted median rises from $1.5\times10^4$ to $3.6\times10^4\,$K across the accretion bins, whereas the total-hydrogen-weighted median changes by less than $0.1$\,dex between the endpoints in each mass range. To test whether the cell temperatures account for the loss of neutral hydrogen, we recompute the neutral column along each ray assuming collisional ionization equilibrium (CIE) at the temperature of each non-EoS cell. In all three mass ranges this gives higher neutral columns and a weaker decline with accretion than in the simulation. Collisional balance at the measured temperatures alone therefore does not reproduce the neutral columns.

To test whether the gas-state contrast reflects different host populations, we match rapid accretors ($\lambda_{\rm Edd}\geq0.08$) and slow accretors ($0<\lambda_{\rm Edd}\leq0.02$) in halo mass and SFR. For the $144$ halos in each group at $z=5.00$, the median mass-weighted neutral fraction of non-EoS gas within $0.25R_{200}$ is $0.0043$ for rapid accretors and $0.059$ for slow accretors, despite a difference of only $0.029$\,dex in mass-weighted log density. The contrast persists when we restrict the comparison to cool gas.

At comparable stellar output, late-time hosts with stronger instantaneous AGN emission generally transmit a larger fraction of their stellar photons. Among halos with positive AGN output, this association persists over $z=8.90$--$4.75$ after accounting for halo mass, SFR, black-hole mass, stellar output, and environment. We also track $200{,}102$ halo pairs from $z=5.00$ to $4.75$. At fixed changes in the same host properties, increasing Eddington ratio accompanies declining neutral hydrogen column, with a much weaker trend in total non-EoS hydrogen column. The relation persists for unchanged black-hole IDs and when AGN photon output replaces the accretion variable. These measurements link stellar escape to the ionization state of the gas without identifying whether AGN or correlated stellar radiation ionized it. We present the supporting analyses and methods in Appendix~\ref{app:agn_diagnostics}.

\subsection{Dust attenuation of stellar LyC emission}
\label{sec:discussion_dust}

\begin{figure}
    \centering
    \includegraphics[width=\columnwidth]{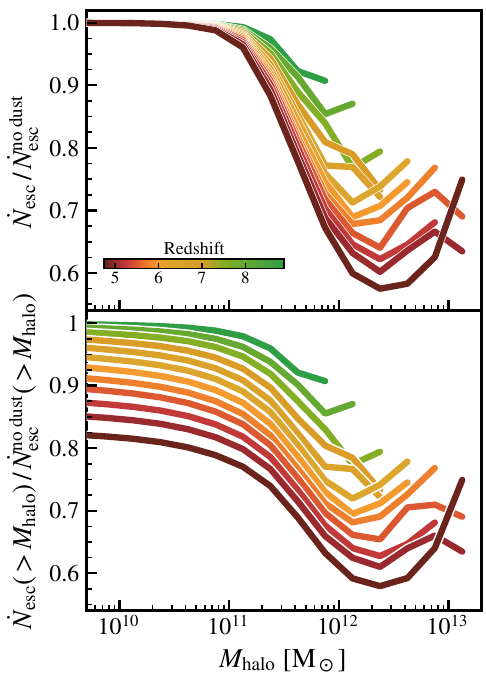}
    \caption{Adding dust to the same sources and gas suppresses LyC escape most strongly in massive halos. Top: ratio of summed escaped photon rates $\sum \dot N_{\rm esc}$ with and without dust in $0.25$-dex halo-mass bins. Bottom: ratio of sums over the current and all higher-mass bins, plotted at the current bin center. Both sums retain bins contributing at least $10^{-4}$ of the dust-free escaped budget. Colors give redshift, spanning $4.75\leq z\leq8.90$ where the net loss exceeds $0.05\%$.}
    \label{fig:dust_comparison}
\end{figure}

Figure~\ref{fig:dust_comparison} measures how adding dust changes the escaped output of the same stellar sources through the same gas state, keeping the ISM factor fixed. The upper panel compares escaped rates within each mass bin, while the lower panel combines the sources above each mass threshold. A ratio near unity means little output is lost to the added opacity. In individual mass bins below $10^{11}\,\Msun$, the ratio stays within approximately $1.2\%$ of unity, but the loss increases toward higher mass. At $z=4.75$, the ratio reaches $0.575$ near $10^{12.4}\,\Msun$, a $42.5\%$ reduction. FIRE-2 also finds lower massive-halo escape with dust, using a constant DTM of $0.4$ and SMC-like grains \citep{Ma2020}.

The effect on the full budget depends on how many photons these strongly attenuated systems would otherwise supply. At $z=8.00$, the bin near $10^{11.9}\,\Msun$ loses $14.6\%$ of its escaped output, yet the global loss is only $0.35\%$. As massive halos supply more of the photons and absorb a greater fraction of them in dust, the global reduction grows to $5.6\%$ at $z=5.99$, $14.0\%$ at $z=5.00$, and $17.2\%$ at $z=4.75$. Halos above $10^{12}\,\Msun$ lose $40.8\%$ at the last epoch. The $17.2\%$ reduction is relative to all photons that would otherwise escape, whereas the $17.1\%$ in Figure~\ref{fig:global_absorption_channels} counts dust absorption among photons entering the resolved gas from internal stars.

\begin{figure}
    \centering
    \includegraphics[width=\columnwidth]{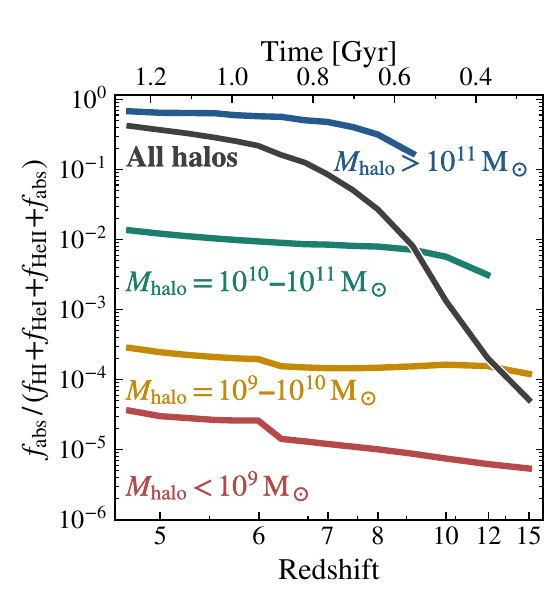}
    \caption{Relative absorption of LyC photons by dust and gas. We plot $f_{\rm abs}/(f_{\rm HI}+f_{\rm HeI}+f_{\rm HeII}+f_{\rm abs})$, weighting each fraction by the intrinsic photon rate of internal stars. We measure dust absorption $f_{\rm abs}$ in the run with dust and H/He absorption in the dust-free run. Colored curves use the four halo-mass bins of Figure~\ref{fig:global_lyc_budget}, and the dark gray curve shows the full population. Mass bins require at least $10^3$ halos. The horizontal coordinate is linear in cosmic time, with redshift labeled below. By $z\simeq6.6$, dust absorption in halos above $10^{11}\,\Msun$ exceeds H/He absorption in the dust-free calculation.}
    \label{fig:dust_channel_share_by_mass}
\end{figure}

Figure~\ref{fig:dust_channel_share_by_mass} compares the number of photons absorbed by dust with the number that H/He would absorb in the absence of dust. We normalize the dust absorption rate by the sum of these two rates, so equal rates give a ratio of $0.5$. At $z=4.75$, this ratio is below $3\times10^{-4}$ for halos below $10^{10}\,\Msun$, $0.014$ in the next mass decade, and $0.681$ above $10^{11}\,\Msun$. In the most massive halos, the ratio crosses $0.5$ between $z=6.99$ and $6.63$. The full-population ratio remains lower, at $0.420$ by $z=4.75$. DUSTiER likewise finds stronger dust attenuation in massive galaxies while neutral hydrogen remains the main obstacle to escape \citep{Lewis2023Dustier}.

\subsection{LyC escape in different environments}
\label{sec:environment}

\begin{figure}
    \centering
    \includegraphics[width=\columnwidth]{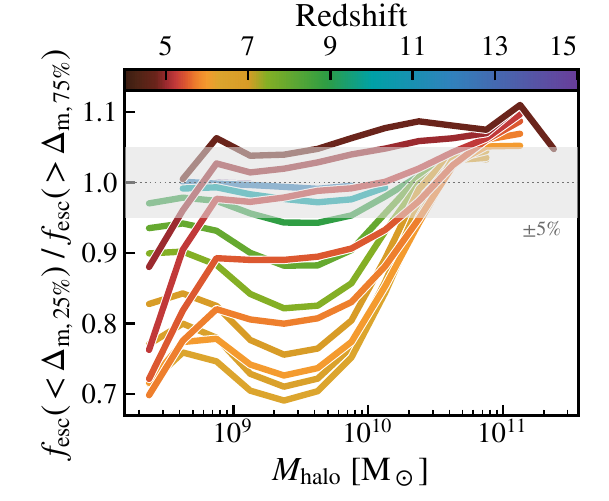}
    \caption{Ratio of median dust-free LyC escape fractions in the lowest and highest quartiles of the $5\,$cMpc matter overdensity $\Delta_{\rm m}$, defined across the source catalog at each redshift (color). We weight halos equally and require at least $2000$ halos in each of the two quartiles per $0.25$-dex mass bin. Gray marks the range within $5\%$ of unity. The dip below unity indicates enhanced escape from low-mass halos in dense regions around $z\simeq6$.}
    \label{fig:env_ratio}
\end{figure}

A larger supply of escaping photons from dense regions need not imply that their halos are more transparent. Figure~\ref{fig:env_ratio} tests whether escape fractions differ between environments at fixed halo mass. We deposit dark matter, gas, stars, and black holes on a periodic $512^3$ grid and smooth the density field with a spherical top-hat of radius $5\,$cMpc. At each snapshot we evaluate the total matter overdensity $\Delta_{\rm m}=\rho_{\rm m}/\bar{\rho}_{\rm m}$ at the FoF centers and define quartiles across the source catalog. Here $\bar{\rho}_{\rm m}$ is the volume mean. Within each mass bin we divide the median escape fraction in the least dense quartile by that in the densest, giving each halo equal weight. Ratios below unity indicate higher escape in dense regions.

Around $z\simeq6$, low-mass halos in dense regions transmit a larger fraction of their ionizing photons, but the difference narrows with increasing halo mass. For example, in the $10^{9.5}$--$10^{9.75}\,\Msun$ bin, just above the median $90\%$ completeness mass, the ratio falls from $0.943$ at $z=8.90$ to $0.704$ at $z=6.29$, when the volume is $72\%$ ionized. At this epoch the densest quartile has a $42\%$ higher median escape fraction than the least dense quartile in this bin, but only a $5\%$ advantage near $10^{10.4}\,\Msun$. The contrast in the lower mass bin then reverses slightly: the ratio reaches $1.029$ at $z=5.00$ and $1.048$ at $z=4.75$. We recover the same temporary enhancement at low masses with smoothing radii of $10$ and $20\,$cMpc. On large scales, overdense regions generally reionize earlier \citep{Iliev2006Geometry, Zhao2026Environment}, and the timing of external reionization can affect how much gas low-mass halos retain \citep{SobacchiMesinger2013} and how many stars they form \citep{Zier2025External}. Our measurement concerns the fraction of stellar photons that escape from halos of comparable mass in these different environments.

To measure how much each environment contributes to the escaped budget, we sum photon rates from internal stars across all halo masses. The densest quartile supplies $25.3\%$ of the escaping photons at $z=11.93$, $48.8\%$ at $z=6.29$, and $62.5\%$ at $z=4.75$. Between $z=6.29$ and $4.75$, its share of intrinsic production rises from $46.2\%$ to $58.7\%$. Dense regions thus supply a growing share of the escaping photons mainly because they produce more of them, even as the low-mass escape advantage fades. On larger scales, ionized bubbles grow around clustered sources \citep{Furlanetto2004Bubbles}. These bubbles tend to be larger in overdense regions \citep{Neyer2024}, and their sizes depend in part on which halos supply the photons \citep{McQuinn2007Morphology, Jamieson2025Bubbles}.

\section{The spectral and angular dependence of LyC escape}
\label{sec:upclose}

\subsection{Anatomy and anisotropy of massive leakers}
\label{sec:spectral_diagnostics}

\begin{figure*}
    \centering
    \includegraphics[width=\textwidth]{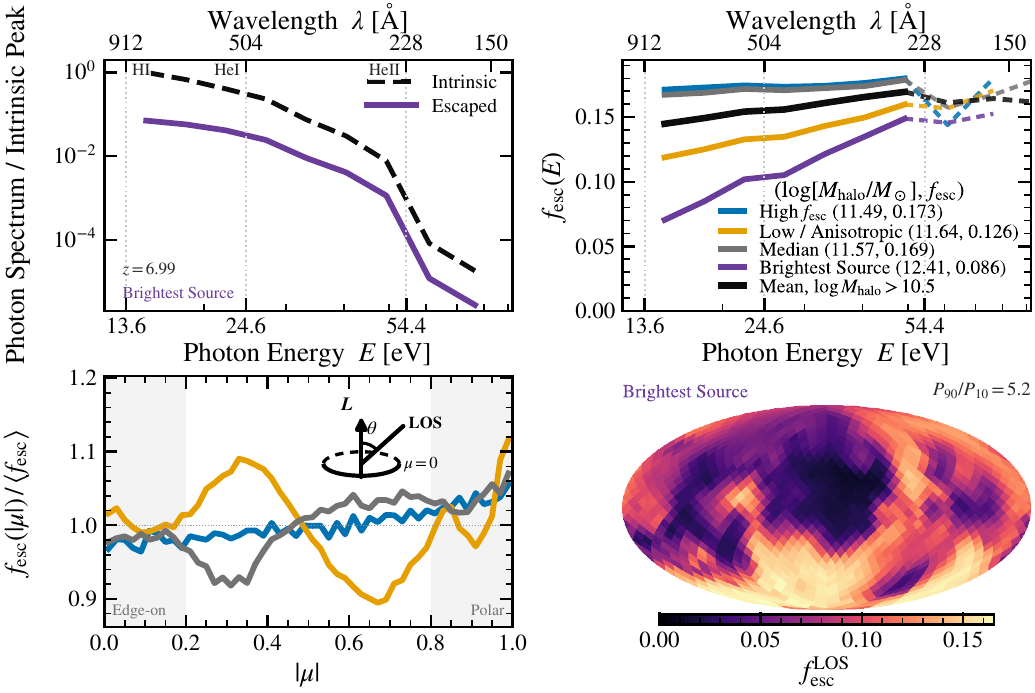}
    \caption{Spectral and angular escape for four dust-free halos at $z=6.99$, labeled by $(\log[M_{\rm halo}/\Msun],f_{\rm esc})$. Upper left: Brightest Source's intrinsic (dashed) and escaped (solid) spectra, normalized to its intrinsic peak. Upper right: escape fraction $f_{\rm esc}(E)$ versus photon energy $E$ (wavelength $\lambda$); black gives the photon-weighted massive-subsample mean above $10^{10.5}\,\Msun$. Dashed extensions indicate intrinsic spectra below $3\times10^{-4}$ of peak. Lower left: the three mass-matched profiles, azimuth-averaged, normalized by their angular means, and folded between hemispheres to $|\mu|$. The inset measures $\theta$ from the positive angular-momentum axis, with $\mu=\cos\theta$; gray marks $|\mu|<0.2$ and $|\mu|>0.8$. Lower right: Brightest Source's sky map in simulation coordinates. Among halos with measured spin axes and $11.45\leq\log(M_{\rm halo}/\Msun)<11.65$, High $f_{\rm esc}$ and Low / Anisotropic maximize the sky-percentile contrast $P_{90}/P_{10}$ in the upper and lower escape quartiles; Median lies closest to the median escape fraction. Brightest Source maximizes intrinsic luminosity above $10^{11.7}\,\Msun$.}
    \label{fig:representative_spectra}
\end{figure*}

For halos with $M_\star(<R_{200})\geq10^{9.5}\,\Msun$, we record the escaping stellar spectrum and map the directions in which the photons leave the halo (Figure~\ref{fig:representative_spectra}). The spectra show how intrinsic and escaping emission are distributed in photon energy, while their ratio isolates the energy dependence of transmission. The inclination profiles describe escape relative to the adopted angular-momentum axis, and the full-sky maps retain directional structure removed by angular averaging. Only stars inside $R_{200}$ contribute to the maps. Together, the mapped halos' internal stars supply about $8\%$ of the global dust-free escaped budget at $z\simeq7$ and $44\%$ at $z=4.75$.

We select three examples at $z=6.99$ to illustrate differences in spectral and angular escape at similar halo mass, together with an intrinsically bright, more massive source. The mass-matched examples have total escape fractions of $0.126$--$0.173$, whereas the bright source has $f_{\rm esc}=0.086$. Its spectral escape fraction rises most strongly between the \HI\ and \HeII\ edges, showing how preferential absorption of lower-energy photons by H/He hardens the escaping spectrum \citep{VernerFerland1996}. The more transparent examples retain flatter spectral escape fractions. These spectral products connect a measurement near the Lyman edge to the photon-integrated escape fraction: the two differ more when transmission varies strongly across the ionizing spectrum.

The lower panels compare inclination profiles with a full-sky map. We measure inclination relative to the angular-momentum axis to test whether more radiation escapes toward the poles or along the equatorial plane. Averaging over azimuth isolates the inclination dependence, and folding to $|\mu|$ combines the two hemispheres. The three mass-matched profiles stay within about $10\%$ of their angular means over most inclinations. The fourth halo's map instead retains individual sightlines and spans a factor of $5.2$ between its $90^\text{th}$ and $10^\text{th}$ percentiles. An averaged profile cannot recover this full directional contrast, which also depends on azimuthal structure and differences between hemispheres. Stacked spectra of local star-forming galaxies link escape to stellar feedback and neutral-gas geometry \citep{Flury2025Geometry}. In the lensed Sunburst Arc at $z=2.37$, LyC emission is detected from a compact star-forming region whose properties differ from those of the surrounding galaxy \citep{Kim2023Sunburst}.

\begin{figure}
    \centering
    \includegraphics[width=\columnwidth]{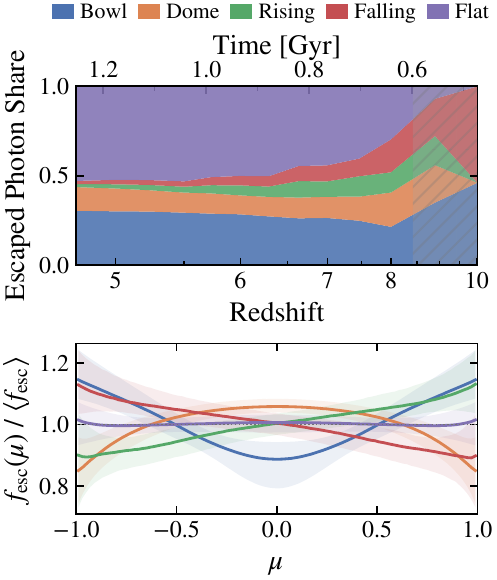}
    \caption{Angular-profile classes in the massive sample with dust (Appendix~\ref{app:mu_shapes}). Top: fractions of escaped photons from internal stars; hatched shading marks outputs with fewer than $100$ profiles. Horizontal spacing is linear in cosmic time. Bottom: median angular profiles $p(\mu)=f_{\rm esc}(\mu)/\langle f_{\rm esc}\rangle$ and $16^\text{th}$--$84^\text{th}$ percentiles, normalized by each halo's angular mean and pooled with equal weight over $174{,}723$ halo--snapshot entries at $4.75\leq z\leq10.01$. Signed $\mu=\cos\theta$ runs from one pole through the equator to the other, with $\theta$ measured from the positive adopted axis. Flat and Bowl profiles increasingly dominate escaped emission despite modest typical inclination contrasts.}
    \label{fig:mu_profile_shapes}
\end{figure}

Figure~\ref{fig:mu_profile_shapes} groups the massive halos by their inclination profiles in the calculation including dust, and measures their contributions to the escaped emission from internal stars. The upper panel shows how this escaped budget is shared among the classes, while the lower panel compares their typical profiles after normalizing each halo by its angular mean. The horizontal coordinate runs from one pole at $\mu=-1$, through the equatorial plane at $\mu=0$, to the opposite pole at $\mu=+1$. If the angular-momentum axis cannot be determined, these poles refer to the simulation $z$ axis (Appendix~\ref{app:mu_shapes}).

Moving from one pole through the equatorial plane to the other, Bowl profiles dip around the plane and rise toward both poles. Dome profiles instead peak around the plane, while Flat profiles remain nearly constant with inclination. Rising and Falling describe the same type of hemispheric imbalance: escape is stronger toward one pole than the other. Their names distinguish whether the profile rises or falls along the adopted signed axis; reversing that axis exchanges the two labels. Even a Flat azimuth-averaged profile can contain preferred escape directions in its full-sky map.

From $z\simeq8$ to $4.75$, the Flat and Bowl classes grow from supplying about $51\%$ to $83\%$ of the mapped sample's escaped photon rate, with most of the increase established by $z\simeq6$. This growing escaped share is not accompanied by strong typical inclination dependence. In the profiles pooled across epochs, the normalized Bowl median rises from $0.89$ near the plane to $1.15$ near the poles, while the Flat median remains within $1.5\%$ of unity. The increasingly dominant contributors therefore tend to have either little inclination dependence or a modest preference for polar escape. These azimuth-averaged profiles do not retain the stronger variation among individual directions visible in the full-sky escape maps.

\subsection{Band-resolved escape and spectral hardening}
\label{sec:hardness}

\begin{figure}
    \centering
    \includegraphics[width=\columnwidth]{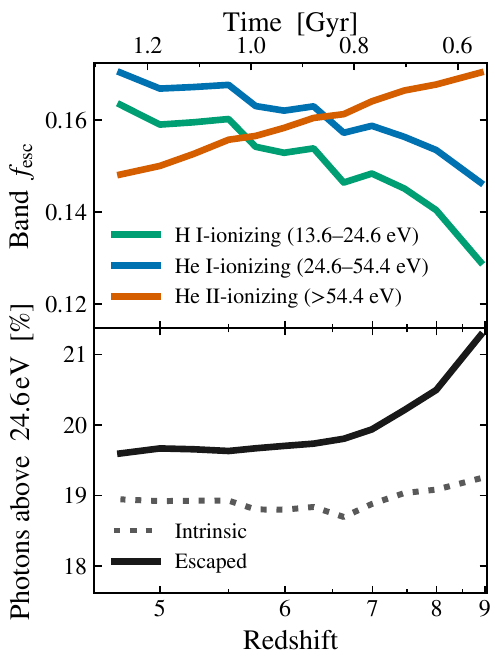}
    \caption{Band-resolved escape and spectral hardening in the dust-free massive subsample ($M_\star(<R_{200})\geq10^{9.5}\,\Msun$). Top shows the total escape fraction $f_{\rm esc}$ in each of three energy bands, weighted by the intrinsic photon rate within each band and including $f_{\rm esc}^{\rm ISM}=0.18$. Bottom shows the fraction of all ionizing photons with energy $E>24.6$\,eV before (dotted) and after (solid) escape. The twelve snapshots span $4.75\leq z\leq8.90$ and each contain at least $50$ halos with spectra. Horizontal spacing is linear in cosmic time. The escaping spectrum is slightly harder than the intrinsic spectrum at every epoch, although the difference narrows toward lower redshift.}
    \label{fig:band_escape}
\end{figure}

Figure~\ref{fig:band_escape} measures how energy-dependent escape changes the spectrum of the dust-free massive population, comparing transmission in each ionization band above with the high-energy photon share before and after escape below. Between $z=8.90$ and $4.75$, photon-weighted escape in the 13.6--24.6 and 24.6--54.4\,eV bands rises overall from $0.129$ and $0.146$ to $0.163$ and $0.170$, with the latter band more transparent at every epoch. Above $54.4$\,eV, escape instead declines from $0.170$ to $0.148$, crossing below the \HeI-ionizing band by $z=6.29$ and the \HI-ionizing band by $z=5.50$. Each helium edge opens an additional absorption channel \citep{VernerFerland1996}, so the declining cross-section of one species does not guarantee greater transmission at every higher energy. The rare $>54.4$\,eV photons have greater Monte Carlo sampling uncertainty.

The intrinsic and escaped fractions in the lower panel refer to the same source population at each snapshot, so their difference measures how transmission changes its spectrum. The adopted BPASS spectra \citep{Stanway2018} give an intrinsic fraction above $24.6$\,eV within $18.7$--$19.3\%$, while the escaped fraction is higher at every epoch. This modest hardening weakens toward lower redshift: the excess narrows from $2.0$ percentage points at $z=8.90$ ($21.3\%$ versus $19.3\%$) to $0.7$ at $z=4.75$ ($19.6\%$ versus $18.9\%$). By the latter epoch, transmission factors of $0.91$ and $0.94$ in the two lower-energy bands leave little differential absorption. Age-dependent source hardening, including emission from binary-stripped stars \citep{Gotberg2019Spectra}, enters both sides of the comparison through the adopted stellar spectra. The energy-independent ISM factor cancels, leaving the measured filtering to non-EoS H/He opacity. The calculation assigns no additional spectral filtering to EoS gas or unresolved birth clouds.

\subsection{Single-sightline measurements and observational bias}
\label{sec:sightline_bias}

\begin{figure}
    \centering
    \includegraphics[width=\columnwidth]{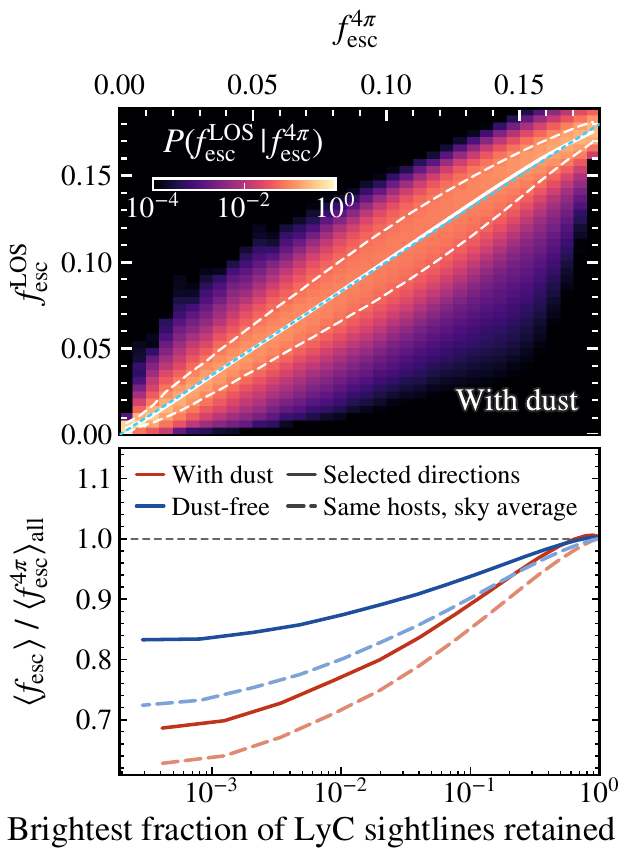}
    \caption{Sightline scatter and luminosity selection in the massive mapped sample, pooling snapshots. Top: total sightline escape $f_{\rm esc}^{\rm LOS}$ versus host sky mean $f_{\rm esc}^{4\pi}$, both with dust. Each column is normalized to unit probability. White curves give the binned median (solid) and $16^\text{th}$--$84^\text{th}$ percentiles (dashed); the cyan dotted line marks equality. Bottom: at each selected fraction, we keep the brightest host--sightline pairs in escaping LyC luminosity $\dot N_{\rm int}f_{\rm esc}^{\rm LOS}$. Moving left selects fewer, brighter sightlines. The solid curve averages $f_{\rm esc}^{\rm LOS}$ along those directions. The dashed curve uses the same pairs, replacing each sightline value with its host's sky mean $f_{\rm esc}^{4\pi}$. Both are divided by the mean sky escape fraction of all mapped hosts in the corresponding run (red, with dust; blue, dust-free), counting each halo once per snapshot. We exclude outer sources and IGM attenuation. The gap between the solid and dashed curves measures the effect of viewing angle. Both can fall below unity because intrinsically luminous hosts can pass the cut even when only a modest fraction of their photons escapes.}
    \label{fig:sightline_bias}
\end{figure}

The top panel of Figure~\ref{fig:sightline_bias} compares escape along each sightline with the sky mean of its own host in the calculation with dust. Viewing a host from different directions leaves its stars and gas fixed; we pool these sightlines in bins of host sky mean, $f_{\rm esc}^{4\pi}$. The binned median lies close to equality. The $16^\text{th}$--$84^\text{th}$ percentile interval is approximately $0.035$--$0.061$ near $f_{\rm esc}^{4\pi}=0.05$, compared with $0.159$--$0.176$ near $0.17$, so a single direction can differ more from the host mean in fractional terms for weak leakers. In the low-redshift sample of \citet{Jaskot2024Predictors}, reproducing the strongest observed escape requires sightline \HI\ absorption information beyond global galaxy properties, suggesting favorable orientations.

The lower panel separates two effects of selecting bright LyC sightlines. Within each host, the cut favors directions along which more photons escape. Across hosts, a galaxy that produces many ionizing photons can pass the same cut even if its escape fraction is modest. Replacing each selected sightline by its host's sky mean removes the first effect. The host still enters the average once for every direction that passes the cut, whereas the reference line at unity gives each halo equal weight per snapshot. For example, when we retain the brightest $13.4\%$ of pairs with dust across all snapshots, the mean escape fraction along the selected directions is $91.0\%$ of the full-sample mean (solid red). Using the sky averages of the same hosts gives $87.2\%$ (dashed red). Favorable viewing angles thus raise the mean by $4.3\%$, yet it remains below the population average. At $z\simeq8$ alone, the same luminosity threshold retains about half the pairs. Their mean escape fraction falls from $1.032$ to $0.965$ times the full-sample mean at that epoch when we replace the selected directions with their hosts' sky averages. Real surveys also preferentially detect LyC through transparent IGM sightlines \citep{Bassett2021IGM}; programs such as PIE model both galaxy selection and IGM transmission \citep{Beckett2025PIE}.

\section{Implications for reionization}
\label{sec:reionization_budget}

\begin{figure}
    \centering
    \includegraphics[width=\columnwidth]{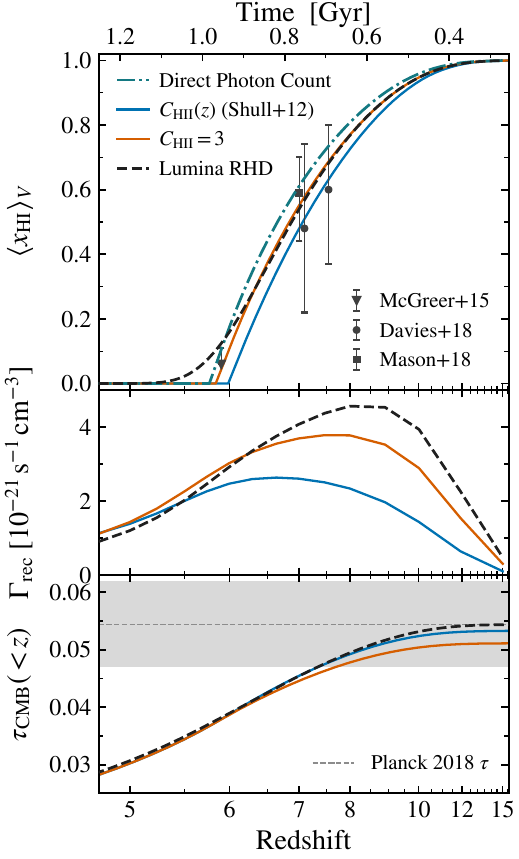}
    \caption{Reionization from the dust-free stellar budget. Top: the volume-weighted neutral hydrogen fraction $\langle x_{\rm HI}\rangle_V$ measured in \lumina RHD (black dashed), the homogeneous histories for $C_\HII(z)$ \citep[blue;][]{Shull2012} and $C_\HII=3$ (orange), and the uniform-density equivalent of the net photon count (teal dash-dotted), with observational constraints \citep{McGreer2015, Davies2018, Mason2018}. The count adds the assigned outer-source contribution to escape at $R_{200}$ and subtracts recombinations in RHD gas at $\rho/\bar\rho<100$. Middle: the measured hydrogen recombination rate $\Gamma_{\rm rec}$ \citep[black dashed;][Figure~3]{Sadain2026} and both clumping models at the RHD ionized fraction, per full physical box volume. Bottom: cumulative Thomson optical depth $\tau_{\rm CMB}(<z)$ for the clumping models and mass-weighted RHD history \citep[black dashed;][]{Smith2026Tau}; gray marks Planck's $0.0544\pm0.0073$ \citep{Planck2020}. Spacing is linear in cosmic time. Similar midpoints and optical depths can coexist with different late neutral fractions.}
    \label{fig:reionization_consistency}
\end{figure}

Figure~\ref{fig:reionization_consistency} asks how much of the IGM the photons escaping their hosts can keep ionized. All three reconstructions use the same dust-free stellar emissivity, including outer sources and the inherited $f_{\rm esc}^{\rm ISM}=0.18$. Escaped photons ionize new gas and replace ions lost to recombination. In the two clumping models, $\mathrm{d}Q_\HII/\mathrm{d}t=\dot n_{\rm esc}/\langle n_{\rm H}\rangle-Q_\HII/t_{\rm rec}$ \citep{Madau1999}, where $Q_\HII$ is the ionized volume filling factor and $\langle n_{\rm H}\rangle$ the comoving hydrogen number density.

The clumping factor $C_\HII$ accounts for the higher recombination rate in inhomogeneous gas \citep{Finlator2012} and enters the inverse recombination time as
\begin{equation}
 t_{\rm rec}^{-1}=C_\HII\alpha_{\rm B}\left(1+\frac{Y}{4X}\right)\langle n_{\rm H}\rangle(1+z)^3,
 \label{eq:recombination_time}
\end{equation}
with hydrogen and helium mass fractions $X=0.76$ and $Y=0.24$, and case-B $\alpha_{\rm B}=2.59\times10^{-13}\,\mathrm{cm^3\,s^{-1}}$ at $10^4\,$K. We use $C_\HII(z)=2.9[(1+z)/6]^{-1.1}$ \citep{Shull2012} and $C_\HII=3$ as redshift-dependent and constant benchmarks, extrapolating the former outside $5\leq z\leq9$ without a unity floor. For these benchmarks we start from $Q_\HII=0$ at $z=20$, interpolate $\log\dot n_{\rm esc}$ between snapshots, and extrapolate its high-redshift slope above $z=15.02$. Suppressing only that extrapolated supply changes optical depth by less than $0.1\%$ and the midpoint by less than $0.001$ in redshift. Imposing $C_\HII\geq1$ changes the optical depth still less.

The two clumping models reach half-ionization at $z\simeq6.8$--$7.1$, bracketing the RHD midpoint of $6.87$, but reach $Q_\HII=0.999$ by $z\simeq5.8$--$6.0$, while RHD retains $2.3\%$ neutral volume at $z=5.50$. Its neutral fraction near $z=5.9$ also lies slightly above the dark-pixel upper limit \citep{McGreer2015}.

At the simulated ionized fraction, each clumping model requires $\Gamma_{\rm rec}=\langle n_{\rm H}\rangle(1+z)^3 Q_\HII^{\rm RHD}/t_{\rm rec}$ photons per proper volume per unit time to replace recombinations (middle panel). At $z\simeq8$, the Shull fit and $C_\HII=3$ give $51\%$ and $83\%$ of the rate \citet{Sadain2026} measure from local temperatures and ion densities. By $z=5.50$, the Shull rate is within $1\%$ of the measurement and the constant-clumping rate is $12\%$ higher.

For the direct photon count, we subtract the recombination rate measured along the RHD history from the escaped emissivity in Equation~(\ref{eq:emissivity}), both per comoving volume. Starting from the \lumina ionized fraction at $z=15.02$, we accumulate the net photons per hydrogen nucleus. At the cosmic mean density, this count would imply that $90\%$ of the volume is ionized at $z=5.89$, close to the RHD value of $z=5.83$. By $z=5.77$ it would imply $99.9\%$ ionization, while $8.2\%$ of the simulated volume is still neutral. The volume these photons can ionize depends on where they are absorbed \citep{MiraldaEscude2000, Georgiev2025EndEoR}. We count photons at $R_{200}$ and include outer sources, whereas the measured recombination rate selects gas with $\rho_{\rm gas}/\bar\rho_{\rm gas}<100$. The density cut can include gas inside $R_{200}$ and exclude gas outside it, so this is not a closed photon budget for the IGM. The simulation also follows non-stellar sources, helium absorption, and photon transport through evolving gas at the reduced light speed $\tilde c=0.2c$ \citep{Oliver2026}.

The Thomson optical depth depends on the integrated free-electron column, so histories that differ late in reionization can give similar $\tau_{\rm CMB}$. The redshift-dependent and constant-clumping models give $0.0533$ and $0.0511$, respectively, bracketing the volume-weighted \lumina estimate of $0.0515$. The corresponding mass-weighted estimate is $0.0540$ \citep{Smith2026Tau}. Ionizing the same volume at higher density supplies more electrons. The homogeneous models assume mean-density gas, singly ionized helium following $Q_\HII$ above $z=3$, and fully ionized hydrogen and helium below $z=3$. The \lumina curve retains the simulated helium history. All of these optical depths lie within the Planck interval, although combining the optical depth with an independent endpoint still constrains the duration of reionization \citep{Cain2025}.

In the two clumping models, $1-Q_\HII$ describes the remaining neutral volume, excluding residual neutral gas within ionized regions. At fixed recombination prescription, different combinations of production and escape that give the same emissivity history produce the same homogeneous reconstruction. Agreement in that history therefore does not identify its contributors, while the spatial distribution of sources and absorbers affects the survival of the last neutral regions.

\section{Discussion}
\label{sec:discussion}

\subsection{Comparison with previous simulations}
\label{sec:comparison_thesan}

As reionization proceeds, massive halos supply a growing share of the escaping LyC photons in \lumina, \thesanone, and CoDa II. In CoDa II, the escape fraction declines with halo mass, but the growing photon production of massive halos more than compensates for their lower transmission \citep{Lewis2020CoDaBudget}. In \thesanone, the escape fraction also declines with halo mass up to $\sim10^{11}\,\Msun$, but rises again above this mass at late times \citep{Yeh2023}. We find a similar upturn in \lumina. At $z=4.75$, halos above $10^{11}\,\Msun$ produce $66\%$ of the stellar ionizing photons and supply $74\%$ of those that escape in our dust-free calculation. Our larger volume allows us to measure how much the escape fraction varies among these rare hosts.

\begin{figure}
    \centering
    \includegraphics[width=\columnwidth]{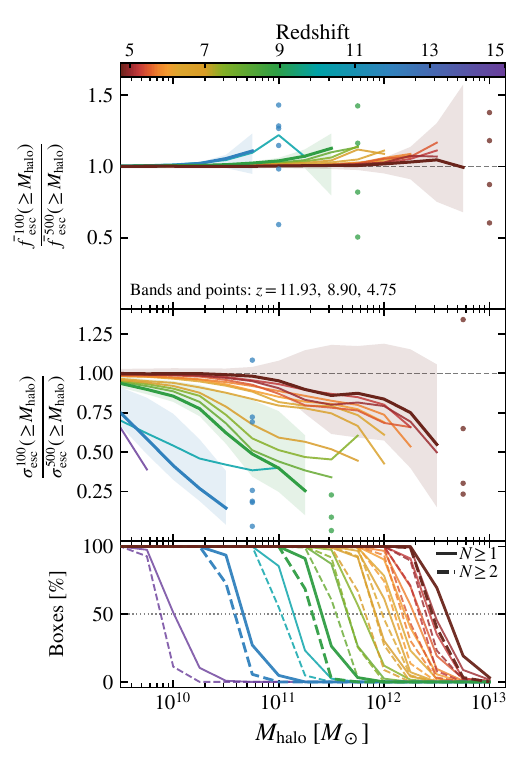}
    \caption{Sampling of massive LyC sources in $100\,$cMpc subvolumes. Colors denote redshift. Above each halo-mass threshold, the top and middle panels show the mean escape fraction $\bar f_{\rm esc}$ and halo-to-halo dispersion $\sigma_{\rm esc}$, each weighted by intrinsic photon rate and divided by its full-box value. Curves trace the median wherever at least 20 subvolumes qualify. At $z=11.93$, $8.90$, and $4.75$, shading spans the $16^\text{th}$--$84^\text{th}$ percentiles; where fewer than 20 qualify, points show individual subvolumes instead. Bottom: percentage of all 125 subvolumes with at least one host (solid; needed for the mean) or at least two (dashed; needed for the dispersion). The dotted line marks $50\%$ coverage. Subvolumes with few massive halos can recover the full-box mean escape fraction while underestimating the scatter from halo to halo.}
    \label{fig:subvolume_escape}
\end{figure}

We divide the $500\,$cMpc \lumina box into 125 cubes of side $100\,$cMpc to test how well a smaller volume samples escape from massive hosts (Figure~\ref{fig:subvolume_escape}). We assign each halo to the cube containing its FoF center, retaining its simulated environment, dust-free rates, and outer-source correction. Above $10^{11}\,\Msun$, the median of the photon-weighted means in occupied cubes stays within $4\%$ of the full-box mean from $z=8.90$ to $4.75$. At $z=8.90$, all 125 cubes already contain at least two such hosts, yet the median within-cube dispersion is only $40\%$ of the full-box value.

By $z=4.75$, the median dispersion above the same mass threshold reaches $95\%$ of the full-box value. Raising the threshold to $10^{12.5}\,\Msun$ at the same epoch leaves only 50 cubes with at least two hosts; their median dispersion is $55\%$ of the full-box value for that mass cut. Halos so rare that most cubes are empty contribute less than $1\%$ of the escaped budget at every output. Even cubes that recover the mean can miss much of the range in escape fraction among rare hosts. All 125 cubes come from one realization, so measuring the variance between independent simulations would require additional volumes.

Even similar population-averaged escape fractions can conceal different contributors. In SPICE, the smooth-SN and hyper-SN models give approximately $1.8\%$ and $1.5\%$ when the source populations are pooled across the simulated redshifts \citep{bhagwat2024spice}. Their intrinsic production is concentrated in massive galaxies, but the escaped budget remains more weighted toward those galaxies in smooth-SN and is spread more evenly across stellar mass in hyper-SN. The similar means thus summarize different relations between production and transmission. Identifying the contributors requires their joint distribution, which is lost when every source is assigned the same mean escape fraction.

In the overdense proto-Milky-Way region modeled by MEGATRON, the efficient-star-formation model produces more ionizing photons but reionizes less gas, as more of the supply is absorbed by its denser ISM \citep{Rey2026Megatron}. The SPHINX feedback comparison instead produces similar intrinsic supplies, yet replacing part of the enhanced supernova feedback with cosmic rays fills low-density paths and suppresses escape \citep{Farcy2025CR}. Both supernova strength and cosmic-ray treatment change in that comparison. The treatment of gas near young stars also differs between \lumina and \thesanone. In \lumina, gas above the star formation density threshold is transparent to H/He photoabsorption, whereas in \thesanone gas on the effective EoS can cool, recombine, and absorb photons during the radiation step \citep{Oliver2026}. The two simulations also adopt different ISM escape fractions, $0.18$ and $0.37$, respectively. Tests in \thesanone show that the global escape fraction is sensitive to the opacity of star-forming gas \citep[appendix~B]{Yeh2023}. Quantifying how much of the difference between the simulations arises from this treatment would require a matched opacity test.

FIRE-2 connects the supply of escaping photons to the overlap between luminous young stars and paths cleared by feedback: earlier feedback lowers the columns, and young stars photoionize the remaining gas while their ionizing output is still high \citep{Ma2020}. SPHINX contains both actively bursting and fading high-escape systems, but fading systems produce fewer photons and contribute less despite their efficient transmission \citep{Katz2023TwoModes}. Time-resolved \thesanzoom calculations likewise find that high escape during a fading burst can coincide with little escaping radiation \citep{Mehrotra2026Delay}. Our snapshots measure concurrent production and transmission across the catalog, rather than the delays between star formation and escape in individual galaxies.

Stellar mass records past star formation, ionizing output traces young stars, and attenuation shapes the observed UV light. Our attenuation prescription explains much of the modest UV brightening as the contributing population shifts to higher masses. Faint galaxies supply a large share of the photons accumulated over reionization in SPHINX \citep{sphinx2022}, while estimates that combine \thesanzoom with observed luminosity functions favor brighter sources late in reionization \citep{Summerfield2026}. Our FoF magnitudes also combine the light of central and satellite galaxies. A group can pass a UV brightness cut even if its members would all fall below the cut when observed separately.

AGN can contribute ionizing photons directly and can also affect how readily stellar photons escape. In the OBELISK protocluster, AGN photons escape more readily than stellar photons, but stars produce enough photons to dominate hydrogen reionization \citep{Trebitsch2021Obelisk}. Extrapolating the observed quasar luminosity function gives a small ionizing contribution at $z\simeq6$ \citep{Matsuoka2018SHELLQs}, while models with abundant faint AGNs and high LyC escape from their hosts allow a much larger contribution \citep{Madau2024AGN}. In \lumina we count only stellar photons and ask whether they escape more readily around active black holes. At $z=4.75$, a smaller fraction of the non-EoS hydrogen along stellar sightlines is neutral in faster accretors. This is consistent with photoionization, although we cannot distinguish the contributions of the AGN and nearby stars. In simulations of dwarf galaxies, supernova feedback limits black-hole growth and AGN activity has little effect on stellar escape \citep{Trebitsch2018AGN}.

\subsection{Comparison with observational constraints}
\label{sec:comparison_obs}

A galaxy can appear bright in LyC because it produces many ionizing photons, because we see it from a favorable direction, or both. In Figure~\ref{fig:sightline_bias}, a correction for viewing angle would recover the sky means of the hosts that passed the luminosity cut. Extrapolating to the full mapped population also requires knowing which hosts the cut missed. Local LyC surveys \citep{Flury2022}, Lyman-break galaxy stacks \citep{Steidel2018, Pahl2021}, and VANDELS population estimates \citep{Begley2022} each sample a different range of galaxy properties. UV absorption lines can constrain how much of the stellar continuum source is covered by neutral hydrogen along the observed sightline \citep{Gazagnes2018Covering}. How well observational diagnostics predict escape depends on the sample and the observables available \citep{Jaskot2024Predictors}. To infer the contribution to reionization, we also need the ionizing output of the galaxies each survey selects.

Ly$\alpha$-forest estimates constrain the combined escaped output through assumptions about the ionizing spectrum and IGM absorption \citep{BoltonHaehnelt2007, BeckerBolton2013}. With UV luminosity functions, they constrain $\langle f_{\rm esc}\xi_{\rm ion}\rangle_{L_{\rm UV}}$ \citep{Cain2025Emissivity}; separating escape from production requires additional information about efficiencies and faint sources. Our reionization reconstruction tests the consistency of an already calibrated stellar supply with an assumed recombination history, rather than independently determining its normalization.

Fits to the stellar continuum and nebular lines of JWST galaxies can imply a high ionizing photon production rate per unit UV luminosity even when the inferred escape fraction is low \citep{Papovich2026}. Our budget combines intrinsic production with computed internal-source escape and a prescribed outer-source contribution, both retaining the ISM factor. Assigning the same mean escape fraction to every galaxy would erase any correlation between ionizing output and escape and could change the inferred contribution of the most efficient producers.

Dust dims the UV light used for selection. LyC photons absorbed by dust neither escape nor power hydrogen recombination lines \citep{Inoue2001Dust, Tacchella2022Halpha}. Omitting diffuse dust in the models of \citet{Stoffers2026} raises the inferred escape fractions of local LyC emitters. Our UV attenuation comparison isolates the first effect by changing luminosity labels at fixed escaped rates, while nebular modeling can change the assigned escape itself. Applying our UV cuts to a survey additionally requires assigning FoF-group light to observationally identifiable galaxies and matching the photometric apertures and selection. These choices enter assessments of a photon-budget excess \citep{Munoz2024} through the galaxies selected and the production and escape efficiencies attributed to them.

\subsection{Caveats and future work}
\label{sec:caveats}

The inherited constant $f_{\rm esc}^{\rm ISM}=0.18$ fixes the absolute escape normalization, while rescaling it at fixed sources and gas state preserves relative budget shares. Host or age dependence could reorder contributors, and energy or direction dependence could change spectral or angular structure. The higher transmission we find in massive halos may depend in part on treating dense gas as transparent to H/He photoabsorption. Cloud-scale simulations link escape to the neutral gas covering young stars \citep{Kim2019CloudEscape, Kimm2019Clouds}. Resolving that structure in massive hosts could change their escape fractions and budget shares because the total gas column alone does not determine the neutral opacity. For outer sources, changing resolved transmission from unity to zero lowers global escape by $1.6$--$2.7$ percentage points at fixed intrinsic rates and ISM factor, but preserves the decline toward lower redshift.

We retain sources below the $10^9\,\Msun$ halo-mass interpretation limit in the budget, although their stellar sampling affects the inferred contributors. Stricter stellar and gas particle-count cuts preserve the shift toward massive hosts while changing its amplitude and the early UV distribution. These tests probe population sensitivity at one resolution rather than convergence of halo properties or escape paths, with cold clouds and birth-cloud columns still unresolved \citep{Gnedin2022}.

Even in resolved gas, passive \colt measures transmission through the fixed state produced by \lumina's stellar and non-stellar radiation and feedback \citep{Oliver2026}, including the effects of M1 closure \citep{Rosdahl2013} and the reduced light speed, which can slow ionization fronts in underdense regions late in reionization \citep{Deparis2019}. The accretion trends do not identify which sources ionized the gas, and present temperatures along stellar sightlines do not reconstruct its heating history.

The matched calculation with dust adds opacity according to gas metals and a temperature cutoff in the same fixed gas state, without independently evolving dust processing around young stars \citep{Garaldi2026Dust}. For the UV comparison we attenuate the light from each stellar population while keeping its fiducial LyC rate fixed. This accounts for much of the smaller brightening we see in the UV. Predicting the UV and LyC attenuation from the same dust distribution would require a consistent treatment of continuum transfer. These UV magnitudes also combine FoF-group light, so magnitude-cut shares cannot directly represent galaxy detection fractions. Likewise, angular-selection results concern only internal emission in the massive mapped subsample.

\section{Conclusions}
\label{sec:conclusions}

Over the course of reionization in \lumina, the bulk of the escaping stellar LyC radiation comes from progressively more massive halos. We follow this transition by tracing stellar photons to $R_{200}$ with \colt in the $500\,$cMpc volume. The absolute escape fractions inherit the simulation's ISM calibration, $f_{\rm esc}^{\rm ISM}=0.18$, and \lumina treats gas above the star formation density threshold as transparent to H/He photoabsorption.

\begin{enumerate}[leftmargin=*, itemsep=2pt]
\item At $z=11.93$, halos of $10^9$--$10^{10}\,\Msun$ supply $65\%$ of the escaping photons in the dust-free calculation. By $z=6.29$, the escaped emissivity per decade in halo mass peaks at high mass, while the intrinsic emissivity still peaks at low mass. At $z=4.75$, halos above $10^{11}\,\Msun$ produce $66\%$ of the stellar ionizing photons and supply $74\%$ of those that escape. From $z=11.93$ to $4.75$, the escaped emissivity rises by a factor of $23$ even as the photon-weighted mean escape fraction declines. Keeping the total production and each mass bin's escape fraction fixed at $z=4.75$, we find that $31\%$ fewer photons would escape if the production shares were those at $z=11.93$. Subvolumes of $100\,$cMpc on a side can recover the mean escape fraction of massive hosts while sampling too few rare halos to capture the spread among them.

\item The change in the dominant sources is much less apparent in UV light. From $z=11.93$ to $4.75$, the escaped-photon-weighted median halo mass rises by $2.31$\,dex. The corresponding median FoF-group UV luminosity rises by $1.70$\,dex intrinsically but only $0.59$\,dex after attenuation. Requiring at least ten stellar particles per group reduces the shifts in both halo mass and attenuated UV luminosity. Groups meeting this cut supply only $2.9\%$ of escaping photons at $z=11.93$, compared with $91\%$ at $z=4.75$. In the separate LyC calculation, adding dust to the same stars and gas preferentially suppresses escape from massive halos. At $z=4.75$, the escaped emissivity falls by $17.2\%$ overall and by $40.8\%$ for halos above $10^{12}\,\Msun$.

\item Among intermediate-mass halos with active black holes, stronger instantaneous AGN emission is associated with higher stellar escape at late times, even after accounting for host and black-hole mass, stellar activity, and environment. In $10^{10.9}$--$10^{11.2}\,\Msun$ halos at $z=4.75$, the median neutral hydrogen column along stellar sightlines falls by $1.81$\,dex between the lowest and highest accretion bins, while the total non-EoS hydrogen column rises by only $0.10$\,dex. Matching hosts in mass and SFR at $z=5.00$ leaves rapid accretors with a lower central neutral fraction in non-EoS gas. In halos tracked to $z=4.75$, increases in accretion accompany declines in neutral column. How much of the ionization comes from the AGN itself remains uncertain.

\item Dense regions contribute a growing share of escaping photons even as their low-mass halos lose their escape advantage. At $z=6.29$, halos of $10^{9.5}$--$10^{9.75}\,\Msun$ in the densest quartile have a $42\%$ higher median escape fraction than those in the least dense quartile. By $z=4.75$, the densest quartile supplies $62.5\%$ of all photons escaping from internal stars, largely because it now produces most of the ionizing photons.

\item A LyC luminosity cut selects both galaxies and viewing directions. In the massive mapped sample with dust, the brightest $13.4\%$ of host--sightline pairs have a mean escape fraction $4.3\%$ above the sky average of the same hosts, yet $9.0\%$ below the full-sample mean. A galaxy that produces many photons can pass the cut along a favorable direction even if its sky-averaged escape fraction is modest. Replacing each sightline by its host's sky mean still counts that host once for every direction in which it passes the cut.
\end{enumerate}

With the inherited stellar escape calibration, the two homogeneous models bracket both the reionization midpoint and the volume-weighted optical-depth estimate in \lumina, although they reach $99.9\%$ ionization earlier. For a given recombination prescription, the global ionization history constrains the total supply of escaping photons. To infer which galaxies supplied those photons, we also need to know how ionizing production and escape vary together, both for the sources that UV and LyC surveys detect and for those they miss.

\section*{Data Availability}
The catalogs underlying this analysis include the fiducial dust-free calculation and the matched calculation with dust, scalar halo quantities, and spectral and angular products for the massive subsample. A public release through the \lumina project website is planned; pre-release access is available from the corresponding author.

\section*{Acknowledgments}
An award of computer time was provided by the INCITE program. This research used resources of the Oak Ridge Leadership Computing Facility at the Oak Ridge National Laboratory, which is supported by the Advanced Scientific Computing Research programs in the Office of Science of the U.S. Department of Energy under Contract No.\ DE-AC05-00OR22725.
The authors acknowledge the MIT Office of Research Computing and Data and High Performance Computing at The University of Texas at Dallas (HPC@UTD) for providing resources that have contributed to the research results reported within this paper.
Support for programs JWST-AR-08709 (AS) and JWST-AR-04814 (XS, MV) was provided by NASA through a grant from the Space Telescope Science Institute, which is operated by the Association of Universities for Research in Astronomy, Inc., under NASA contract NAS 5-03127.
Support for OZ was provided by Harvard University through the Institute for Theory and Computation Fellowship.
RK acknowledges support of the Natural Sciences and Engineering Research Council of Canada (NSERC) through a Discovery Grant and a Discovery Launch Supplement (funding reference numbers RGPIN-2024-06222 and DGECR-2024-00144) and York University's Global Research Excellence Initiative.
MV acknowledges support through NASA ATP Grant 23-ATP23-149 and NSF AAG Grant AST-2307699.
LH acknowledges support from the Simons Foundation through the ``Learning the Universe'' initiative.
This work was supported in part by a grant of access to OpenAI models through the ChatGPT for Academic Researchers program. Generative AI tools assisted with data analysis, figure preparation, and manuscript editing.

\bibliographystyle{mnras}
\bibliography{main}

\begin{thebibliography}{}
\makeatletter
\relax
\def\mn@urlcharsother{\let\do\@makeother \do\$\do\&\do\#\do\^\do\_\do\%\do\~}
\def\mn@doi{\begingroup\mn@urlcharsother \@ifnextchar [ {\mn@doi@}
  {\mn@doi@[]}}
\def\mn@doi@[#1]#2{\def\@tempa{#1}\ifx\@tempa\@empty \href
  {http://dx.doi.org/#2} {doi:#2}\else \href {http://dx.doi.org/#2} {#1}\fi
  \endgroup}
\def\mn@eprint#1#2{\mn@eprint@#1:#2::\@nil}
\def\mn@eprint@arXiv#1{\href {http://arxiv.org/abs/#1} {{\tt arXiv:#1}}}
\def\mn@eprint@dblp#1{\href {http://dblp.uni-trier.de/rec/bibtex/#1.xml}
  {dblp:#1}}
\def\mn@eprint@#1:#2:#3:#4\@nil{\def\@tempa {#1}\def\@tempb {#2}\def\@tempc
  {#3}\ifx \@tempc \@empty \let \@tempc \@tempb \let \@tempb \@tempa \fi \ifx
  \@tempb \@empty \def\@tempb {arXiv}\fi \@ifundefined
  {mn@eprint@\@tempb}{\@tempb:\@tempc}{\expandafter \expandafter \csname
  mn@eprint@\@tempb\endcsname \expandafter{\@tempc}}}

\bibitem[\protect\citeauthoryear{{Atek} et~al.,}{{Atek}
  et~al.}{2024}]{Atek2024}
{Atek} H.,  et~al., 2024, \mn@doi [\nat] {10.1038/s41586-024-07043-6}, \href
  {https://scixplorer.org/abs/2024Natur.626..975A} {626, 975}

\bibitem[\protect\citeauthoryear{{Barkana} \& {Loeb}}{{Barkana} \&
  {Loeb}}{2001}]{BarkanaLoeb2001}
{Barkana} R.,  {Loeb} A.,  2001, \mn@doi [\physrep]
  {10.1016/S0370-1573(01)00019-9}, \href
  {https://scixplorer.org/abs/2001PhR...349..125B} {349, 125}

\bibitem[\protect\citeauthoryear{{Bassett}, {Ryan-Weber}, {Cooke},
  {Me{\v{s}}tri{\'c}}, {Kakiichi}, {Prichard}  \& {Rafelski}}{{Bassett}
  et~al.}{2021}]{Bassett2021IGM}
{Bassett} R.,  {Ryan-Weber} E.~V.,  {Cooke} J.,  {Me{\v{s}}tri{\'c}} U.,
  {Kakiichi} K.,  {Prichard} L.,   {Rafelski} M.,  2021, \mn@doi [\mnras]
  {10.1093/mnras/stab070}, \href
  {https://scixplorer.org/abs/2021MNRAS.502..108B} {502, 108}

\bibitem[\protect\citeauthoryear{{Becker} \& {Bolton}}{{Becker} \&
  {Bolton}}{2013}]{BeckerBolton2013}
{Becker} G.~D.,  {Bolton} J.~S.,  2013, \mn@doi [\mnras]
  {10.1093/mnras/stt1610}, \href
  {https://scixplorer.org/abs/2013MNRAS.436.1023B} {436, 1023}

\bibitem[\protect\citeauthoryear{{Beckett} et~al.,}{{Beckett}
  et~al.}{2025}]{Beckett2025PIE}
{Beckett} A.,  et~al., 2025, \mn@doi [\apj] {10.3847/1538-4357/ae0291}, \href
  {https://scixplorer.org/abs/2025ApJ...992..155B} {992, 155}

\bibitem[\protect\citeauthoryear{{Begley} et~al.,}{{Begley}
  et~al.}{2022}]{Begley2022}
{Begley} R.,  et~al., 2022, \mn@doi [\mnras] {10.1093/mnras/stac1067}, \href
  {https://scixplorer.org/abs/2022MNRAS.513.3510B} {513, 3510}

\bibitem[\protect\citeauthoryear{{Bhagwat}, {Costa}, {Ciardi}, {Pakmor}  \&
  {Garaldi}}{{Bhagwat} et~al.}{2024}]{bhagwat2024spice}
{Bhagwat} A.,  {Costa} T.,  {Ciardi} B.,  {Pakmor} R.,   {Garaldi} E.,  2024,
  \mn@doi [\mnras] {10.1093/mnras/stae1125}, \href
  {https://scixplorer.org/abs/2024MNRAS.531.3406B} {531, 3406}

\bibitem[\protect\citeauthoryear{{Bolton} \& {Haehnelt}}{{Bolton} \&
  {Haehnelt}}{2007}]{BoltonHaehnelt2007}
{Bolton} J.~S.,  {Haehnelt} M.~G.,  2007, \mn@doi [\mnras]
  {10.1111/j.1365-2966.2007.12372.x}, \href
  {https://scixplorer.org/abs/2007MNRAS.382..325B} {382, 325}

\bibitem[\protect\citeauthoryear{{Bosman} et~al.,}{{Bosman}
  et~al.}{2022}]{Bosman2022}
{Bosman} S. E.~I.,  et~al., 2022, \mn@doi [\mnras] {10.1093/mnras/stac1046},
  \href {https://scixplorer.org/abs/2022MNRAS.514...55B} {514, 55}

\bibitem[\protect\citeauthoryear{{Bouwens}, {Smit}, {Labb{\'e}}, {Franx},
  {Caruana}, {Oesch}, {Stefanon}  \& {Rasappu}}{{Bouwens}
  et~al.}{2016}]{Bouwens2016Xiion}
{Bouwens} R.~J.,  {Smit} R.,  {Labb{\'e}} I.,  {Franx} M.,  {Caruana} J.,
  {Oesch} P.,  {Stefanon} M.,   {Rasappu} N.,  2016, \mn@doi [\apj]
  {10.3847/0004-637X/831/2/176}, \href
  {https://scixplorer.org/abs/2016ApJ...831..176B} {831, 176}

\bibitem[\protect\citeauthoryear{{Bulichi} et~al.,}{{Bulichi}
  et~al.}{2025}]{Bulichi2025}
{Bulichi} T.-E.,  et~al., 2025, \mn@doi [\mnras] {10.1093/mnras/staf1769},
  \href {https://scixplorer.org/abs/2025MNRAS.544..355B} {544, 355}

\bibitem[\protect\citeauthoryear{{Cain}, {D'Aloisio}  \& {Mu{\~n}oz}}{{Cain}
  et~al.}{2025a}]{Cain2025Emissivity}
{Cain} C.,  {D'Aloisio} A.,   {Mu{\~n}oz} J.,  2025a, \mn@doi [\pasa]
  {10.1017/pasa.2025.10071}, \href
  {https://scixplorer.org/abs/2025PASA...42..107C} {42, e107}

\bibitem[\protect\citeauthoryear{{Cain}, {Van Engelen}, {Croker}, {Kramer},
  {D'Aloisio}  \& {Lopez}}{{Cain} et~al.}{2025b}]{Cain2025}
{Cain} C.,  {Van Engelen} A.,  {Croker} K.~S.,  {Kramer} D.,  {D'Aloisio} A.,
  {Lopez} G.,  2025b, \mn@doi [\apjl] {10.3847/2041-8213/ade141}, \href
  {https://scixplorer.org/abs/2025ApJ...987L..29C} {987, L29}

\bibitem[\protect\citeauthoryear{{Carr} et~al.,}{{Carr}
  et~al.}{2026}]{Carr2026Winds}
{Carr} C.,  et~al., 2026, \mn@doi [Nature Astronomy]
  {10.1038/s41550-026-02999-z}, \href
  {https://scixplorer.org/abs/2026NatAs.tmp..235C} {}

\bibitem[\protect\citeauthoryear{{Cen} \& {Kimm}}{{Cen} \&
  {Kimm}}{2015}]{CenKimm2015}
{Cen} R.,  {Kimm} T.,  2015, \mn@doi [\apjl] {10.1088/2041-8205/801/2/L25},
  \href {https://scixplorer.org/abs/2015ApJ...801L..25C} {801, L25}

\bibitem[\protect\citeauthoryear{{Chabrier}}{{Chabrier}}{2003}]{Chabrier2003}
{Chabrier} G.,  2003, \mn@doi [\pasp] {10.1086/376392}, \href
  {https://scixplorer.org/abs/2003PASP..115..763C} {115, 763}

\bibitem[\protect\citeauthoryear{{Chisholm} et~al.,}{{Chisholm}
  et~al.}{2022}]{Chisholm2022}
{Chisholm} J.,  et~al., 2022, \mn@doi [\mnras] {10.1093/mnras/stac2874}, \href
  {https://scixplorer.org/abs/2022MNRAS.517.5104C} {517, 5104}

\bibitem[\protect\citeauthoryear{{Choustikov} et~al.,}{{Choustikov}
  et~al.}{2024}]{Choustikov2024Diagnostics}
{Choustikov} N.,  et~al., 2024, \mn@doi [\mnras] {10.1093/mnras/stae776}, \href
  {https://scixplorer.org/abs/2024MNRAS.529.3751C} {529, 3751}

\bibitem[\protect\citeauthoryear{{Davies} et~al.,}{{Davies}
  et~al.}{2018}]{Davies2018}
{Davies} F.~B.,  et~al., 2018, \mn@doi [\apj] {10.3847/1538-4357/aad6dc}, \href
  {https://scixplorer.org/abs/2018ApJ...864..142D} {864, 142}

\bibitem[\protect\citeauthoryear{{Davis}, {Efstathiou}, {Frenk}  \&
  {White}}{{Davis} et~al.}{1985}]{Davis1985}
{Davis} M.,  {Efstathiou} G.,  {Frenk} C.~S.,   {White} S.~D.~M.,  1985,
  \mn@doi [\apj] {10.1086/163168}, \href
  {https://scixplorer.org/abs/1985ApJ...292..371D} {292, 371}

\bibitem[\protect\citeauthoryear{{Deparis}, {Aubert}, {Ocvirk}, {Chardin}  \&
  {Lewis}}{{Deparis} et~al.}{2019}]{Deparis2019}
{Deparis} N.,  {Aubert} D.,  {Ocvirk} P.,  {Chardin} J.,   {Lewis} J.,  2019,
  \mn@doi [\aap] {10.1051/0004-6361/201832889}, \href
  {https://scixplorer.org/abs/2019A&A...622A.142D} {622, A142}

\bibitem[\protect\citeauthoryear{{Draine} \& {Li}}{{Draine} \&
  {Li}}{2007}]{DraineLi2007}
{Draine} B.~T.,  {Li} A.,  2007, \mn@doi [\apj] {10.1086/511055}, \href
  {https://scixplorer.org/abs/2007ApJ...657..810D} {657, 810}

\bibitem[\protect\citeauthoryear{{Dubroca} \& {Feugeas}}{{Dubroca} \&
  {Feugeas}}{1999}]{Dubroca1999}
{Dubroca} B.,  {Feugeas} J.,  1999, \mn@doi [Academie des Sciences Paris
  Comptes Rendus Serie Sciences Mathematiques] {10.1016/S0764-4442(00)87499-6},
  \href {https://scixplorer.org/abs/1999CRASM.329..915D} {329, 915}

\bibitem[\protect\citeauthoryear{{Eide}, {Graziani}, {Ciardi}, {Feng},
  {Kakiichi}  \& {Di Matteo}}{{Eide} et~al.}{2018}]{2018Eide}
{Eide} M.~B.,  {Graziani} L.,  {Ciardi} B.,  {Feng} Y.,  {Kakiichi} K.,   {Di
  Matteo} T.,  2018, \mn@doi [\mnras] {10.1093/mnras/sty272}, \href
  {https://scixplorer.org/abs/2018MNRAS.476.1174E} {476, 1174}

\bibitem[\protect\citeauthoryear{{Eide}, {Ciardi}, {Graziani}, {Busch}, {Feng}
  \& {Di Matteo}}{{Eide} et~al.}{2020}]{2020Eide}
{Eide} M.~B.,  {Ciardi} B.,  {Graziani} L.,  {Busch} P.,  {Feng} Y.,   {Di
  Matteo} T.,  2020, \mn@doi [\mnras] {10.1093/mnras/staa2774}, \href
  {https://scixplorer.org/abs/2020MNRAS.498.6083E} {498, 6083}

\bibitem[\protect\citeauthoryear{{Eldridge}, {Stanway}, {Xiao}, {McClelland},
  {Taylor}, {Ng}, {Greis}  \& {Bray}}{{Eldridge} et~al.}{2017}]{BPASS2017}
{Eldridge} J.~J.,  {Stanway} E.~R.,  {Xiao} L.,  {McClelland} L.~A.~S.,
  {Taylor} G.,  {Ng} M.,  {Greis} S.~M.~L.,   {Bray} J.~C.,  2017, \mn@doi
  [\pasa] {10.1017/pasa.2017.51}, \href
  {https://scixplorer.org/abs/2017PASA...34...58E} {34, e058}

\bibitem[\protect\citeauthoryear{{Farcy}, {Rosdahl}, {Dubois}, {Blaizot},
  {Martin-Alvarez}, {Haehnelt}, {Kimm}  \& {Teyssier}}{{Farcy}
  et~al.}{2025}]{Farcy2025CR}
{Farcy} M.,  {Rosdahl} J.,  {Dubois} Y.,  {Blaizot} J.,  {Martin-Alvarez} S.,
  {Haehnelt} M.,  {Kimm} T.,   {Teyssier} R.,  2025, \mn@doi [\aap]
  {10.1051/0004-6361/202553924}, \href
  {https://scixplorer.org/abs/2025A&A...698A..89F} {698, A89}

\bibitem[\protect\citeauthoryear{{Faucher-Gigu{\`e}re}}{{Faucher-Gigu{\`e}re}}{2020}]{FaucherGiguere2020}
{Faucher-Gigu{\`e}re} C.-A.,  2020, \mn@doi [\mnras] {10.1093/mnras/staa302},
  \href {https://scixplorer.org/abs/2020MNRAS.493.1614F} {493, 1614}

\bibitem[\protect\citeauthoryear{{Finkelstein} et~al.,}{{Finkelstein}
  et~al.}{2019}]{Finkelstein2019}
{Finkelstein} S.~L.,  et~al., 2019, \mn@doi [\apj] {10.3847/1538-4357/ab1ea8},
  \href {https://scixplorer.org/abs/2019ApJ...879...36F} {879, 36}

\bibitem[\protect\citeauthoryear{{Finlator}, {Oh}, {{\"O}zel}  \&
  {Dav{\'e}}}{{Finlator} et~al.}{2012}]{Finlator2012}
{Finlator} K.,  {Oh} S.~P.,  {{\"O}zel} F.,   {Dav{\'e}} R.,  2012, \mn@doi
  [\mnras] {10.1111/j.1365-2966.2012.22114.x}, \href
  {https://scixplorer.org/abs/2012MNRAS.427.2464F} {427, 2464}

\bibitem[\protect\citeauthoryear{{Flury} et~al.,}{{Flury}
  et~al.}{2022a}]{Flury2022}
{Flury} S.~R.,  et~al., 2022a, \mn@doi [\apjs] {10.3847/1538-4365/ac5331},
  \href {https://scixplorer.org/abs/2022ApJS..260....1F} {260, 1}

\bibitem[\protect\citeauthoryear{{Flury} et~al.,}{{Flury}
  et~al.}{2022b}]{Flury2022Diagnostics}
{Flury} S.~R.,  et~al., 2022b, \mn@doi [\apj] {10.3847/1538-4357/ac61e4}, \href
  {https://scixplorer.org/abs/2022ApJ...930..126F} {930, 126}

\bibitem[\protect\citeauthoryear{{Flury} et~al.,}{{Flury}
  et~al.}{2025}]{Flury2025Geometry}
{Flury} S.~R.,  et~al., 2025, \mn@doi [\apj] {10.3847/1538-4357/adc305}, \href
  {https://scixplorer.org/abs/2025ApJ...985..128F} {985, 128}

\bibitem[\protect\citeauthoryear{{Furlanetto}, {Zaldarriaga}  \&
  {Hernquist}}{{Furlanetto} et~al.}{2004}]{Furlanetto2004Bubbles}
{Furlanetto} S.~R.,  {Zaldarriaga} M.,   {Hernquist} L.,  2004, \mn@doi [\apj]
  {10.1086/423025}, \href {https://scixplorer.org/abs/2004ApJ...613....1F}
  {613, 1}

\bibitem[\protect\citeauthoryear{{Garaldi}, {Kannan}, {Smith}, {Springel},
  {Pakmor}, {Vogelsberger}  \& {Hernquist}}{{Garaldi}
  et~al.}{2022}]{Garaldi2022}
{Garaldi} E.,  {Kannan} R.,  {Smith} A.,  {Springel} V.,  {Pakmor} R.,
  {Vogelsberger} M.,   {Hernquist} L.,  2022, \mn@doi [\mnras]
  {10.1093/mnras/stac257}, \href
  {https://scixplorer.org/abs/2022MNRAS.512.4909G} {512, 4909}

\bibitem[\protect\citeauthoryear{{Garaldi} et~al.,}{{Garaldi}
  et~al.}{2026}]{Garaldi2026Dust}
{Garaldi} E.,  et~al., 2026, \mn@doi [arXiv e-prints]
  {10.48550/arXiv.2607.08824}, \href
  {https://scixplorer.org/abs/2026arXiv260708824G} {p. arXiv:2607.08824}

\bibitem[\protect\citeauthoryear{{Gazagnes}, {Chisholm}, {Schaerer},
  {Verhamme}, {Rigby}  \& {Bayliss}}{{Gazagnes}
  et~al.}{2018}]{Gazagnes2018Covering}
{Gazagnes} S.,  {Chisholm} J.,  {Schaerer} D.,  {Verhamme} A.,  {Rigby} J.~R.,
   {Bayliss} M.,  2018, \mn@doi [\aap] {10.1051/0004-6361/201832759}, \href
  {https://scixplorer.org/abs/2018A&A...616A..29G} {616, A29}

\bibitem[\protect\citeauthoryear{{Georgiev}, {Mellema}  \& {Giri}}{{Georgiev}
  et~al.}{2025}]{Georgiev2025EndEoR}
{Georgiev} I.,  {Mellema} G.,   {Giri} S.~K.,  2025, \mn@doi [\mnras]
  {10.1093/mnras/stae2788}, \href
  {https://scixplorer.org/abs/2025MNRAS.536.3689G} {536, 3689}

\bibitem[\protect\citeauthoryear{{Gnedin}}{{Gnedin}}{2014}]{Gnedin2014design}
{Gnedin} N.~Y.,  2014, \mn@doi [\apj] {10.1088/0004-637X/793/1/29}, \href
  {https://scixplorer.org/abs/2014ApJ...793...29G} {793, 29}

\bibitem[\protect\citeauthoryear{{Gnedin} \& {Madau}}{{Gnedin} \&
  {Madau}}{2022}]{Gnedin2022}
{Gnedin} N.~Y.,  {Madau} P.,  2022, \mn@doi [Living Reviews in Computational
  Astrophysics] {10.1007/s41115-022-00015-5}, \href
  {https://scixplorer.org/abs/2022LRCA....8....3G} {8, 3}

\bibitem[\protect\citeauthoryear{{G{\'o}rski}, {Hivon}, {Banday}, {Wandelt},
  {Hansen}, {Reinecke}  \& {Bartelmann}}{{G{\'o}rski}
  et~al.}{2005}]{Gorski2005}
{G{\'o}rski} K.~M.,  {Hivon} E.,  {Banday} A.~J.,  {Wandelt} B.~D.,  {Hansen}
  F.~K.,  {Reinecke} M.,   {Bartelmann} M.,  2005, \mn@doi [\apj]
  {10.1086/427976}, \href {https://scixplorer.org/abs/2005ApJ...622..759G}
  {622, 759}

\bibitem[\protect\citeauthoryear{{G{\"o}tberg}, {de Mink}, {Groh}, {Leitherer}
  \& {Norman}}{{G{\"o}tberg} et~al.}{2019}]{Gotberg2019Spectra}
{G{\"o}tberg} Y.,  {de Mink} S.~E.,  {Groh} J.~H.,  {Leitherer} C.,   {Norman}
  C.,  2019, \mn@doi [\aap] {10.1051/0004-6361/201834525}, \href
  {https://scixplorer.org/abs/2019A&A...629A.134G} {629, A134}

\bibitem[\protect\citeauthoryear{{Haardt} \& {Madau}}{{Haardt} \&
  {Madau}}{2012}]{HaardtMadau2012}
{Haardt} F.,  {Madau} P.,  2012, \mn@doi [\apj] {10.1088/0004-637X/746/2/125},
  \href {https://scixplorer.org/abs/2012ApJ...746..125H} {746, 125}

\bibitem[\protect\citeauthoryear{{Harikane} et~al.,}{{Harikane}
  et~al.}{2023}]{Harikane2023}
{Harikane} Y.,  et~al., 2023, \mn@doi [\apjs] {10.3847/1538-4365/acaaa9}, \href
  {https://scixplorer.org/abs/2023ApJS..265....5H} {265, 5}

\bibitem[\protect\citeauthoryear{{Hopkins}, {Richards}  \&
  {Hernquist}}{{Hopkins} et~al.}{2007}]{Hopkins2007}
{Hopkins} P.~F.,  {Richards} G.~T.,   {Hernquist} L.,  2007, \mn@doi [\apj]
  {10.1086/509629}, \href {https://scixplorer.org/abs/2007ApJ...654..731H}
  {654, 731}

\bibitem[\protect\citeauthoryear{{Hui} \& {Gnedin}}{{Hui} \&
  {Gnedin}}{1997}]{HuiGnedin1997}
{Hui} L.,  {Gnedin} N.~Y.,  1997, \mn@doi [\mnras] {10.1093/mnras/292.1.27},
  \href {https://scixplorer.org/abs/1997MNRAS.292...27H} {292, 27}

\bibitem[\protect\citeauthoryear{{Iliev}, {Mellema}, {Pen}, {Merz}, {Shapiro}
  \& {Alvarez}}{{Iliev} et~al.}{2006}]{Iliev2006Geometry}
{Iliev} I.~T.,  {Mellema} G.,  {Pen} U.-L.,  {Merz} H.,  {Shapiro} P.~R.,
  {Alvarez} M.~A.,  2006, \mn@doi [\mnras] {10.1111/j.1365-2966.2006.10502.x},
  \href {https://scixplorer.org/abs/2006MNRAS.369.1625I} {369, 1625}

\bibitem[\protect\citeauthoryear{{Iliev}, {Mellema}, {Ahn}, {Shapiro}, {Mao}
  \& {Pen}}{{Iliev} et~al.}{2014}]{Iliev2014}
{Iliev} I.~T.,  {Mellema} G.,  {Ahn} K.,  {Shapiro} P.~R.,  {Mao} Y.,   {Pen}
  U.-L.,  2014, \mn@doi [\mnras] {10.1093/mnras/stt2497}, \href
  {https://scixplorer.org/abs/2014MNRAS.439..725I} {439, 725}

\bibitem[\protect\citeauthoryear{{Inoue}}{{Inoue}}{2001}]{Inoue2001Dust}
{Inoue} A.~K.,  2001, \mn@doi [\aj] {10.1086/323095}, \href
  {https://scixplorer.org/abs/2001AJ....122.1788I} {122, 1788}

\bibitem[\protect\citeauthoryear{{Inoue}, {Shimizu}, {Iwata}  \&
  {Tanaka}}{{Inoue} et~al.}{2014}]{Inoue2014IGM}
{Inoue} A.~K.,  {Shimizu} I.,  {Iwata} I.,   {Tanaka} M.,  2014, \mn@doi
  [\mnras] {10.1093/mnras/stu936}, \href
  {https://scixplorer.org/abs/2014MNRAS.442.1805I} {442, 1805}

\bibitem[\protect\citeauthoryear{{Izotov}, {Orlitov{\'a}}, {Schaerer}, {Thuan},
  {Verhamme}, {Guseva}  \& {Worseck}}{{Izotov} et~al.}{2016}]{Izotov2016}
{Izotov} Y.~I.,  {Orlitov{\'a}} I.,  {Schaerer} D.,  {Thuan} T.~X.,  {Verhamme}
  A.,  {Guseva} N.~G.,   {Worseck} G.,  2016, \mn@doi [\nat]
  {10.1038/nature16456}, \href {https://scixplorer.org/abs/2016Natur.529..178I}
  {529, 178}

\bibitem[\protect\citeauthoryear{{Jamieson} et~al.,}{{Jamieson}
  et~al.}{2025}]{Jamieson2025Bubbles}
{Jamieson} N.,  et~al., 2025, \mn@doi [\mnras] {10.1093/mnras/staf996}, \href
  {https://scixplorer.org/abs/2025MNRAS.541.1088J} {541, 1088}

\bibitem[\protect\citeauthoryear{{Jaskot} et~al.,}{{Jaskot}
  et~al.}{2024}]{Jaskot2024Predictors}
{Jaskot} A.~E.,  et~al., 2024, \mn@doi [\apj] {10.3847/1538-4357/ad5557}, \href
  {https://scixplorer.org/abs/2024ApJ...973..111J} {973, 111}

\bibitem[\protect\citeauthoryear{{Kageura} et~al.,}{{Kageura}
  et~al.}{2025}]{Kageura2025}
{Kageura} Y.,  et~al., 2025, \mn@doi [\apjs] {10.3847/1538-4365/adc690}, \href
  {https://scixplorer.org/abs/2025ApJS..278...33K} {278, 33}

\bibitem[\protect\citeauthoryear{{Kannan}, {Vogelsberger}, {Marinacci},
  {McKinnon}, {Pakmor}  \& {Springel}}{{Kannan} et~al.}{2019}]{Kannan2019}
{Kannan} R.,  {Vogelsberger} M.,  {Marinacci} F.,  {McKinnon} R.,  {Pakmor} R.,
    {Springel} V.,  2019, \mn@doi [\mnras] {10.1093/mnras/stz287}, \href
  {https://scixplorer.org/abs/2019MNRAS.485..117K} {485, 117}

\bibitem[\protect\citeauthoryear{{Kannan}, {Garaldi}, {Smith}, {Pakmor},
  {Springel}, {Vogelsberger}  \& {Hernquist}}{{Kannan}
  et~al.}{2022a}]{Kannan2022a}
{Kannan} R.,  {Garaldi} E.,  {Smith} A.,  {Pakmor} R.,  {Springel} V.,
  {Vogelsberger} M.,   {Hernquist} L.,  2022a, \mn@doi [\mnras]
  {10.1093/mnras/stab3710}, \href
  {https://scixplorer.org/abs/2022MNRAS.511.4005K} {511, 4005}

\bibitem[\protect\citeauthoryear{{Kannan}, {Smith}, {Garaldi}, {Shen},
  {Vogelsberger}, {Pakmor}, {Springel}  \& {Hernquist}}{{Kannan}
  et~al.}{2022b}]{Kannan2022b}
{Kannan} R.,  {Smith} A.,  {Garaldi} E.,  {Shen} X.,  {Vogelsberger} M.,
  {Pakmor} R.,  {Springel} V.,   {Hernquist} L.,  2022b, \mn@doi [\mnras]
  {10.1093/mnras/stac1557}, \href
  {https://scixplorer.org/abs/2022MNRAS.514.3857K} {514, 3857}

\bibitem[\protect\citeauthoryear{{Kannan} et~al.,}{{Kannan}
  et~al.}{2025}]{Kannan2025}
{Kannan} R.,  et~al., 2025, \mn@doi [The Open Journal of Astrophysics]
  {10.33232/001c.145804}, \href
  {https://scixplorer.org/abs/2025OJAp....8E.153K} {8, 153}

\bibitem[\protect\citeauthoryear{{Kashino}, {Lilly}, {Matthee}, {Eilers},
  {Mackenzie}, {Bordoloi}  \& {Simcoe}}{{Kashino}
  et~al.}{2023}]{Kashino2023EIGER}
{Kashino} D.,  {Lilly} S.~J.,  {Matthee} J.,  {Eilers} A.-C.,  {Mackenzie} R.,
  {Bordoloi} R.,   {Simcoe} R.~A.,  2023, \mn@doi [\apj]
  {10.3847/1538-4357/acc588}, \href
  {https://scixplorer.org/abs/2023ApJ...950...66K} {950, 66}

\bibitem[\protect\citeauthoryear{{Katz} et~al.,}{{Katz}
  et~al.}{2023}]{Katz2023TwoModes}
{Katz} H.,  et~al., 2023, \mn@doi [\mnras] {10.1093/mnras/stac3019}, \href
  {https://scixplorer.org/abs/2023MNRAS.518..270K} {518, 270}

\bibitem[\protect\citeauthoryear{{Katz} et~al.,}{{Katz}
  et~al.}{2026}]{Katz2025}
{Katz} H.,  et~al., 2026, \mn@doi [The Open Journal of Astrophysics]
  {10.33232/001c.169643}, \href
  {https://scixplorer.org/abs/2026OJAp....969643K} {9, 69643}

\bibitem[\protect\citeauthoryear{{Kim}, {Kim}  \& {Ostriker}}{{Kim}
  et~al.}{2019}]{Kim2019CloudEscape}
{Kim} J.-G.,  {Kim} W.-T.,   {Ostriker} E.~C.,  2019, \mn@doi [\apj]
  {10.3847/1538-4357/ab3d3d}, \href
  {https://scixplorer.org/abs/2019ApJ...883..102K} {883, 102}

\bibitem[\protect\citeauthoryear{{Kim} et~al.,}{{Kim}
  et~al.}{2023}]{Kim2023Sunburst}
{Kim} K.~J.,  et~al., 2023, \mn@doi [\apjl] {10.3847/2041-8213/acf0c5}, \href
  {https://scixplorer.org/abs/2023ApJ...955L..17K} {955, L17}

\bibitem[\protect\citeauthoryear{{Kimm} \& {Cen}}{{Kimm} \&
  {Cen}}{2014}]{Kimm2014}
{Kimm} T.,  {Cen} R.,  2014, \mn@doi [\apj] {10.1088/0004-637X/788/2/121},
  \href {https://scixplorer.org/abs/2014ApJ...788..121K} {788, 121}

\bibitem[\protect\citeauthoryear{{Kimm}, {Blaizot}, {Garel}, {Michel-Dansac},
  {Katz}, {Rosdahl}, {Verhamme}  \& {Haehnelt}}{{Kimm}
  et~al.}{2019}]{Kimm2019Clouds}
{Kimm} T.,  {Blaizot} J.,  {Garel} T.,  {Michel-Dansac} L.,  {Katz} H.,
  {Rosdahl} J.,  {Verhamme} A.,   {Haehnelt} M.,  2019, \mn@doi [\mnras]
  {10.1093/mnras/stz989}, \href
  {https://scixplorer.org/abs/2019MNRAS.486.2215K} {486, 2215}

\bibitem[\protect\citeauthoryear{{Kostyuk}, {Nelson}, {Ciardi}, {Glatzle}  \&
  {Pillepich}}{{Kostyuk} et~al.}{2023}]{Kostyuk2023}
{Kostyuk} I.,  {Nelson} D.,  {Ciardi} B.,  {Glatzle} M.,   {Pillepich} A.,
  2023, \mn@doi [\mnras] {10.1093/mnras/stad677}, \href
  {https://scixplorer.org/abs/2023MNRAS.521.3077K} {521, 3077}

\bibitem[\protect\citeauthoryear{{Levermore}}{{Levermore}}{1984}]{Levermore1984}
{Levermore} C.~D.,  1984, \mn@doi [\jqsrt] {10.1016/0022-4073(84)90112-2},
  \href {https://scixplorer.org/abs/1984JQSRT..31..149L} {31, 149}

\bibitem[\protect\citeauthoryear{{Lewis} et~al.,}{{Lewis}
  et~al.}{2020}]{Lewis2020CoDaBudget}
{Lewis} J. S.~W.,  et~al., 2020, \mn@doi [\mnras] {10.1093/mnras/staa1748},
  \href {https://scixplorer.org/abs/2020MNRAS.496.4342L} {496, 4342}

\bibitem[\protect\citeauthoryear{{Lewis} et~al.,}{{Lewis}
  et~al.}{2022}]{lewis2022short}
{Lewis} J. S.~W.,  et~al., 2022, \mn@doi [\mnras] {10.1093/mnras/stac2383},
  \href {https://scixplorer.org/abs/2022MNRAS.516.3389L} {516, 3389}

\bibitem[\protect\citeauthoryear{{Lewis}, {Ocvirk}, {Dubois}, {Aubert},
  {Chardin}, {Gillet}  \& {Th{\'e}lie}}{{Lewis}
  et~al.}{2023}]{Lewis2023Dustier}
{Lewis} J. S.~W.,  {Ocvirk} P.,  {Dubois} Y.,  {Aubert} D.,  {Chardin} J.,
  {Gillet} N.,   {Th{\'e}lie} {\'E}.,  2023, \mn@doi [\mnras]
  {10.1093/mnras/stad081}, \href
  {https://scixplorer.org/abs/2023MNRAS.519.5987L} {519, 5987}

\bibitem[\protect\citeauthoryear{{Ma}, {Hopkins}, {Kasen}, {Quataert},
  {Faucher-Gigu{\`e}re}, {Kere{\v{s}}}, {Murray}  \& {Strom}}{{Ma}
  et~al.}{2016}]{Ma2016Binaries}
{Ma} X.,  {Hopkins} P.~F.,  {Kasen} D.,  {Quataert} E.,  {Faucher-Gigu{\`e}re}
  C.-A.,  {Kere{\v{s}}} D.,  {Murray} N.,   {Strom} A.,  2016, \mn@doi [\mnras]
  {10.1093/mnras/stw941}, \href
  {https://scixplorer.org/abs/2016MNRAS.459.3614M} {459, 3614}

\bibitem[\protect\citeauthoryear{{Ma}, {Ciardi}, {Eide}  \& {Helgason}}{{Ma}
  et~al.}{2018}]{ma2018}
{Ma} Q.,  {Ciardi} B.,  {Eide} M.~B.,   {Helgason} K.,  2018, \mn@doi [\mnras]
  {10.1093/mnras/sty1806}, \href
  {https://scixplorer.org/abs/2018MNRAS.480...26M} {480, 26}

\bibitem[\protect\citeauthoryear{{Ma}, {Quataert}, {Wetzel}, {Hopkins},
  {Faucher-Gigu{\`e}re}  \& {Kere{\v{s}}}}{{Ma} et~al.}{2020}]{Ma2020}
{Ma} X.,  {Quataert} E.,  {Wetzel} A.,  {Hopkins} P.~F.,  {Faucher-Gigu{\`e}re}
  C.-A.,   {Kere{\v{s}}} D.,  2020, \mn@doi [\mnras] {10.1093/mnras/staa2404},
  \href {https://scixplorer.org/abs/2020MNRAS.498.2001M} {498, 2001}

\bibitem[\protect\citeauthoryear{{Madau} \& {Fragos}}{{Madau} \&
  {Fragos}}{2017}]{Madau2017}
{Madau} P.,  {Fragos} T.,  2017, \mn@doi [\apj] {10.3847/1538-4357/aa6af9},
  \href {https://scixplorer.org/abs/2017ApJ...840...39M} {840, 39}

\bibitem[\protect\citeauthoryear{{Madau}, {Haardt}  \& {Rees}}{{Madau}
  et~al.}{1999}]{Madau1999}
{Madau} P.,  {Haardt} F.,   {Rees} M.~J.,  1999, \mn@doi [\apj]
  {10.1086/306975}, \href {https://scixplorer.org/abs/1999ApJ...514..648M}
  {514, 648}

\bibitem[\protect\citeauthoryear{{Madau}, {Giallongo}, {Grazian}  \&
  {Haardt}}{{Madau} et~al.}{2024}]{Madau2024AGN}
{Madau} P.,  {Giallongo} E.,  {Grazian} A.,   {Haardt} F.,  2024, \mn@doi
  [\apj] {10.3847/1538-4357/ad5ce8}, \href
  {https://scixplorer.org/abs/2024ApJ...971...75M} {971, 75}

\bibitem[\protect\citeauthoryear{{Mason}, {Treu}, {Dijkstra}, {Mesinger},
  {Trenti}, {Pentericci}, {de Barros}  \& {Vanzella}}{{Mason}
  et~al.}{2018}]{Mason2018}
{Mason} C.~A.,  {Treu} T.,  {Dijkstra} M.,  {Mesinger} A.,  {Trenti} M.,
  {Pentericci} L.,  {de Barros} S.,   {Vanzella} E.,  2018, \mn@doi [\apj]
  {10.3847/1538-4357/aab0a7}, \href
  {https://scixplorer.org/abs/2018ApJ...856....2M} {856, 2}

\bibitem[\protect\citeauthoryear{{Matsuoka} et~al.,}{{Matsuoka}
  et~al.}{2018}]{Matsuoka2018SHELLQs}
{Matsuoka} Y.,  et~al., 2018, \mn@doi [\apj] {10.3847/1538-4357/aaee7a}, \href
  {https://scixplorer.org/abs/2018ApJ...869..150M} {869, 150}

\bibitem[\protect\citeauthoryear{{McClymont}, {Smith}  \&
  {Tacchella}}{{McClymont} et~al.}{2025}]{McClymont2025colt}
{McClymont} W.,  {Smith} A.,   {Tacchella} S.,  2025, \mn@doi [arXiv e-prints]
  {10.48550/arXiv.2510.13952}, \href
  {https://scixplorer.org/abs/2025arXiv251013952M} {p. arXiv:2510.13952}

\bibitem[\protect\citeauthoryear{{McGreer}, {Mesinger}  \&
  {D'Odorico}}{{McGreer} et~al.}{2015}]{McGreer2015}
{McGreer} I.~D.,  {Mesinger} A.,   {D'Odorico} V.,  2015, \mn@doi [\mnras]
  {10.1093/mnras/stu2449}, \href
  {https://scixplorer.org/abs/2015MNRAS.447..499M} {447, 499}

\bibitem[\protect\citeauthoryear{{McQuinn}, {Lidz}, {Zahn}, {Dutta},
  {Hernquist}  \& {Zaldarriaga}}{{McQuinn}
  et~al.}{2007}]{McQuinn2007Morphology}
{McQuinn} M.,  {Lidz} A.,  {Zahn} O.,  {Dutta} S.,  {Hernquist} L.,
  {Zaldarriaga} M.,  2007, \mn@doi [\mnras] {10.1111/j.1365-2966.2007.11489.x},
  \href {https://scixplorer.org/abs/2007MNRAS.377.1043M} {377, 1043}

\bibitem[\protect\citeauthoryear{{McQuinn}, {Lidz}, {Zaldarriaga}, {Hernquist},
  {Hopkins}, {Dutta}  \& {Faucher-Gigu{\`e}re}}{{McQuinn}
  et~al.}{2009}]{mcquinn2009he}
{McQuinn} M.,  {Lidz} A.,  {Zaldarriaga} M.,  {Hernquist} L.,  {Hopkins} P.~F.,
   {Dutta} S.,   {Faucher-Gigu{\`e}re} C.-A.,  2009, \mn@doi [\apj]
  {10.1088/0004-637X/694/2/842}, \href
  {https://scixplorer.org/abs/2009ApJ...694..842M} {694, 842}

\bibitem[\protect\citeauthoryear{{Mehrotra} et~al.,}{{Mehrotra}
  et~al.}{2026}]{Mehrotra2026Delay}
{Mehrotra} P.,  et~al., 2026, \mn@doi [arXiv e-prints]
  {10.48550/arXiv.2610.30265}, \href
  {https://scixplorer.org/abs/2026arXiv261030265M} {p. arXiv:2610.30265}

\bibitem[\protect\citeauthoryear{{Miralda-Escud{\'e}}, {Haehnelt}  \&
  {Rees}}{{Miralda-Escud{\'e}} et~al.}{2000}]{MiraldaEscude2000}
{Miralda-Escud{\'e}} J.,  {Haehnelt} M.,   {Rees} M.~J.,  2000, \mn@doi [\apj]
  {10.1086/308330}, \href {https://scixplorer.org/abs/2000ApJ...530....1M}
  {530, 1}

\bibitem[\protect\citeauthoryear{{Mirocha} \& {Furlanetto}}{{Mirocha} \&
  {Furlanetto}}{2023}]{MirochaFurlanetto2023}
{Mirocha} J.,  {Furlanetto} S.~R.,  2023, \mn@doi [\mnras]
  {10.1093/mnras/stac3578}, \href
  {https://scixplorer.org/abs/2023MNRAS.519..843M} {519, 843}

\bibitem[\protect\citeauthoryear{{Mu{\~n}oz}, {Mirocha}, {Chisholm},
  {Furlanetto}  \& {Mason}}{{Mu{\~n}oz} et~al.}{2024}]{Munoz2024}
{Mu{\~n}oz} J.~B.,  {Mirocha} J.,  {Chisholm} J.,  {Furlanetto} S.~R.,
  {Mason} C.,  2024, \mn@doi [\mnras] {10.1093/mnrasl/slae086}, \href
  {https://scixplorer.org/abs/2024MNRAS.535L..37M} {535, L37}

\bibitem[\protect\citeauthoryear{{Naidu}, {Tacchella}, {Mason}, {Bose}, {Oesch}
   \& {Conroy}}{{Naidu} et~al.}{2020}]{Naidu2020}
{Naidu} R.~P.,  {Tacchella} S.,  {Mason} C.~A.,  {Bose} S.,  {Oesch} P.~A.,
  {Conroy} C.,  2020, \mn@doi [\apj] {10.3847/1538-4357/ab7cc9}, \href
  {https://scixplorer.org/abs/2020ApJ...892..109N} {892, 109}

\bibitem[\protect\citeauthoryear{{Neyer} et~al.,}{{Neyer}
  et~al.}{2024}]{Neyer2024}
{Neyer} M.,  et~al., 2024, \mn@doi [\mnras] {10.1093/mnras/stae1325}, \href
  {https://scixplorer.org/abs/2024MNRAS.531.2943N} {531, 2943}

\bibitem[\protect\citeauthoryear{{Neyer} et~al.,}{{Neyer}
  et~al.}{2026a}]{NeyerLumina2026}
{Neyer} M.,  et~al., 2026a, \mn@doi [arXiv e-prints]
  {10.48550/arXiv.2609.28390}, \href
  {https://scixplorer.org/abs/2026arXiv260928390N} {p. arXiv:2609.28390}

\bibitem[\protect\citeauthoryear{{Neyer}, {Smith}, {Vogelsberger},
  {Garc{\'\i}a}, {Kannan}, {Garaldi}  \& {Keating}}{{Neyer}
  et~al.}{2026b}]{NeyerLAE2026}
{Neyer} M.,  {Smith} A.,  {Vogelsberger} M.,  {Garc{\'\i}a} L.~{\'A}.,
  {Kannan} R.,  {Garaldi} E.,   {Keating} L.,  2026b, \mn@doi [The Open Journal
  of Astrophysics] {10.33232/001c.160756}, \href
  {https://scixplorer.org/abs/2026OJAp....960756N} {9, 60756}

\bibitem[\protect\citeauthoryear{{Paardekooper}, {Khochfar}  \& {Dalla
  Vecchia}}{{Paardekooper} et~al.}{2015}]{Paardekooper2015}
{Paardekooper} J.-P.,  {Khochfar} S.,   {Dalla Vecchia} C.,  2015, \mn@doi
  [\mnras] {10.1093/mnras/stv1114}, \href
  {https://scixplorer.org/abs/2015MNRAS.451.2544P} {451, 2544}

\bibitem[\protect\citeauthoryear{{Pacucci}, {Mesinger}, {Mineo}  \&
  {Ferrara}}{{Pacucci} et~al.}{2014}]{2014Pacucci}
{Pacucci} F.,  {Mesinger} A.,  {Mineo} S.,   {Ferrara} A.,  2014, \mn@doi
  [\mnras] {10.1093/mnras/stu1240}, \href
  {https://scixplorer.org/abs/2014MNRAS.443..678P} {443, 678}

\bibitem[\protect\citeauthoryear{{Pahl}, {Shapley}, {Steidel}, {Chen}  \&
  {Reddy}}{{Pahl} et~al.}{2021}]{Pahl2021}
{Pahl} A.~J.,  {Shapley} A.,  {Steidel} C.~C.,  {Chen} Y.,   {Reddy} N.~A.,
  2021, \mn@doi [\mnras] {10.1093/mnras/stab1374}, \href
  {https://scixplorer.org/abs/2021MNRAS.505.2447P} {505, 2447}

\bibitem[\protect\citeauthoryear{{Papovich} et~al.,}{{Papovich}
  et~al.}{2026}]{Papovich2026}
{Papovich} C.,  et~al., 2026, \mn@doi [\apj] {10.3847/1538-4357/ae3b25}, \href
  {https://scixplorer.org/abs/2026ApJ..1000..111P} {1000, 111}

\bibitem[\protect\citeauthoryear{{Pawlik}, {Rahmati}, {Schaye}, {Jeon}  \&
  {Dalla Vecchia}}{{Pawlik} et~al.}{2017}]{aurora2017}
{Pawlik} A.~H.,  {Rahmati} A.,  {Schaye} J.,  {Jeon} M.,   {Dalla Vecchia} C.,
  2017, \mn@doi [\mnras] {10.1093/mnras/stw2869}, \href
  {https://scixplorer.org/abs/2017MNRAS.466..960P} {466, 960}

\bibitem[\protect\citeauthoryear{{Pentericci} et~al.,}{{Pentericci}
  et~al.}{2014}]{Pentericci2014}
{Pentericci} L.,  et~al., 2014, \mn@doi [\apj] {10.1088/0004-637X/793/2/113},
  \href {https://scixplorer.org/abs/2014ApJ...793..113P} {793, 113}

\bibitem[\protect\citeauthoryear{{Pillepich} et~al.,}{{Pillepich}
  et~al.}{2018}]{Pillepich2018Model}
{Pillepich} A.,  et~al., 2018, \mn@doi [\mnras] {10.1093/mnras/stx2656}, \href
  {https://scixplorer.org/abs/2018MNRAS.473.4077P} {473, 4077}

\bibitem[\protect\citeauthoryear{{Planck Collaboration} et~al.,}{{Planck
  Collaboration} et~al.}{2020}]{Planck2020}
{Planck Collaboration} et~al., 2020, \mn@doi [\aap]
  {10.1051/0004-6361/201833910}, \href
  {https://scixplorer.org/abs/2020A&A...641A...6P} {641, A6}

\bibitem[\protect\citeauthoryear{{Pritchard} \& {Furlanetto}}{{Pritchard} \&
  {Furlanetto}}{2007}]{Pritchard2007}
{Pritchard} J.~R.,  {Furlanetto} S.~R.,  2007, \mn@doi [\mnras]
  {10.1111/j.1365-2966.2007.11519.x}, \href
  {https://scixplorer.org/abs/2007MNRAS.376.1680P} {376, 1680}

\bibitem[\protect\citeauthoryear{{Rey} et~al.,}{{Rey}
  et~al.}{2026}]{Rey2026Megatron}
{Rey} M.,  et~al., 2026, \mn@doi [The Open Journal of Astrophysics]
  {10.33232/001c.169605}, \href
  {https://scixplorer.org/abs/2026OJAp....969605R} {9, 69605}

\bibitem[\protect\citeauthoryear{{Robertson} et~al.,}{{Robertson}
  et~al.}{2013}]{Robertson2013UDF}
{Robertson} B.~E.,  et~al., 2013, \mn@doi [\apj] {10.1088/0004-637X/768/1/71},
  \href {https://scixplorer.org/abs/2013ApJ...768...71R} {768, 71}

\bibitem[\protect\citeauthoryear{{Robertson}, {Ellis}, {Furlanetto}  \&
  {Dunlop}}{{Robertson} et~al.}{2015}]{Robertson2015}
{Robertson} B.~E.,  {Ellis} R.~S.,  {Furlanetto} S.~R.,   {Dunlop} J.~S.,
  2015, \mn@doi [\apjl] {10.1088/2041-8205/802/2/L19}, \href
  {https://scixplorer.org/abs/2015ApJ...802L..19R} {802, L19}

\bibitem[\protect\citeauthoryear{{Rosdahl}, {Blaizot}, {Aubert}, {Stranex}  \&
  {Teyssier}}{{Rosdahl} et~al.}{2013}]{Rosdahl2013}
{Rosdahl} J.,  {Blaizot} J.,  {Aubert} D.,  {Stranex} T.,   {Teyssier} R.,
  2013, \mn@doi [\mnras] {10.1093/mnras/stt1722}, \href
  {https://scixplorer.org/abs/2013MNRAS.436.2188R} {436, 2188}

\bibitem[\protect\citeauthoryear{{Rosdahl} et~al.,}{{Rosdahl}
  et~al.}{2018}]{rosdahl2018sphinx}
{Rosdahl} J.,  et~al., 2018, \mn@doi [\mnras] {10.1093/mnras/sty1655}, \href
  {https://scixplorer.org/abs/2018MNRAS.479..994R} {479, 994}

\bibitem[\protect\citeauthoryear{{Rosdahl} et~al.,}{{Rosdahl}
  et~al.}{2022}]{sphinx2022}
{Rosdahl} J.,  et~al., 2022, \mn@doi [\mnras] {10.1093/mnras/stac1942}, \href
  {https://scixplorer.org/abs/2022MNRAS.515.2386R} {515, 2386}

\bibitem[\protect\citeauthoryear{{Sadain} et~al.,}{{Sadain}
  et~al.}{2026}]{Sadain2026}
{Sadain} A.,  et~al., 2026, \mn@doi [The Open Journal of Astrophysics]
  {10.33232/001c.172541}, \href
  {https://scixplorer.org/abs/2026OJAp....972541S} {9, 72541}

\bibitem[\protect\citeauthoryear{{Santos}}{{Santos}}{2004}]{Santos2004}
{Santos} M.~R.,  2004, \mn@doi [\mnras] {10.1111/j.1365-2966.2004.07594.x},
  \href {https://scixplorer.org/abs/2004MNRAS.349.1137S} {349, 1137}

\bibitem[\protect\citeauthoryear{{Schawinski}, {Koss}, {Berney}  \&
  {Sartori}}{{Schawinski} et~al.}{2015}]{Schawinski2015Flicker}
{Schawinski} K.,  {Koss} M.,  {Berney} S.,   {Sartori} L.~F.,  2015, \mn@doi
  [\mnras] {10.1093/mnras/stv1136}, \href
  {https://scixplorer.org/abs/2015MNRAS.451.2517S} {451, 2517}

\bibitem[\protect\citeauthoryear{{Sharma}, {Theuns}, {Frenk}, {Bower}, {Crain},
  {Schaller}  \& {Schaye}}{{Sharma} et~al.}{2016}]{Sharma2016Bright}
{Sharma} M.,  {Theuns} T.,  {Frenk} C.,  {Bower} R.,  {Crain} R.,  {Schaller}
  M.,   {Schaye} J.,  2016, \mn@doi [\mnras] {10.1093/mnrasl/slw021}, \href
  {https://scixplorer.org/abs/2016MNRAS.458L..94S} {458, L94}

\bibitem[\protect\citeauthoryear{{Shen}, {Hopkins}, {Faucher-Gigu{\`e}re},
  {Alexander}, {Richards}, {Ross}  \& {Hickox}}{{Shen} et~al.}{2020}]{Shen2020}
{Shen} X.,  {Hopkins} P.~F.,  {Faucher-Gigu{\`e}re} C.-A.,  {Alexander} D.~M.,
  {Richards} G.~T.,  {Ross} N.~P.,   {Hickox} R.~C.,  2020, \mn@doi [\mnras]
  {10.1093/mnras/staa1381}, \href
  {https://scixplorer.org/abs/2020MNRAS.495.3252S} {495, 3252}

\bibitem[\protect\citeauthoryear{{Shen} et~al.,}{{Shen}
  et~al.}{2026}]{Shen2026}
{Shen} X.,  et~al., 2026, \mn@doi [\mnras] {10.1093/mnras/stag2082}, \href
  {https://scixplorer.org/abs/2026MNRAS.553g2082S} {553, stag2082}

\bibitem[\protect\citeauthoryear{{Shull}, {Harness}, {Trenti}  \&
  {Smith}}{{Shull} et~al.}{2012}]{Shull2012}
{Shull} J.~M.,  {Harness} A.,  {Trenti} M.,   {Smith} B.~D.,  2012, \mn@doi
  [\apj] {10.1088/0004-637X/747/2/100}, \href
  {https://scixplorer.org/abs/2012ApJ...747..100S} {747, 100}

\bibitem[\protect\citeauthoryear{{Simmonds} et~al.,}{{Simmonds}
  et~al.}{2024a}]{Simmonds2024ELG}
{Simmonds} C.,  et~al., 2024a, \mn@doi [\mnras] {10.1093/mnras/stad3605}, \href
  {https://scixplorer.org/abs/2024MNRAS.527.6139S} {527, 6139}

\bibitem[\protect\citeauthoryear{{Simmonds} et~al.,}{{Simmonds}
  et~al.}{2024b}]{Simmonds2024}
{Simmonds} C.,  et~al., 2024b, \mn@doi [\mnras] {10.1093/mnras/stae2537}, \href
  {https://scixplorer.org/abs/2024MNRAS.535.2998S} {535, 2998}

\bibitem[\protect\citeauthoryear{{Smith}, {Safranek-Shrader}, {Bromm}  \&
  {Milosavljevi{\'c}}}{{Smith} et~al.}{2015}]{Smith2015colt}
{Smith} A.,  {Safranek-Shrader} C.,  {Bromm} V.,   {Milosavljevi{\'c}} M.,
  2015, \mn@doi [\mnras] {10.1093/mnras/stv565}, \href
  {https://scixplorer.org/abs/2015MNRAS.449.4336S} {449, 4336}

\bibitem[\protect\citeauthoryear{{Smith}, {Ma}, {Bromm}, {Finkelstein},
  {Hopkins}, {Faucher-Gigu{\`e}re}  \& {Kere{\v{s}}}}{{Smith}
  et~al.}{2019}]{Smith2019colt}
{Smith} A.,  {Ma} X.,  {Bromm} V.,  {Finkelstein} S.~L.,  {Hopkins} P.~F.,
  {Faucher-Gigu{\`e}re} C.-A.,   {Kere{\v{s}}} D.,  2019, \mn@doi [\mnras]
  {10.1093/mnras/sty3483}, \href
  {https://scixplorer.org/abs/2019MNRAS.484...39S} {484, 39}

\bibitem[\protect\citeauthoryear{{Smith}, {Kannan}, {Garaldi}, {Vogelsberger},
  {Pakmor}, {Springel}  \& {Hernquist}}{{Smith} et~al.}{2022a}]{Smith2022}
{Smith} A.,  {Kannan} R.,  {Garaldi} E.,  {Vogelsberger} M.,  {Pakmor} R.,
  {Springel} V.,   {Hernquist} L.,  2022a, \mn@doi [\mnras]
  {10.1093/mnras/stac713}, \href
  {https://scixplorer.org/abs/2022MNRAS.512.3243S} {512, 3243}

\bibitem[\protect\citeauthoryear{{Smith} et~al.,}{{Smith}
  et~al.}{2022b}]{Smith2022colt}
{Smith} A.,  et~al., 2022b, \mn@doi [\mnras] {10.1093/mnras/stac2641}, \href
  {https://scixplorer.org/abs/2022MNRAS.517....1S} {517, 1}

\bibitem[\protect\citeauthoryear{{Smith} et~al.,}{{Smith}
  et~al.}{2026}]{Smith2026Tau}
{Smith} A.,  et~al., 2026, \mn@doi [arXiv e-prints]
  {10.48550/arXiv.2605.18939}, \href
  {https://scixplorer.org/abs/2026arXiv260518939S} {p. arXiv:2605.18939}

\bibitem[\protect\citeauthoryear{{Sobacchi} \& {Mesinger}}{{Sobacchi} \&
  {Mesinger}}{2013}]{SobacchiMesinger2013}
{Sobacchi} E.,  {Mesinger} A.,  2013, \mn@doi [\mnras] {10.1093/mnrasl/slt035},
  \href {https://scixplorer.org/abs/2013MNRAS.432L..51S} {432, L51}

\bibitem[\protect\citeauthoryear{{Springel}}{{Springel}}{2010}]{springel2010pur}
{Springel} V.,  2010, \mn@doi [\mnras] {10.1111/j.1365-2966.2009.15715.x},
  \href {https://scixplorer.org/abs/2010MNRAS.401..791S} {401, 791}

\bibitem[\protect\citeauthoryear{{Springel} \& {Hernquist}}{{Springel} \&
  {Hernquist}}{2003}]{SpringelHernquist2003ISM}
{Springel} V.,  {Hernquist} L.,  2003, \mn@doi [\mnras]
  {10.1046/j.1365-8711.2003.06206.x}, \href
  {https://scixplorer.org/abs/2003MNRAS.339..289S} {339, 289}

\bibitem[\protect\citeauthoryear{{Springel}, {White}, {Tormen}  \&
  {Kauffmann}}{{Springel} et~al.}{2001}]{Springel2001Subfind}
{Springel} V.,  {White} S. D.~M.,  {Tormen} G.,   {Kauffmann} G.,  2001,
  \mn@doi [\mnras] {10.1046/j.1365-8711.2001.04912.x}, \href
  {https://scixplorer.org/abs/2001MNRAS.328..726S} {328, 726}

\bibitem[\protect\citeauthoryear{{Stanway} \& {Eldridge}}{{Stanway} \&
  {Eldridge}}{2018}]{Stanway2018}
{Stanway} E.~R.,  {Eldridge} J.~J.,  2018, \mn@doi [\mnras]
  {10.1093/mnras/sty1353}, \href
  {https://scixplorer.org/abs/2018MNRAS.479...75S} {479, 75}

\bibitem[\protect\citeauthoryear{{Steidel}, {Bogosavljevi{\'c}}, {Shapley},
  {Reddy}, {Rudie}, {Pettini}, {Trainor}  \& {Strom}}{{Steidel}
  et~al.}{2018}]{Steidel2018}
{Steidel} C.~C.,  {Bogosavljevi{\'c}} M.,  {Shapley} A.~E.,  {Reddy} N.~A.,
  {Rudie} G.~C.,  {Pettini} M.,  {Trainor} R.~F.,   {Strom} A.~L.,  2018,
  \mn@doi [\apj] {10.3847/1538-4357/aaed28}, \href
  {https://scixplorer.org/abs/2018ApJ...869..123S} {869, 123}

\bibitem[\protect\citeauthoryear{{Stoffers}, {Tacchella}, {Simmonds}, {Johnson}
   \& {Maiolino}}{{Stoffers} et~al.}{2026}]{Stoffers2026}
{Stoffers} A.,  {Tacchella} S.,  {Simmonds} C.,  {Johnson} B.~D.,   {Maiolino}
  R.,  2026, \mn@doi [\mnras] {10.1093/mnras/stag984}, \href
  {https://scixplorer.org/abs/2026MNRAS.549ag984S} {549, stag984}

\bibitem[\protect\citeauthoryear{{Summerfield} et~al.,}{{Summerfield}
  et~al.}{2026}]{Summerfield2026}
{Summerfield} Z.,  et~al., 2026, \mn@doi [\mnras] {10.1093/mnras/stag2176},
  \href {https://scixplorer.org/abs/2026MNRAS.553g2176S} {553, stag2176}

\bibitem[\protect\citeauthoryear{{Sun}, {Faucher-Gigu{\`e}re}, {Hayward}  \&
  {Shen}}{{Sun} et~al.}{2023}]{Sun2023Selection}
{Sun} G.,  {Faucher-Gigu{\`e}re} C.-A.,  {Hayward} C.~C.,   {Shen} X.,  2023,
  \mn@doi [\mnras] {10.1093/mnras/stad2902}, \href
  {https://scixplorer.org/abs/2023MNRAS.526.2665S} {526, 2665}

\bibitem[\protect\citeauthoryear{{Tacchella} et~al.,}{{Tacchella}
  et~al.}{2022}]{Tacchella2022Halpha}
{Tacchella} S.,  et~al., 2022, \mn@doi [\mnras] {10.1093/mnras/stac818}, \href
  {https://scixplorer.org/abs/2022MNRAS.513.2904T} {513, 2904}

\bibitem[\protect\citeauthoryear{{Trebitsch}, {Blaizot}, {Rosdahl}, {Devriendt}
   \& {Slyz}}{{Trebitsch} et~al.}{2017}]{Trebitsch2017}
{Trebitsch} M.,  {Blaizot} J.,  {Rosdahl} J.,  {Devriendt} J.,   {Slyz} A.,
  2017, \mn@doi [\mnras] {10.1093/mnras/stx1060}, \href
  {https://scixplorer.org/abs/2017MNRAS.470..224T} {470, 224}

\bibitem[\protect\citeauthoryear{{Trebitsch}, {Volonteri}, {Dubois}  \&
  {Madau}}{{Trebitsch} et~al.}{2018}]{Trebitsch2018AGN}
{Trebitsch} M.,  {Volonteri} M.,  {Dubois} Y.,   {Madau} P.,  2018, \mn@doi
  [\mnras] {10.1093/mnras/sty1406}, \href
  {https://scixplorer.org/abs/2018MNRAS.478.5607T} {478, 5607}

\bibitem[\protect\citeauthoryear{{Trebitsch} et~al.,}{{Trebitsch}
  et~al.}{2021}]{Trebitsch2021Obelisk}
{Trebitsch} M.,  et~al., 2021, \mn@doi [\aap] {10.1051/0004-6361/202037698},
  \href {https://scixplorer.org/abs/2021A&A...653A.154T} {653, A154}

\bibitem[\protect\citeauthoryear{{Vanzella} et~al.,}{{Vanzella}
  et~al.}{2016}]{Vanzella2016Ion2}
{Vanzella} E.,  et~al., 2016, \mn@doi [\apj] {10.3847/0004-637X/825/1/41},
  \href {https://scixplorer.org/abs/2016ApJ...825...41V} {825, 41}

\bibitem[\protect\citeauthoryear{{Verner}, {Ferland}, {Korista}  \&
  {Yakovlev}}{{Verner} et~al.}{1996}]{VernerFerland1996}
{Verner} D.~A.,  {Ferland} G.~J.,  {Korista} K.~T.,   {Yakovlev} D.~G.,  1996,
  \mn@doi [\apj] {10.1086/177435}, \href
  {https://scixplorer.org/abs/1996ApJ...465..487V} {465, 487}

\bibitem[\protect\citeauthoryear{{Vogelsberger}, {Genel}, {Sijacki}, {Torrey},
  {Springel}  \& {Hernquist}}{{Vogelsberger} et~al.}{2013}]{Vogelsberger2013}
{Vogelsberger} M.,  {Genel} S.,  {Sijacki} D.,  {Torrey} P.,  {Springel} V.,
  {Hernquist} L.,  2013, \mn@doi [\mnras] {10.1093/mnras/stt1789}, \href
  {https://scixplorer.org/abs/2013MNRAS.436.3031V} {436, 3031}

\bibitem[\protect\citeauthoryear{{Vogelsberger} et~al.,}{{Vogelsberger}
  et~al.}{2020}]{Vogelsberger2020dust}
{Vogelsberger} M.,  et~al., 2020, \mn@doi [\mnras] {10.1093/mnras/staa137},
  \href {https://scixplorer.org/abs/2020MNRAS.492.5167V} {492, 5167}

\bibitem[\protect\citeauthoryear{{Weibel} et~al.,}{{Weibel}
  et~al.}{2026}]{Weibel2026UVLF}
{Weibel} A.,  et~al., 2026, \mn@doi [\apj] {10.3847/1538-4357/ae5a9c}, \href
  {https://scixplorer.org/abs/2026ApJ..1002..136W} {1002, 136}

\bibitem[\protect\citeauthoryear{{Weinberger} et~al.,}{{Weinberger}
  et~al.}{2017}]{Weinberger2017}
{Weinberger} R.,  et~al., 2017, \mn@doi [\mnras] {10.1093/mnras/stw2944}, \href
  {https://scixplorer.org/abs/2017MNRAS.465.3291W} {465, 3291}

\bibitem[\protect\citeauthoryear{{Weinberger}, {Springel}  \&
  {Pakmor}}{{Weinberger} et~al.}{2020}]{weinberger2020arepo}
{Weinberger} R.,  {Springel} V.,   {Pakmor} R.,  2020, \mn@doi [\apjs]
  {10.3847/1538-4365/ab908c}, \href
  {https://scixplorer.org/abs/2020ApJS..248...32W} {248, 32}

\bibitem[\protect\citeauthoryear{{Weingartner} \& {Draine}}{{Weingartner} \&
  {Draine}}{2001}]{WeingartnerDraine2001}
{Weingartner} J.~C.,  {Draine} B.~T.,  2001, \mn@doi [\apj] {10.1086/318651},
  \href {https://scixplorer.org/abs/2001ApJ...548..296W} {548, 296}

\bibitem[\protect\citeauthoryear{{Whitler} et~al.,}{{Whitler}
  et~al.}{2025}]{Whitler2025UVLF}
{Whitler} L.,  et~al., 2025, \mn@doi [\apj] {10.3847/1538-4357/adfddc}, \href
  {https://scixplorer.org/abs/2025ApJ...992...63W} {992, 63}

\bibitem[\protect\citeauthoryear{{Wise}}{{Wise}}{2019}]{Wise2019}
{Wise} J.~H.,  2019, \mn@doi [Contemporary Physics]
  {10.1080/00107514.2019.1631548}, \href
  {https://scixplorer.org/abs/2019ConPh..60..145W} {60, 145}

\bibitem[\protect\citeauthoryear{{Wise}, {Demchenko}, {Halicek}, {Norman},
  {Turk}, {Abel}  \& {Smith}}{{Wise} et~al.}{2014}]{Wise2014Faint}
{Wise} J.~H.,  {Demchenko} V.~G.,  {Halicek} M.~T.,  {Norman} M.~L.,  {Turk}
  M.~J.,  {Abel} T.,   {Smith} B.~D.,  2014, \mn@doi [\mnras]
  {10.1093/mnras/stu979}, \href
  {https://scixplorer.org/abs/2014MNRAS.442.2560W} {442, 2560}

\bibitem[\protect\citeauthoryear{{Yeh} et~al.,}{{Yeh} et~al.}{2023}]{Yeh2023}
{Yeh} J. Y.-C.,  et~al., 2023, \mn@doi [\mnras] {10.1093/mnras/stad210}, \href
  {https://scixplorer.org/abs/2023MNRAS.520.2757Y} {520, 2757}

\bibitem[\protect\citeauthoryear{{Yung}, {Somerville}, {Finkelstein}, {Popping}
   \& {Dav{\'e}}}{{Yung} et~al.}{2019}]{Yung2019UVLF}
{Yung} L.~Y.~A.,  {Somerville} R.~S.,  {Finkelstein} S.~L.,  {Popping} G.,
  {Dav{\'e}} R.,  2019, \mn@doi [\mnras] {10.1093/mnras/sty3241}, \href
  {https://scixplorer.org/abs/2019MNRAS.483.2983Y} {483, 2983}

\bibitem[\protect\citeauthoryear{{Zhao}, {Smith}, {Kannan}, {Garaldi}, {Li},
  {Vogelsberger}, {Benson}  \& {Hernquist}}{{Zhao}
  et~al.}{2026}]{Zhao2026Environment}
{Zhao} Y.,  {Smith} A.,  {Kannan} R.,  {Garaldi} E.,  {Li} H.,  {Vogelsberger}
  M.,  {Benson} A.,   {Hernquist} L.,  2026, \mn@doi [\mnras]
  {10.1093/mnras/stag500}, \href
  {https://scixplorer.org/abs/2026MNRAS.547ag500Z} {547, stag500}

\bibitem[\protect\citeauthoryear{{Zhu} et~al.,}{{Zhu}
  et~al.}{2021}]{Zhu2021DarkGaps}
{Zhu} Y.,  et~al., 2021, \mn@doi [\apj] {10.3847/1538-4357/ac26c2}, \href
  {https://scixplorer.org/abs/2021ApJ...923..223Z} {923, 223}

\bibitem[\protect\citeauthoryear{{Zier}, {Kannan}, {Smith}, {Vogelsberger}  \&
  {Verbeek}}{{Zier} et~al.}{2024}]{zier2024adapting}
{Zier} O.,  {Kannan} R.,  {Smith} A.,  {Vogelsberger} M.,   {Verbeek} E.,
  2024, \mn@doi [\mnras] {10.1093/mnras/stae1837}, \href
  {https://scixplorer.org/abs/2024MNRAS.533..268Z} {533, 268}

\bibitem[\protect\citeauthoryear{{Zier} et~al.,}{{Zier}
  et~al.}{2025}]{Zier2025External}
{Zier} O.,  et~al., 2025, \mn@doi [\mnras] {10.1093/mnras/staf1052}, \href
  {https://scixplorer.org/abs/2025MNRAS.544..391Z} {544, 391}

\bibitem[\protect\citeauthoryear{{Zier} et~al.,}{{Zier}
  et~al.}{2026}]{Oliver2026}
{Zier} O.,  et~al., 2026, \mn@doi [\mnras] {10.1093/mnras/stag1469}, \href
  {https://scixplorer.org/abs/2026MNRAS.552g1469Z} {552, stag1469}

\makeatother
\end{thebibliography}

\begin{appendix}
\counterwithin*{figure}{section}\renewcommand{\thefigure}{\thesection\arabic{figure}}
\renewcommand*{\theHfigure}{appendix.\thesection.\arabic{figure}}
\renewcommand*{\theHtable}{appendix.\thesection.\arabic{table}}
\renewcommand*{\theHequation}{appendix.\thesection.\arabic{equation}}

\section{Catalog and measurement checks}
\label{app:catalog_checks}

\subsection{Low-mass sources and resolution limits}
\label{app:mass_floor}
\label{app:low_mass_budget}

Objects with $0<M_{200}<10^9\,\Msun$ remain in the photon budget, but their share of escaped photons decreases at every analyzed output toward lower redshift. Including their outer sources, this share falls from $56.2\%$ at $z=15.02$ to $0.34\%$ at $z=4.75$ in the dust-free calculation; both LyC calculations fall below $1\%$ at $z=5.00$ and remain below it through the lowest-redshift output analyzed here. The $10^9\,\Msun$ interpretation limit corresponds to only about $50$ dark-matter particles of mass $1.9\times10^7\,\Msun$ and is not a demonstrated convergence threshold. In the $z=4.75$ RT sample, the median fraction of FoF mass in gas and stars is $8.9\%$ for $M_{200}\geq10^9\,\Msun$ and $29.6\%$ for $0<M_{200}<10^{8.6}\,\Msun$. The corresponding medians of $M_{\rm FoF}/M_{200}$ are $1.22$ and $1.91$. The two mass definitions use different boundaries, so their difference alone does not imply an error in $M_{200}$. Appendix~\ref{app:resolution_sensitivity} tests the contributors' sensitivity to particle counts.

The group finder sets $M_{200}=R_{200}=0$ if no subhalo is identified. It also rejects a candidate sphere if its mean enclosed density exceeds $200\rho_{\rm crit}(z)$ by more than $10\%$ or its enclosed mass is less than five times the mean particle mass of the FoF group. Each overdensity definition is tested separately, so another mass estimate can remain non-zero. Since a zero catalog value does not establish a physical halo mass, we retain these groups' stellar emission in the global budget but exclude them from the $0<M_{200}<10^9\,\Msun$ subset. We treat all their stars as outer sources and assign them a total escape fraction of $0.18$ in both LyC calculations. Together the unclassified groups and the measured low-mass subset supply $56.4\%$ of the fiducial escaped budget at $z=15.02$. At $z=4.75$ their combined share is below $1\%$ of both the intrinsic and escaped budgets in either LyC calculation.

\subsection{Sources outside \texorpdfstring{$R_{200}$}{R200}}
\label{app:outside_sources}

\begin{figure}
    \centering
    \includegraphics[width=\columnwidth]{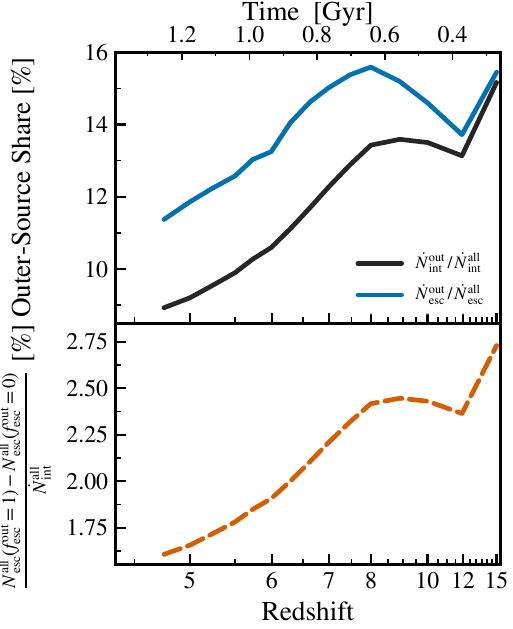}
    \caption{Sensitivity of the dust-free global budget to ionizing sources outside $R_{200}$. Top: the shares $\dot N_{\rm int}^{\rm out}/\dot N_{\rm int}^{\rm all}$ and $\dot N_{\rm esc}^{\rm out}/\dot N_{\rm esc}^{\rm all}$ of the intrinsic and fiducial escaped photon rates supplied by outer sources. Bottom: the change in total escape fraction in percentage points between the two outer-source transmission limits $f_{\rm esc}^{\rm out}=1$ and $0$, retaining $f_{\rm esc}^{\rm ISM}=0.18$ in both cases. The sums include outer stars in processed halos and objects whose stars all lie outside $R_{200}$. Horizontal spacing is linear in cosmic time.}
    \label{fig:outside_source_sensitivity}
\end{figure}

Figure~\ref{fig:outside_source_sensitivity} compares unit and zero transmission for halo-associated stars outside $R_{200}$, holding intrinsic rates and $f_{\rm esc}^{\rm ISM}=0.18$ fixed. These sources supply $8.9$--$15.2\%$ of intrinsic emission. Setting their transmission to zero lowers global escape by $1.6$--$2.7$ percentage points: it declines from $0.149$ at $z=15.02$ to $0.125$ at $z=4.75$, compared with $0.177$ to $0.141$ in the fiducial calculation. Both prescriptions preserve the decline, but not its amplitude.

\begin{figure}
    \centering
    \includegraphics[width=\columnwidth]{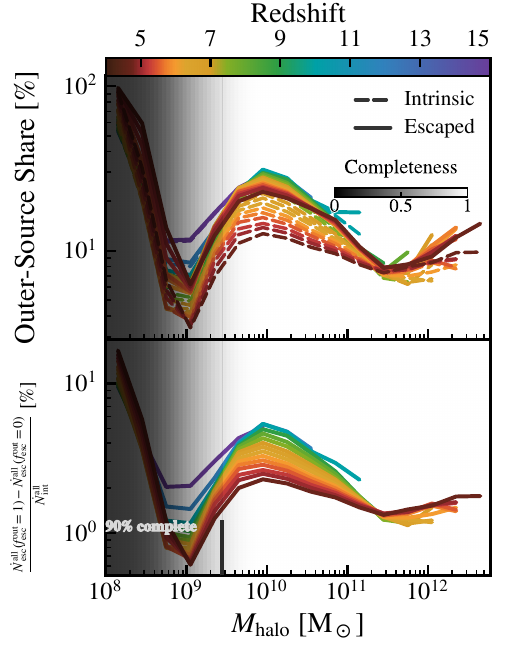}
    \caption{Outer-source sensitivity versus halo mass $M_{\rm halo}$. Top: outer-source shares of the intrinsic rate $\dot N_{\rm int}$ (dashed) and fiducial escaped rate $\dot N_{\rm esc}$ (solid) within $0.3$-dex bins. Bottom: the change in each bin's total escape fraction, in percentage points, between unit and zero outer-source transmission $f_{\rm esc}^{\rm out}$ at fixed intrinsic rates and $f_{\rm esc}^{\rm ISM}=0.18$. Colors give redshift; bins require $100$ halos. Gray shading and the marker show selection completeness and its $90\%$ threshold.}
    \label{fig:outside_source_sensitivity_by_mass}
\end{figure}

Figure~\ref{fig:outside_source_sensitivity_by_mass} shows the mass dependence of this response, with a broad maximum near $10^{10}\,\Msun$ above the interpretation limit. At $z=4.75$, zero outer-source transmission lowers escape by $2.3$ percentage points in the $10^{9.8}$--$10^{10.1}\,\Msun$ bin, compared with $1.3$--$1.8$ points above $10^{11}\,\Msun$. Larger outer-source fractions at lower masses occur where selection is incomplete and spherical-overdensity masses are least reliable.

\subsection{Estimator dependence of population escape fractions}
\label{app:estimators}

\begin{figure}
    \centering
    \includegraphics[width=\columnwidth]{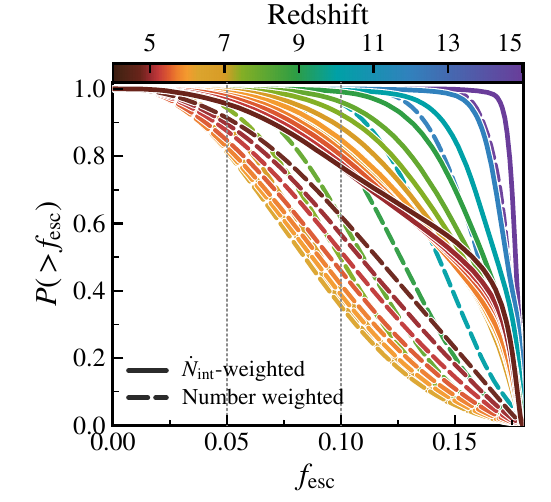}
    \caption{Complementary cumulative distributions, $P(>f_{\rm esc})$, for dust-free halos with internal stellar sources and transfer solutions. Solid curves weight halos by their intrinsic photon rates $\dot N_{\rm int}$ and dashed curves by number; color denotes redshift. Vertical guides mark $f_{\rm esc}=0.05$ and $0.10$.}
    \label{fig:fesc_dist}
\end{figure}

At the highest redshifts, the number- and intrinsic-photon-rate-weighted distributions in Figure~\ref{fig:fesc_dist} are nearly identical. They separate as a population of faint halos with low escape fractions develops. At $z=6.99$, only $40.9\%$ of halos have $f_{\rm esc}>0.10$, yet they produce $88.5\%$ of the intrinsic photons. By $z=4.75$, $62.1\%$ of halos exceed this threshold and produce $76.9\%$ of the photons. The two distributions differ most at intermediate epochs.

\subsection{Reference dependence of the budget comparison}
\label{app:fixed_composition}

\begin{figure}
    \centering
    \includegraphics[width=\columnwidth]{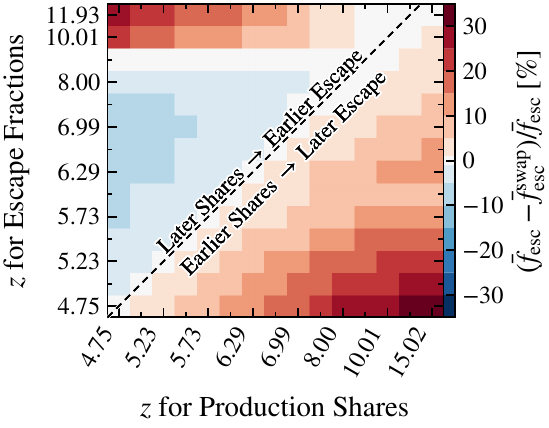}
    \caption{Mean escape after replacing production shares between snapshots. Each row keeps the escape fraction of each halo-mass bin fixed at the vertical-axis redshift and replaces only the bins' intrinsic production shares with those from the horizontal-axis redshift. Colors show $100(\bar f_{\rm esc}-\bar f_{\rm esc}^{\rm swap})/\bar f_{\rm esc}$ in percent, where $\bar f_{\rm esc}$ is the actual global escape fraction at the row redshift. Red indicates a reduction in escape, blue an increase, and the diagonal marks zero change. Colored cells retain the full replacement production in Equation~(\ref{eq:snapshot_share_swap}). The $z=15.02$ escape-fraction row is omitted because its highest-mass bin has no halos; its production shares remain on the horizontal axis. Applying earlier production shares to later transmission lowers the mean escape fraction in every comparison below the diagonal. The reverse exchange can raise or lower it.}
    \label{fig:snapshot_share_swap}
\end{figure}

To ask how the identity of the photon producers affects global escape, we redistribute the same total intrinsic photon rate among unchanged mass bins, using their production shares from another snapshot. Each bin keeps its own escape fraction from the chosen transmission epoch. More photons then pass through some bins and fewer through others, changing the global mean without changing the total supply or any bin's transmission. This is a replacement of the complete set of production weights, not an exchange of weights between low- and high-mass bins. We apply it to every pair of the fifteen snapshots in both directions. For a pair at $z_i$ and $z_j$, let $z_{\rm E}=\max(z_i,z_j)$ and $z_{\rm L}=\min(z_i,z_j)$ denote the earlier and later epochs. The forward and reverse comparisons are
\begin{equation}
    \begin{aligned}
    \bar f_{\rm esc}^{\rm E\to L}(z_i,z_j)
    &\equiv \frac{\sum_{k\in\mathcal C_{ij}} w_k(z_{\rm E}) f_{{\rm esc},k}(z_{\rm L})}
                     {\sum_{k\in\mathcal C_{ij}} w_k(z_{\rm E})}\,, \\
    \bar f_{\rm esc}^{\rm L\to E}(z_i,z_j)
    &\equiv \frac{\sum_{k\in\mathcal C_{ij}} w_k(z_{\rm L}) f_{{\rm esc},k}(z_{\rm E})}
                     {\sum_{k\in\mathcal C_{ij}} w_k(z_{\rm L})}\,.
    \end{aligned}
    \label{eq:snapshot_share_swap}
\end{equation}
where $w_k$ is the fraction of total intrinsic production in mass group $k$, $f_{{\rm esc},k}$ is that group's summed escaped-to-intrinsic rate ratio, and $\mathcal C_{ij}$ contains bins populated in both snapshots. The four positive-mass bins and the separate group with non-positive or invalid masses retain the global outer-source correction and ISM factor. Figure~\ref{fig:snapshot_share_swap} colors only comparisons that retain the full replacement production, for which the weight denominator is unity; missing transmission is not replaced by zero or a renormalized subset mean.

In all $105$ forward comparisons in the lower triangle, earlier production shares give a lower mean escape fraction than the actual population under the same later transmission. These are point estimates, not separate significance tests for every cell. Keeping the $z=4.75$ total intrinsic supply and bin escape fractions fixed, earlier shares assign more photons to the lower-mass bins, which are less transparent at this epoch. The $z=11.93$ shares give a global escape fraction of $0.0981$, compared with the actual $0.1413$: $30.6\%$ fewer photons escape from the same intrinsic supply. Over all fourteen earlier replacement epochs, the late mean ranges from $0.0957$ to $0.1384$. The minimum uses the $z=15.02$ shares, when groups with only one or two stellar particles supply most intrinsic photons. The corresponding $32\%$ reduction is the largest measured in this catalog, not a resolution-converged amplitude. The range reflects the choice of replacement epoch, not a sampling interval.

The upper triangle contains both reductions and increases. Figure~\ref{fig:global_lyc_budget} shows why: production shifts toward the highest-mass bin, but that bin's escape fraction changes relative to the lower-mass bins with epoch. Later production shares can therefore favor a less or more transparent component under earlier transmission. The earliest populated high-mass bin is sparsely sampled: at $z=11.93$ it contains only six RT halos, supplying $0.060\%$ of production versus $65.6\%$ at $z=4.75$. Omitting each halo in turn leaves the forward example unchanged at the quoted precision. At $z=15.02$ the highest-mass bin is absent altogether, so the fourteen reverse comparisons requiring its transmission are omitted rather than interpreted as small changes.

Sampling intervals are available for the $z=11.93$ and $4.75$ example, not for the entire matrix. For $400$ bootstrap realizations, independent Poisson(1) weights resample FoF objects at each epoch, keeping each object's internal and outer rates together. The forward interval is $0.0979$--$0.0982$. The reverse comparison gives $0.1268$, below the actual early mean of $0.1723$, with interval $0.1186$--$0.1421$. Both intervals span the $16$th--$84$th percentiles and describe sampling sensitivity, not cosmic variance or model uncertainty. All eighteen combinations of reference epochs ($z=15.02$, $11.93$, $10.01$), binning (the original bins or $0.5$- and $0.25$-dex bins over $9\leq\log_{10}(M_{\rm halo}/\Msun)\leq12$), and zero or unit outer-source transmission preserve the lower late mean with earlier shares. Intrinsic rates and the ISM factor remain fixed when varying outer transmission; overflow and invalid-mass groups remain included. Missing counterparts and bootstrap-empty bins give bounds using $0\leq f_{\rm esc}\leq0.18$. Averaging composition offsets evaluated at early and late transmission gives a near-zero symmetric term in the fiducial case, whose sign depends on the reference choice. The forward result therefore does not uniquely attribute the redshift evolution to changing production shares.

\subsection{Sensitivity to particle-count selection}
\label{app:resolution_sensitivity}

\begin{figure*}
    \centering
    \includegraphics[width=\textwidth]{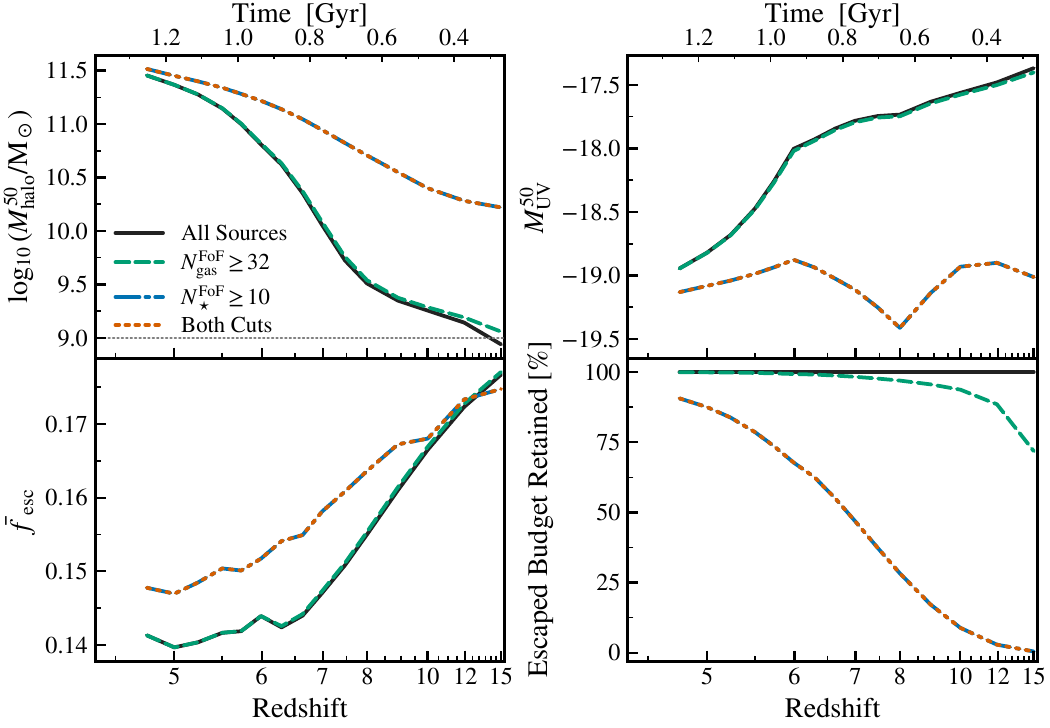}
    \caption{Dust-free budget sensitivity to four selections: all sources, a minimum gas-cell count of $N_{\rm gas}^{\rm FoF}\geq32$, a minimum stellar-particle count of $N_\star^{\rm FoF}\geq10$, or both cuts. Counts exclude winds without new aperture cuts. Top: escaped-photon-weighted median halo mass $M_{\rm halo}$ (left) and attenuated FoF-group UV magnitude $M_{\rm UV}$ (right); the dotted line marks $10^9\,\Msun$. Bottom: escape fraction $\bar f_{\rm esc}$ from the summed escaped and intrinsic rates within each selection (left) and the retained fraction of the full escaped budget (right). All selections include internal and outer sources with the same ISM factor. The median halo mass rises in all four samples, but by less when the stellar-particle cut removes most of the early escaped budget.}
    \label{fig:resolution_sensitivity}
\end{figure*}

The selections in Figure~\ref{fig:resolution_sensitivity} retain the original photon weights and include outside-only objects. Invalid halo masses enter the budgets but not the mass percentiles.

Groups containing one or two stellar particles supply $81.9\%$ of escaped photons at $z=11.93$. The stellar cut retains just $2.88\%$ of that budget, versus $90.6\%$ at $z=4.75$; the gas cut retains $88.6\%$ and $99.97\%$. Median halo mass rises toward lower redshift in every selection, but by $1.23$\,dex with the stellar cut rather than $2.31$\,dex in the full catalog between these epochs.

The stellar cut also reduces the median UV brightening from $0.59$ to $0.09$\,dex and makes its intervening evolution non-monotonic. The gas cut alone changes little, while the combined cut follows the stellar selection. Escape declines between the reference epochs in all four samples, retaining high early transmission even without low-count systems. The tests preserve the direction of mass migration, but expose sensitivity in its amplitude and early UV distribution; they do not establish resolution convergence.

\subsection{Sensitivity to UV attenuation}
\label{app:uv_attenuation}

We sum the intrinsic BPASS $1500\,\text{\AA}$ luminosities over all stellar members of each FoF group. For attenuated magnitudes, each stellar luminosity is first multiplied by $\exp(-\tau_{1500})$, where $\tau_{1500}=\sigma_D(1500\,\text{\AA})(Z_\star/Z_\odot)N_{\rm eff}$, $\sigma_D=1.76\times10^{-21}\,\mathrm{cm^2}$, and $Z_\odot=0.0127$. The effective column follows \citet[appendix~B]{Gnedin2014design},
\begin{equation}
\label{eq:uv_attenuation_ramp}
 N_{\rm eff}(z)=5\times10^{21}\,\mathrm{cm^{-2}}\,
 \min\!\left[1,\max\!\left(0,\frac{8-z}{2}\right)\right].
\end{equation}
This empirical SMC prescription, calibrated for CROC, assigns the UV coordinate without recalibration for \lumina. It is independent of the grain table and DTM in the matched LyC calculation with dust; the attenuated UV magnitudes are not continuum-transfer predictions from that calculation.

\begin{figure}
    \centering
    \includegraphics[width=\columnwidth]{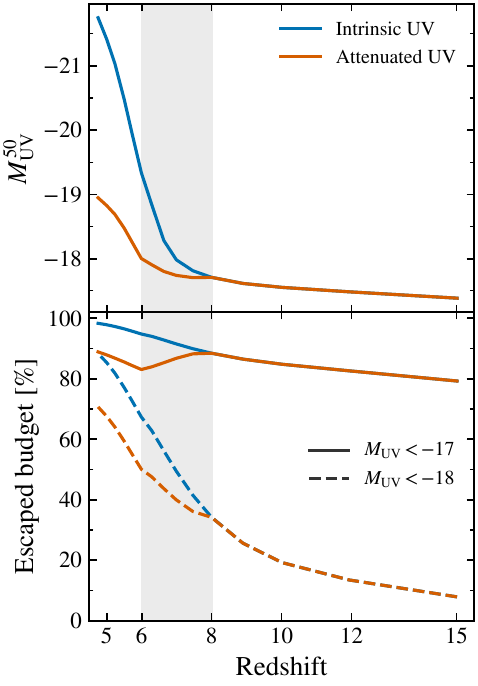}
    \caption{UV-selection sensitivity at fixed escaped rates, using intrinsic (blue) and empirically SMC-attenuated (orange) FoF-group luminosities. Top: escaped-photon-weighted median UV magnitude $M_{\rm UV}^{50}$. Bottom: escaped-budget shares brighter than $M_{\rm UV}=-17$ (solid) and $-18$ (dashed), with a common total escaped rate in the denominators at each epoch. Shading marks the imposed effective-column ramp over $6<z<8$.}
    \label{fig:uv_attenuation_sensitivity}
\end{figure}

In Figure~\ref{fig:uv_attenuation_sensitivity}, we assign both an intrinsic and an attenuated UV magnitude to every group at each of the fifteen outputs, keeping the dust-free escaped rates, ISM factor, and outer-source terms fixed. For each magnitude cut we measure the share of the full escaped budget supplied by groups bright enough to pass it. We calculate medians over the full luminosity range using $0.01$-mag bins, finer than the $0.5$-mag bins in the main figures.

Between $z=11.93$ and $4.75$, the median brightens by $1.70$\,dex intrinsically but only $0.59$\,dex after attenuation. At the final epoch, attenuation shifts it by $2.80$\,mag and lowers the budget shares brighter than $-17$ and $-18$ by $9.4$ and $17.7$ percentage points. Attenuation moves some groups below the UV brightness cuts even though they supply the same number of escaping ionizing photons.

\section{Angular-profile classification}
\label{app:mu_shapes}

We define the angular-momentum axis from stars and star-forming gas within central apertures no larger than $0.1R_{200}$, using stars alone when fewer than ten star-forming cells are available. The reference aperture is $\min(2R_{\star,1/2},0.1R_{200})$. We seek three consecutive radial steps with adjacent axis changes below $5^\circ$ and deviations from the reference below $10^\circ$; otherwise we use the valid aperture nearest the reference. Failed determinations receive a flagged simulation $z$ axis.

For Figure~\ref{fig:mu_profile_shapes}, the signed, azimuth-averaged profile has $100$ equal-width bins over $-1\leq\mu\leq1$ and is normalized by its mean to give $p(\mu)$. Flat requires a standard deviation below $0.05$. Otherwise, let $A$, $B$, and $C$ average the first, central, and last $20$ bins, and define $s=C-A$ and $c=B-(A+C)/2$. For $|c|>|s|/2$, the class is Bowl if $c\leq0$ and Dome if $c>0$; otherwise it is Rising if $s>0$ and Falling if $s\leq0$. Class shares weight internal escaped emission in the calculation with dust, $\sum_{i\in k}\dot N_{{\rm int},i}f_{{\rm esc},i}/\sum_i\dot N_{{\rm int},i}f_{{\rm esc},i}$, at each output. Pooled profile percentiles instead weight each halo--snapshot entry equally, including repeat appearances across epochs.

At $z=4.75$, raising the Flat threshold from $0.04$ to $0.06$ increases the Flat share of escaped photons from internal stars from $40.7\%$ to $62.7\%$. Flat and Bowl together remain dominant, supplying $75.8\%$--$88.9\%$ over this range. At the fiducial threshold of $0.05$, restricting the sample to halos with an accepted angular-momentum axis raises their combined escaped share from $83.3\%$ to $86.6\%$. With intrinsic-production weights instead, the Flat share ranges from $35.5\%$ to $56.9\%$ across the same thresholds.

\section{Black-hole accretion and escape}
\label{app:agn_diagnostics}

\subsection{Single-epoch comparisons at fixed mass and SFR}
\label{app:agn_matched_samples}

To test whether the ionization contrast simply reflects different host masses or star-formation activity, we draw equal numbers of rapid and slow accretors from common mass and SFR bins at $z=5.00$. The matched samples span $10^{10.5}\leq M_{\rm halo}/\Msun<10^{11.5}$ and contain $144$ halos per group, with $0<\lambda_{\rm Edd}\leq0.02$ for slow and $\lambda_{\rm Edd}\geq0.08$ for rapid accretors. This compares distinct hosts with similar mass and instantaneous SFR, rather than changing accretion in the same halo; their stellar radiation and gas conditions can still differ.

Since EoS gas is transparent to H/He absorption in this calculation, we examine the neutral proportion of the non-EoS gas in the central $0.25R_{200}$. EoS gas accounts for roughly $70\%$ of the gas mass in both groups. Among the remaining gas, the median mass-weighted neutral fraction is $0.43\%$ for rapid accretors and $5.9\%$ for slow accretors, with sampling intervals of $0.32$--$0.50\%$ and $5.15$--$6.57\%$. The contrast persists within cool gas, so it is not confined to the hotter component. Matching mass and SFR therefore leaves an association between accretion and central gas ionization, without identifying which radiation sources caused it.

Both groups require positive SFR, more than $100$ FoF gas cells, and $\dot M_{\rm BH}/\dot M_{\rm Bondi}>0.95$, using the same accretion indicator as the main comparison. Matching uses $0.1$-dex mass bins and $0.5$-dex bins over $-1.5\leq\log_{10}[{\rm SFR}/(\Msun\,{\rm yr}^{-1})]\leq3.0$. Bins with at least two halos per group supply equal random draws without replacement, capped at twelve per group. Each retained halo has at least twenty gas cells, including ten non-EoS cells, within the aperture. Gas statistics are mass-weighted there and summarized by number-weighted halo medians; density is averaged as $\log_{10}\rho$. Cool gas satisfies $T<10^{4.5}\,$K, with $T=(\gamma-1)\mu m_{\rm p}u/k_{\rm B}$, $\gamma=5/3$, and $\mu=4/[1+3X+4Xx_e]$ for $X=0.76$ and $x_e=x_{\rm HII}+n_{\rm HeII}/n_{\rm H}+2n_{\rm HeIII}/n_{\rm H}$ from the stored ion abundances. The intervals span the $16^\text{th}$--$84^\text{th}$ percentiles of $2000$ halo bootstrap resamples at fixed matched IDs; they exclude uncertainty from repeating the matching or varying the model.

\subsection{AGN ionizing output and conditional associations}
\label{app:agn_radiation}

A large AGN-to-stellar photon-rate ratio can arise from a bright AGN or from weak stellar emission. We measure the two rates separately over $13.6$--$100\,$eV within $R_{200}$ at each output. The AGN source rate $\dot N_{\rm int}^{\rm AGN}$ sums the rates injected by all black holes in the aperture after the model's obscuration correction and before propagation through the halo gas. The stellar rate $\dot N_{\rm int}^{\star}$ sums intrinsic emission from stars in the same aperture. Their injected rate is $f_{\rm esc}^{\rm ISM}\dot N_{\rm int}^{\star}$.

We reconstruct injected AGN rates with the production prescription: radiative efficiency $0.2$, feedback coupling $0.1$, obscuration factor $0.3[L_{\rm bol}/(10^{46}\,{\rm erg\,s^{-1}})]^{0.07}$ \citep{Hopkins2007}, and no emission at $\lambda_{\rm Edd}\leq0.002$. We integrate the \citet{Shen2020} spectrum using the production bin normalization and mean photon energies, then sum the contributions to $\dot N_{\rm int}^{\rm AGN}$. The most massive black hole in the FoF group sets our accretion indicator even if it lies outside this aperture. Stellar rates use formation-time ages and logarithmic BPASS interpolation in age, metallicity and band photon rate. Because AGN activity can be episodic \citep{Schawinski2015Flicker}, the current photon rates alone cannot tell us how the radiation field changed over time or how much of the gas ionization came from stars or the AGN.

\begin{figure}
    \centering
    \includegraphics[width=\columnwidth,height=.78\textheight,keepaspectratio]{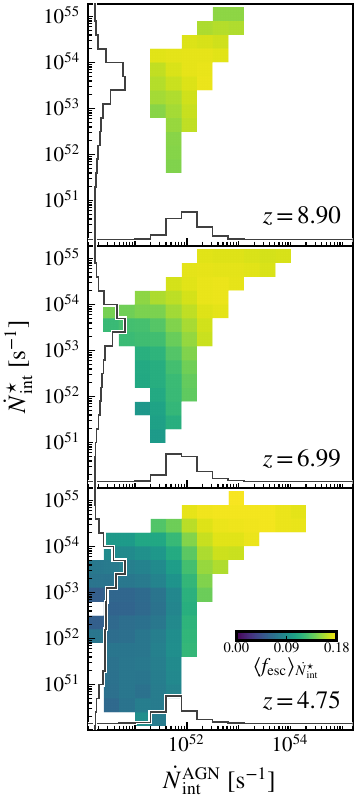}
    \caption{Dust-free escape of internal stellar photons versus the AGN source rate $\dot N_{\rm int}^{\rm AGN}$ and intrinsic stellar photon rate $\dot N_{\rm int}^{\star}$ ($13.6$--$100\,$eV within $R_{200}$) for $10^{10.5}\leq M_{\rm halo}/\Msun<10^{11.5}$. Color gives the mean $f_{\rm esc}$ weighted by $\dot N_{\rm int}^{\star}$ in $0.3\times0.3$-dex bins with at least $25$ halos. The curves along the bottom and left edges show the probability densities per dex for positive AGN rates and for stellar rates in the full sample, respectively. Each curve is scaled to its own peak. The fraction $P_0$ of halos with zero AGN output is $75.2\%$, $70.4\%$, and $56.8\%$ at $z=8.90$, $6.99$, and $4.75$, respectively.}
    \label{fig:agn_ionizing_output}
\end{figure}

Within a horizontal row of Figure~\ref{fig:agn_ionizing_output}, the halos have similar intrinsic stellar photon rates but span a range of instantaneous AGN outputs. At $z=6.99$ and $4.75$, the populated rows generally show a larger fraction of the stellar photons reaching $R_{200}$ toward higher $\dot N_{\rm int}^{\rm AGN}$. The sample at each epoch includes halos in the stated mass interval with positive stellar output, without matching or a Bondi cut. The color panels show the subset with positive AGN output.

To test how this relation depends on other host properties, we fit the escape fractions of individual halos with positive AGN and stellar rates by ordinary least squares, giving each halo equal weight. Baseline predictors are $\log\dot N_{\rm int}^{\rm AGN}$, $\log M_{\rm halo}$ and $\log{\rm SFR}$. The extended fit adds $\log M_{\rm BH}$, $\log\dot N_{\rm int}^{\star}$, and $\log\Delta_{\rm m}$. We use the continuous value of the $5\,$cMpc matter overdensity defined in Section~\ref{sec:environment}. The constant ISM factor adds only a constant to the logarithmic stellar predictor and can be absorbed into the intercept. Logarithms are decimal, with an SFR floor of $10^{-3}\,\Msun\,{\rm yr}^{-1}$. Intervals use $400$ halo bootstrap resamples to measure sampling uncertainty, excluding predictor errors, source-model uncertainty and cosmic variance.

The extended AGN coefficient is positive at every output from $z=8.90$ to $4.75$. At $z=4.75$, the fit to $566{,}542$ halos gives an increase of $0.0462$ in stellar $f_{\rm esc}$ per dex in AGN photon rate at fixed values of the other predictors. The $16^\text{th}$--$84^\text{th}$ percentile interval is $[0.0459,0.0464]$, and the baseline coefficient is $0.0443$. The residual RMS is $0.0268$ in $f_{\rm esc}$, so the narrow coefficient interval does not describe individual-halo scatter. Early samples differ: $55$ halos at $z=11.93$ give $-0.0150$ with interval $[-0.0225,-0.0083]$; the coefficient is weakly positive at $z=10.01$, and no AGN qualify at $z=15.02$.

The vertical band in Figure~\ref{fig:los_columns} spans the midpoints of four-parameter sigmoid fits to the median dust-free $f_{\rm esc}$ in $10^{10.5}$--$10^{11.5}\,\Msun$ halos (Figure~\ref{fig:bh_activity_split}). We use $0.1$-dex bins in $\log\lambda_{\rm Edd}$ with at least $25$ halos and retain fits with midpoints inside the sampled range and plateau differences above $0.005$. The midpoints range from $0.031$ to $0.052$ over $z=8.90$--$4.75$. To estimate how far the low-pressure correction extends, we identify the highest bin in which at least $1\%$ of halos have $\dot M_{\rm BH}/\dot M_{\rm Bondi}\leq0.95$, requiring two populated bins at higher $\lambda_{\rm Edd}$. The upper edge of this bin is $\lambda_{\rm Edd}=0.040$, although the correction mainly affects black holes below $0.02$.

\subsection{Stellar sightline columns and tracked changes}
\label{app:agn_natural_experiment_diagnostic}

Using internal stars and FoF gas within $2R_{200}$, we draw $32$ sources with replacement in proportion to their final-catalog intrinsic photon rates and trace $64$ isotropic directions per distinct star. Rays integrate nearest-cell properties to the spherical $R_{200}$ boundary. We sum EoS and non-EoS hydrogen columns separately; only the latter contributes $N_{\rm HI}$. Columns are averaged over directions and source draws before forming $N_{\rm HI}/N_{\rm H}^{\rm non\text{-}EoS}$. In the middle mass bin of Figure~\ref{fig:los_columns}, reclassifying the same sightline gas by the star formation density threshold instead of SFR changes the drop in median $N_{\rm HI}$ across the accretion bins from $1.81$ to $2.05$\,dex. The corresponding total hydrogen column rises by $0.10$\,dex in both cases.

For the two temperature curves in Figure~\ref{fig:los_columns}, we use the same rays and non-EoS cells. Cell temperatures follow from the stored internal energies and the mean molecular weight inferred from H/He ion abundances. Along each ray we calculate $\int T\,{\rm d}N/\int{\rm d}N$ using either the total non-EoS hydrogen column or the simulated neutral hydrogen column. A zero weighting column gives no temperature for that ray. We average over directions per star, then combine finite stellar means in proportion to the number of source draws. The same five halos have no defined temperature under either weighting and are omitted only from temperature summaries.

The CIE reference holds these cell temperatures, gas densities, source weights, and ray paths fixed, replacing only the non-EoS neutral fraction by $x_{\rm HI}^{\rm CIE}(T)=\alpha_{\rm B}(T)/[\alpha_{\rm B}(T)+C_{\rm HI}(T)]$. Here $\alpha_{\rm B}$ and $C_{\rm HI}$ are the hydrogen Case B recombination and collisional ionization coefficients of \citet{HuiGnedin1997}. Case B assumes local reabsorption of ground-state recombination photons, following the recombination convention of \citet{Sadain2026}; no external photoionization term enters this reference. We integrate $n_{\rm H}x_{\rm HI}^{\rm CIE}$ cell by cell, not at the mean sightline temperature. Gas below the collision fit's $10^4\,$K lower bound is retained using its low-temperature extrapolation and supplies $3.8\%$ of the summed non-EoS hydrogen columns. This fixed-temperature comparison neither re-evolves the gas nor distinguishes photoionization by AGN from stellar radiation or a non-equilibrium ionization history.

\begin{table}
    \centering
    \small
    \caption{\justifying \noindent \textup{Accretion coefficients $b_\lambda$ relating tracked column changes $\Delta\log Y$ to changes in Eddington ratio $\Delta\log\lambda_{\rm Edd}$. The baseline controls for changes in halo mass $M_{\rm halo}$ and star formation rate (SFR). The extended fit also controls for black-hole mass $M_{\rm BH}$, $5\,$cMpc matter overdensity $\Delta_{\rm m}$, and stellar ionizing output $\dot N_{\rm int}^{\star}$. Uncertainties span the bootstrap $16^\text{th}$--$84^\text{th}$ percentiles. All rows use $200{,}102$ pairs except the EoS column, which uses $200{,}097$.}}
    \label{tab:agn_response}
    \setlength{\tabcolsep}{3pt}
    \begin{tabular}{lcc}
        \toprule
        $Y$ & Baseline & Extended \\
        \midrule
        $N_{\rm H}$ & $0.438^{+0.005}_{-0.005}$ & $0.442^{+0.005}_{-0.005}$ \vspace{.1cm} \\
        $N_{\rm H}^{\rm non\text{-}EoS}$ & $-0.007^{+0.002}_{-0.002}$ & $-0.007^{+0.002}_{-0.002}$ \vspace{.1cm} \\
        $N_{\rm HI}$ & $-0.706^{+0.009}_{-0.009}$ & $-0.674^{+0.009}_{-0.008}$ \vspace{.1cm} \\
        $N_{\rm HI}/N_{\rm H}^{\rm non\text{-}EoS}$ & $-0.699^{+0.009}_{-0.009}$ & $-0.667^{+0.009}_{-0.008}$ \vspace{.1cm} \\
        $N_{\rm H}^{\rm EoS}$ & $0.474^{+0.006}_{-0.005}$ & $0.480^{+0.006}_{-0.005}$ \\
        \bottomrule
    \end{tabular}
\end{table}

The parent sample requires $10^{10.5}\leq M_{\rm halo}/\Msun<10^{11.5}$, more than $50$ FoF gas cells, stellar sources, and a most massive black hole with $\lambda_{\rm Edd}>0$ and $\dot M_{\rm BH}/\dot M_{\rm Bondi}>0.95$. Figure~\ref{fig:los_columns} samples $17{,}726$ halos at $z=4.75$, drawing up to $1000$ uniformly without replacement per $0.1$-dex bin over $-2.2\leq\log_{10}\lambda_{\rm Edd}<-0.4$. The temporal test instead includes all $200{,}102$ one-to-one pairs meeting the parent criteria at both $z=5.00$ and $4.75$, with no additional accretion-range cut or sampling cap. Pairs share their central subhalo's most-bound particle ID in the SUBFIND catalogs \citep{Springel2001Subfind}.

For each quantity $Y$, changes are later minus earlier decimal logarithms, fitted as
\begin{equation}
    \begin{aligned}
    \Delta\log Y ={}& a + b_\lambda\Delta\log\lambda_{\rm Edd} \\
                   &{}+ b_s\Delta\log{\rm SFR} + b_m\Delta\log M_{\rm halo} \\
                   &{}+ b_{\rm BH}\Delta\log M_{\rm BH} + b_{\rm env}\Delta\log\Delta_{\rm m} \\
                   &{}+ b_\star\Delta\log\dot N_{\rm int}^{\star} \, .
    \end{aligned}
    \label{eq:los_response_fit}
\end{equation}
The baseline omits the final three predictors. Both fits use ordinary least squares, equal pair weights and the single-epoch SFR floor. All pairs have positive total, non-EoS and neutral columns; five with zero EoS column at either epoch are excluded only from that logarithmic fit. Across the full sample, the median EoS column share changes from $0.901$ to $0.905$.

After accounting for changes in halo and black-hole mass, star formation, stellar ionizing output, and environment, halos with larger increases in accretion tend to show larger decreases in neutral hydrogen column (Table~\ref{tab:agn_response}). The corresponding association with non-EoS total hydrogen column is much weaker, indicating that the trend primarily reflects a change in ionization rather than a comparable reduction in gas column. Intervals use $400$ pair bootstrap resamples at fixed LOS method. The extended neutral-column residual RMS is $0.415$\,dex: the fitted population trend leaves substantial individual scatter.

Restricting to unchanged most massive black-hole IDs retains $99.5\%$ of pairs and gives $b_\lambda=-0.670$ for $N_{\rm HI}$. For the $99.8\%$ with positive AGN output at both epochs, replacing $\Delta\log\lambda_{\rm Edd}$ by $\Delta\log\dot N_{\rm int}^{\rm AGN}$ gives $-0.650$ with the other predictors unchanged; the two radiation predictors are not fitted together. The association survives both tests without identifying the causal ionizing source.

\end{appendix}

\end{document}